\documentclass[letterpaper]{article}

\newcounter{final}
\usepackage[T1]{fontenc}
\usepackage{verbatim}

\usepackage{geometry}
\usepackage{setspace}
\usepackage[percent]{overpic}
\usepackage[backend=bibtex,style=chem-acs]{biblatex}
\usepackage{graphicx}
\usepackage{float}
\newfloat{scheme}{htbp}{los}
\floatname{scheme}{Scheme}
\floatname{chart}{Chart}
\newfloat{graph}{htbp}{loh}

\usepackage{chemformula} 
\usepackage[version = 4]{mhchem} 
\usepackage{siunitx}
\usepackage{xcolor}
\usepackage{bm}

\newcommand{\SD}[1]{\ifnum\value{final}=0 \textcolor{red}{Shiba: #1}\fi}

\usepackage{authblk}
\author[1]{Minakshi Jangir}
\author[1]{Shibananda Das*}
\affil[1]{Center for Condensed Matter Theory, Department of Physics, Indian Institute of Science, Bengaluru, Karnataka 560012, India}

\title{Polymer-tail-regulated self-assembly and collective dynamics of active colloids}

\date{*Email: shibananda@iisc.ac.in}

\makeatletter
\let\SI@originalmaketitle\@maketitle
\let\SI@author\@author
\let\SI@date\@date
\newcommand{\makeSItitle}{%
  \begingroup
    \def\@title{Supporting Information: Polymer-tail-regulated self-assembly and collective dynamics of active colloids}%
    \let\@author\SI@author
    \let\@date\SI@date
    \global\@topnum\z@
    \SI@originalmaketitle
    \thispagestyle{plain}%
  \endgroup
}
\makeatother

\begin{document}

\maketitle

\begin{abstract}


Polymer-tethered active colloids couple attraction and head-localized propulsion to the conformational freedom of flexible passive chains. We investigate this interplay using two-dimensional Brownian dynamics simulations of colloidal heads driven along the head--tail axis. At low concentration, weak propulsion transforms small passive aggregates into large clusters, whereas stronger driving fragments them. This nonmonotonic aggregation depends on tail length, attraction strength, and concentration. Notably, weak activity enhances aggregation without appreciably changing tail dimensions. At stronger driving, the tails extend and develop enhanced short-range backbone alignment and pronounced curvature, potentially shielding the attractive heads and hindering coalescence. The emergent assemblies exhibit stationary, translating, rotating, living, and spinning states, with pronounced local sixfold bond-orientational order persisting during rotation. We find that the translating aggregates coarsen faster than passive strips, with radius-of-gyration growth exponents of $0.68$ and $0.33$, respectively. These results identify the conformational response of passive tails as regulators of active colloidal assembly and collective dynamics.

\end{abstract}

\section{Introduction}

The self-assembly of polymer-tethered colloids provides a versatile route to organized soft materials in which particle interactions are coupled to the conformational degrees of freedom of attached polymer chains. By combining colloidal cores with flexible polymer segments, these hybrid building blocks exhibit structural behavior that depends on core size, polymer architecture, intermolecular interactions, and concentration. In particular, single-polymer-tethered nanoparticles can be regarded as molecular shape amphiphiles, whose self-assembly into distinct aggregate morphologies is governed by the relative contributions of the colloidal and polymeric components. Simulations of such systems have demonstrated transitions among spherical, cylindrical, and vesicular structures upon changing polymer length, particle size, and interaction parameters~\cite{ma2015self,li2018self,li2020self}. Even for purely repulsive single-tail colloids, explicit-chain simulations show that polymer length and excluded-volume statistics alter the preferred organization, emphasizing the importance of the tether’s configurational degrees of freedom~\cite{bozorgui2010phase}. The competition between core association and the conformational cost of rearranging grafted chains can also generate anisotropic assemblies from spherical particles~\cite{akcora2009anisotropic}, while recent studies have further clarified the role of chain steric constraints and polymer-mediated interactions in regulating nanoparticle aggregation~\cite{jin2026controlling,abdi2025stability}. These findings establish flexible polymer connectivity as an important structural parameter for colloidal self-assembly.

An additional level of control becomes possible when the constituent particles are driven out of equilibrium by self-propulsion. Active colloids continuously convert energy into motion and sustain nonequilibrium states that cannot generally be described through equilibrium free-energy minimization~\cite{bechinger2016active,mallory2018active}. Persistent propulsion can produce accumulation under confinement~\cite{elgeti2013wall,das2018confined} and, through steric self-trapping, drive phase separation even in suspensions of purely repulsive particles~\cite{fily2012athermal,redner2013structure,buttinoni2013dynamical}. Experiments have also demonstrated dynamically exchanging clusters~\cite{theurkauff2012dynamic,palacci2013living} and coherent collective motion~\cite{bricard2013emergence}. When attractive interactions are present, propulsion can facilitate particle encounters and structural rearrangements that promote assembly~\cite{mallory2016activity,mallory2019activity}. Active forces can also compete with colloidal cohesion and destabilize these assemblies~\cite{farage2015effective,van2016removing,das2019active}. The balance between these effects can produce nonmonotonic aggregation responses and reentrant phase behavior~\cite{pilla2022competing,redner2013reentrant,prymidis2015self}. Finite living clusters and spinning aggregates have also been reported in models with attractive or competing interactions~\cite{mognetti2013living,tung2015micro}. These findings establish that activity can modify both the extent of aggregation and the motion of assembled structures. However, the influence of flexible polymer connectivity on such collective states remains an important question.

The coupling between propulsion and polymer connectivity has been investigated at the level of individual active macromolecules~\cite{eisenstecken2016conformational,bianco2018globulelike,das2021coil,prathyusha2022emergent,das2022designing}. An active head attached to a passive chain modifies orientational persistence and transport~\cite{hu2022dynamics}, and can straighten the backbone through tensile forcing~\cite{sappl2025locally}. In polar polymers with tangentially active backbone monomers, varying the head activity changes chain extension, orientational correlations, and conformational curling~\cite{li2023nonequilibrium}. The conformations and adsorption behavior of active-head–passive-tail polymers also depend strongly on the active force~\cite{shen2024adsorption}, while recent work has explored their transport and target-search dynamics under confinement~\cite{sahoo2025target}. These studies of head-driven passive chains establish that propulsion applied at one end can substantially modify polymer conformation and dynamics. However, they primarily address single-chain dynamics, adsorption, or confined transport, rather than the collective self-assembly that emerges from interactions among multiple head--tail units.

For a suspension of polymer-tethered active colloids, several effects must be considered simultaneously. Attractive interactions between colloidal heads favor aggregation, whereas the attached passive chains introduce excluded-volume constraints and internal conformational degrees of freedom. At the same time, localized propulsion drives the colloidal heads and can modify the relative motion of neighboring molecules. Because propulsion points along the head--tail bond, away from the tail, each head pulls its tail behind it, and the tail conformation and the direction of driving are coupled. Previous studies have shown that reorganizable polymer layers can significantly modify colloidal packing and induce anisotropic assemblies~\cite{xu2024dynamic}, but the combined influence of flexible single-tail connectivity and head-localized propulsion on collective aggregation and motion remains less well understood. The central question is therefore how passive-tail length and active driving jointly influence the size, morphology, internal organization, and dynamics of the resulting aggregates.

Here, we address this question using Brownian dynamics simulations of a two-dimensional suspension of polymer-tethered active colloids. Each building block consists of an attractive colloidal head connected to a flexible passive bead-spring chain, with self-propulsion applied only to the head along the head–tail axis. We systematically vary propulsion strength, polymer length, colloidal attraction, and area fraction to investigate the resulting collective states. Our focus is the connection between the conformation of passive chains and the aggregation and motion of interacting active heads. We find that weak propulsion promotes the growth of large clusters at low concentration, whereas strong propulsion produces chain extension and curves the tails around the clusters and limits aggregate size. Measurements of local structure, propulsion organization, and coarsening characterize how these responses are expressed across distinct collective states.

\section{Simulation Model}
We consider a two-dimensional system of $N$ polymer-tethered active colloids in a square simulation box of side length $L=350\sigma$ with periodic boundary conditions. The two-dimensional description is motivated by experimental colloidal systems in which sedimentation onto a solid substrate or confinement within a thin chamber restricts particle motion and self-assembly predominantly to a plane~\cite{palacci2013living,buttinoni2013dynamical}. Each tethered colloid consists of a spherical head of diameter $\sigma_a=8\sigma$, which carries the propulsion, bonded to a passive tail of $N_m$ monomers of diameter $\sigma_p=\sigma$. The polymer tails are modeled as bead--spring chains, with adjacent beads connected through a harmonic potential
\begin{equation}
U_{\mathrm{bond}}(r) = \frac{1}{2} k_{ij} (r - r_{0,ij})^2.
\end{equation}
Here, $r$ is the distance between the bonded beads, $r_0$ is the equilibrium bond length between beads of type $i$ and $j$, and $k_{ij}$ is the corresponding spring constant. We use $k_{ap}=k_{pp}=1600k_BT/\sigma^2$, with equilibrium bond lengths $r_{0,ap}=4.5\sigma$ and $r_{0,pp}=\sigma$ for active--passive and passive--passive bonds, respectively.

Nonbonded interactions are described by a size-shifted Lennard--Jones potential written as~\cite{howard2019struc}
\begin{equation}
U_{\mathrm{nb}}(r)=
\begin{cases}
4\epsilon_{ij}\left[\left(\dfrac{\sigma}{r-\Delta_{ij}}\right)^{12}
-\left(\dfrac{\sigma}{r-\Delta_{ij}}\right)^6\right], 
& r \leq r_c + \Delta_{ij}, \\
0, 
& \text{otherwise},
\end{cases}
\end{equation}
where, $\epsilon_{ij}$ is the interaction strength, $r_{c}$ is the cutoff distance in the shifted coordinate, and $\Delta_{ij}$ accounts for the difference in bead sizes. Head--head attractive interactions are truncated at $r_c = 2.5\sigma$ in the shifted coordinate. Head--monomer and monomer--monomer interactions are truncated at $r_c = 2^{1/6}\sigma$, which makes them purely repulsive. The distance-shift $\Delta_{ij}$ is defined as $\Delta_{ij}=\frac{\sigma_i+\sigma_j}{2}-\sigma$, giving $\Delta_{aa}=7\sigma$, $\Delta_{ap}=3.5\sigma$, and $\Delta_{pp}=0$ for active--active, active--passive, and passive--passive interactions, respectively. Attractive interactions are included only between the active colloidal heads, for which we investigate $\epsilon_{aa}=10k_BT$, $20k_BT$, and $32k_BT$. Interactions involving passive monomers are purely repulsive, with $\epsilon_{ap}=\epsilon_{pp}=k_BT$. The total potential energy is given by $U=\sum_i [U_{\mathrm{bond},i}+U_{\mathrm{nb},i}]$, where the two terms represent the total bonded and nonbonded interaction energies, respectively.

The dynamics are described by overdamped Brownian equations of motion
\begin{equation}
\gamma_{i} \, \dot{\boldsymbol{r}}_i=
- \boldsymbol{\nabla}_i U(\boldsymbol{r})
+ \boldsymbol{F}_i^{\mathrm{act}}
+ \sqrt{2 k_B T \gamma_{i}} \, \boldsymbol{\eta}_i ,
\label{eq:dynamics}
\end{equation}
where $\boldsymbol{r}_i$ is the position of bead $i$, $\gamma_i$ is its translational drag coefficient, and $\boldsymbol{F}_i^{\mathrm{act}}$ is the active propulsion force. Self-propulsion acts exclusively on the colloidal heads, while the attached polymer monomers undergo passive Brownian motion. For the active head of the $m$th molecule, the propulsion force is
\begin{equation}
\boldsymbol{F}_m^{\mathrm{act}}
=F_a\hat{\boldsymbol{n}}_m,
\qquad
F_a=\gamma_av_0,
\end{equation}
where $v_0$ is the self-propulsion speed and $\gamma_a$ is the translational drag coefficient of the active colloid. The propulsion direction $\hat{\boldsymbol{n}}_m$ is determined by the bond connecting the active head to the first passive monomer
\begin{equation}
\hat{\boldsymbol{n}}_m = \frac{\boldsymbol{r}_{a,m}-\boldsymbol{r}_{p_1,m}}
{|\boldsymbol{r}_{a,m}-\boldsymbol{r}_{p_1,m}|}.
\end{equation}
Thus, the propulsion force points away from the attached polymer tail, and its direction evolves with the instantaneous orientation of the head--tail bond. No active force is applied to the passive monomers. The stochastic term $\boldsymbol{\eta}_i(t)$ represents a Gaussian white noise with zero mean, $\langle \boldsymbol{\eta}_i(t) \rangle = 0$, and correlations given by
\begin{equation}
\langle \eta_{i\alpha}(t_1)\,\eta_{j\beta}(t_2) \rangle
= \delta_{ij}\,\delta_{\alpha\beta}\,\delta(t_1 - t_2),
\end{equation}
where $\alpha$ and $\beta$ denote Cartesian components.

We characterize the colloid concentration by the nominal area fraction occupied by the active heads
\begin{equation}
    \phi = \frac{N\pi\sigma_a^2}{4L^2},
\end{equation}
and quantify the strength of self-propulsion through the Péclet number,
\begin{equation}
    Pe = \frac{v_0\sigma_a}{D_a},
\end{equation}
where $D_a=k_BT/\gamma_a$ is the translational diffusion coefficient of the active colloidal head. We investigate three area fractions, $\phi\simeq0.1$, $0.3$, and $0.5$, corresponding to $N=245$, $744$, and $1220$ colloids, respectively. For each area fraction, we consider polymer tail lengths $N_m=4$, $9$, $14$, and $19$, and vary the activity over $0\leq Pe\leq320$.

We consider lengths in units of $\sigma$, energies in units of thermal energy $k_BT$, and times in units of $\sigma^2/D_a$. The equation of motion~\ref{eq:dynamics} is integrated using the Euler-Maruyama algorithm~\cite{maruyama1955continuous} with a time step $\Delta t=10^{-5}\sigma^2/D_a$. The translational diffusion coefficient of the passive monomers are set to $D_p=D_a\sigma_a/\sigma_p$ according to the Stokes-Einstein relation. For every parameter set we run 3--5 independent simulations of at least $10^9$ steps, started from random non-overlapping configurations (Fig. S1).

\begin{figure*}[h!]
\centering

\begin{overpic}[width=0.32\linewidth]{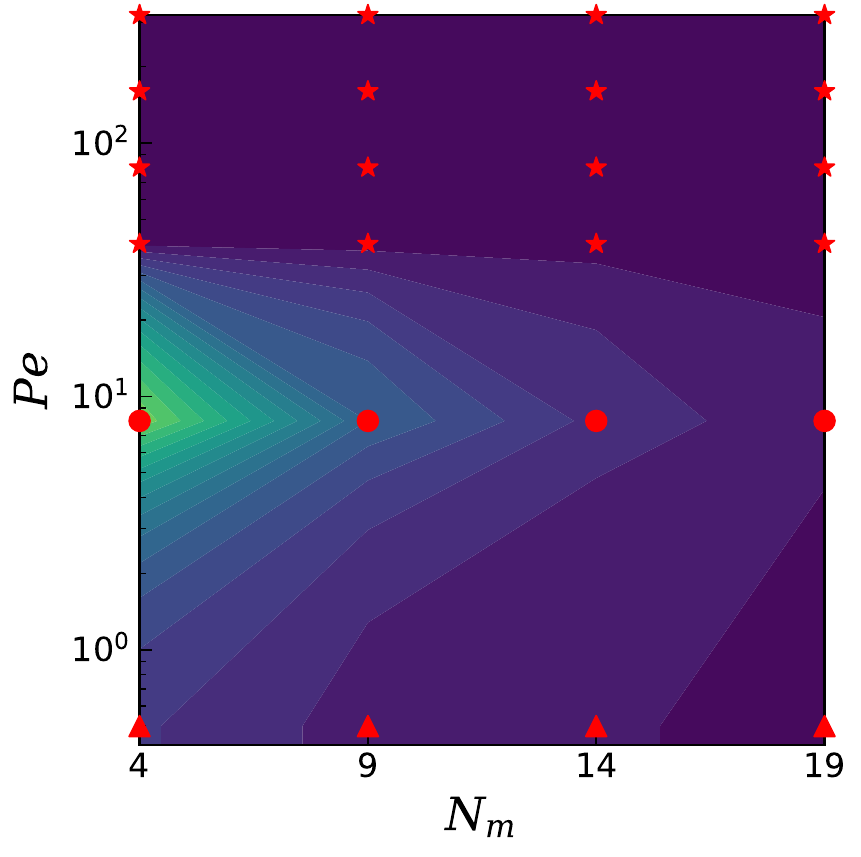}
    \put(-1,95){\normalsize\bfseries (a)}
\end{overpic}
\hfill
\begin{overpic}[width=0.32\linewidth]{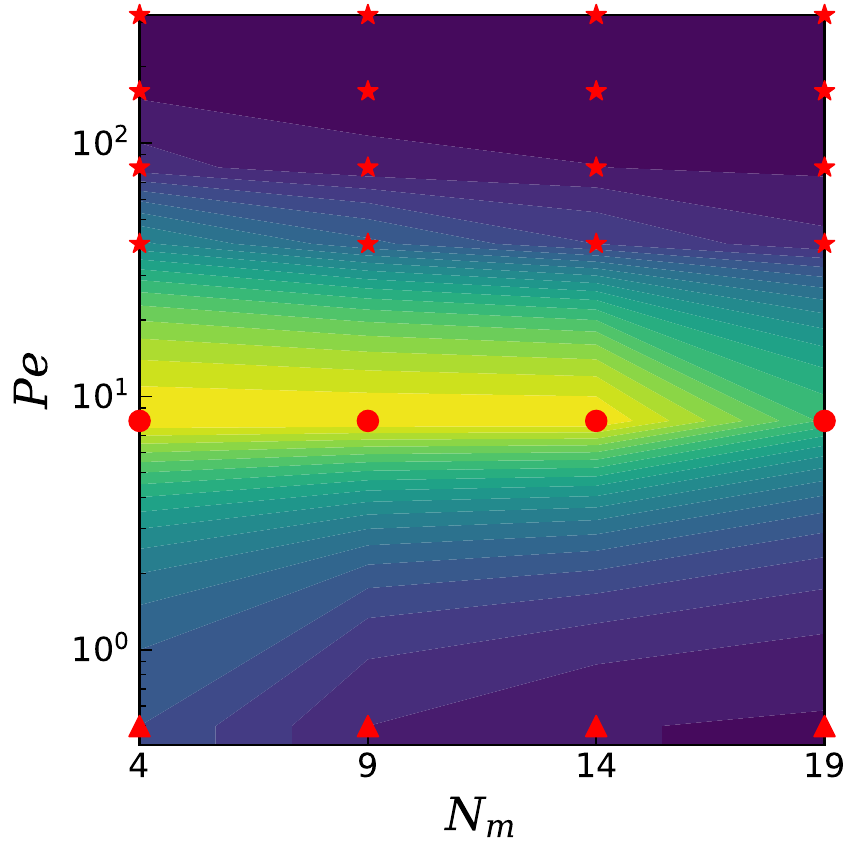}
    \put(-1,95){\normalsize\bfseries (b)}
\end{overpic}
\hfill
\begin{overpic}[width=0.32\linewidth]{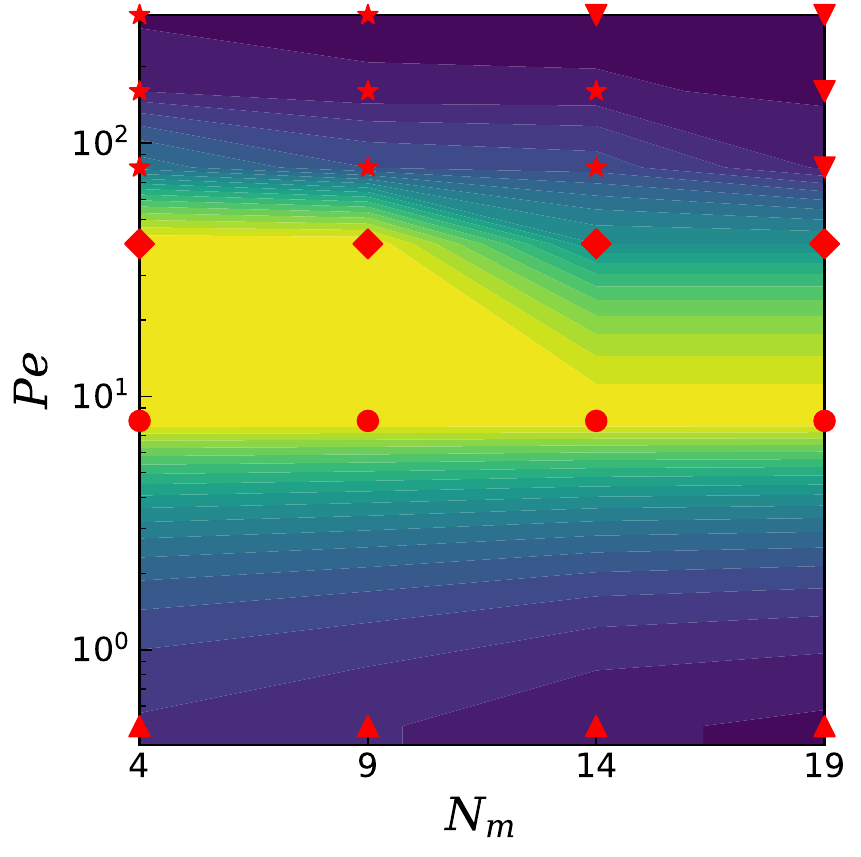}
    \put(-1,95){\normalsize\bfseries (c)}
\end{overpic}

\vspace{0.3cm}

\begin{overpic}[width=0.32\linewidth]{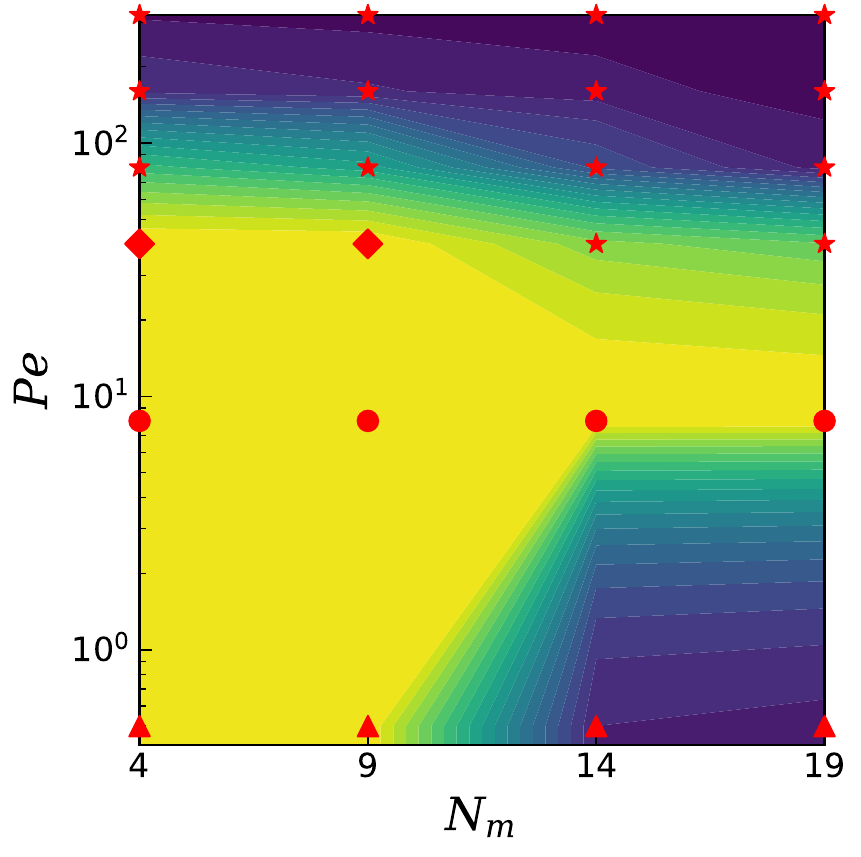}
    \put(-1,95){\normalsize\bfseries (d)}
\end{overpic}
\hfill
\begin{overpic}[width=0.38\linewidth]{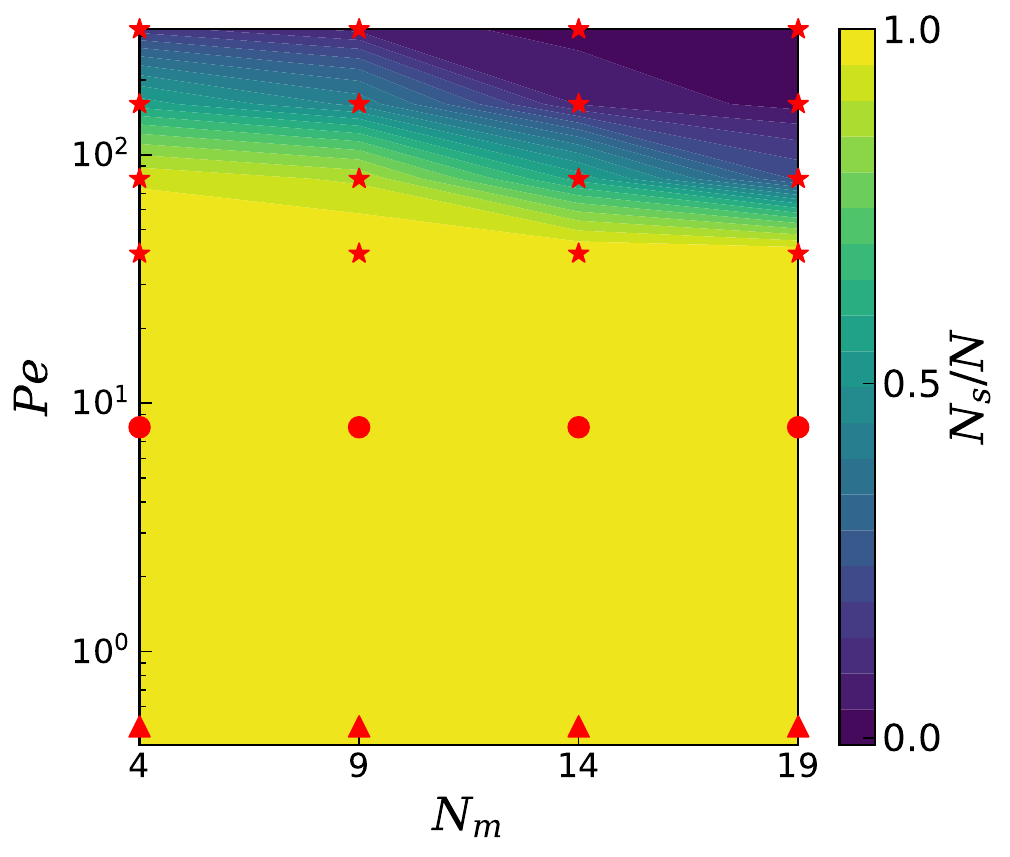}
    \put(-1,80){\normalsize\bfseries (e)}
\end{overpic}
\hfill
\hspace{0.01\linewidth}
\raisebox{0.6cm}{%
    \includegraphics[width=0.25\linewidth]{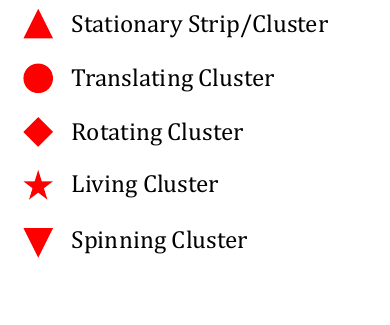}
}

\caption{State diagrams of polymer-tethered active colloids in the $(Pe,N_m)$ plane for five combinations of area fraction and colloid–colloid attraction strength: (a) $\phi=0.1, \epsilon_{aa}=10k_BT$; (b) $\phi=0.1, \epsilon_{aa}=20k_BT$; (c) $\phi=0.1, \epsilon_{aa}=32k_BT$; (d) $\phi=0.3, \epsilon_{aa}=32k_BT$; and (e) $\phi=0.5, \epsilon_{aa}=32k_BT$. The background color encodes the mean aggregation number $\bar N_s$ normalized by the total number of colloid $N$ in each system. The yellow tones indicate large-scale aggregation while blue tones correspond to dispersed or weakly aggregated states. The red markers identify the dominant collective state at each $(Pe,N_m)$ state. The P\'{e}clet number axis is shown on a logarithmic scale. Since $\text{Pe} = 0$ (passive limit) cannot be displayed on a logarithmic axis, it is plotted at a representative position of $\text{Pe} = 0.42$ for visualisation purposes only.}
\label{fig:phase_digram}
\end{figure*}

\section{Results and Discussion}

\subsection{Activity-assisted aggregation and collective states} 

The self-assembly of polymer-tethered active colloids is governed by the competition between attractive interactions among the colloidal heads, steric constraints imposed by the passive polymer tails, and active self-propulsion. While colloid–colloid attraction favors aggregation, the attached polymer chains can hinder close approach and rearrangement of the colloidal heads. Activity introduces an additional driving mechanism that may facilitate aggregation by overcoming this polymer-mediated hindrance, but sufficiently strong propulsion can also destabilize the resulting structures. To examine this competition, we construct state diagrams in the $(Pe,N_m)$ plane for different colloidal attraction strengths and area fractions (Figure~\ref{fig:phase_digram}). The symbols identify the observed collective states, including stationary strip-like structures, translating and rotating aggregates, spinning clusters, and dynamically evolving living clusters. The background color represents the normalized mean aggregation number or the average number of heads per aggregate, $\bar N_s/N$. Two heads are connected when their separation is below $r_{\mathrm{con}}=8.45\sigma$, corresponding approximately to the first minimum of the head–head radial distribution function. An aggregate is a connected component of this contact network. The state maps thus characterize both the extent of aggregation and the dynamical nature of the assembled structures.

We first examine the influence of head--head attraction at fixed area fraction, $\phi = 0.1$ (Figures~\ref{fig:phase_digram}a–c). Without activity the system forms only small clusters in the steady state, even at the strongest attraction. These passive clusters are elongated strips of heads flanked by their tails (Fig.~S2), and their mean size is stationary over the averaging window. Activity enhances aggregation over an intermediate range of $Pe$, to an extent set by the attraction strength. At the weakest attraction, $\epsilon_{aa}=10k_BT$, the increase in aggregate size is modest and confined to a narrow range around $Pe = 8$. Increasing the attraction to $\epsilon_{aa}=20k_BT$ produces substantially larger aggregates, while at $\epsilon_{aa}=32k_BT$, the mean aggregation number approaches the total colloid population even at relatively low $Pe$. Stronger attraction therefore widens the range of propulsion strengths over which large clusters survive. At sufficiently high $Pe$, however, the mean aggregation number decreases for all attraction strengths.

We next examine how colloid concentration modifies this behavior by fixing the attraction strength at $\epsilon_{aa}=32k_BT$ (Figures~\ref{fig:phase_digram}c–e). Increasing the area fraction $\phi$ progressively widens the range of $Pe$ over which large aggregates are observed. 
At $\phi = 0.3$ the short-tail systems ($N_m = 4$ and 9) are fully aggregated already at $Pe = 0$, whereas for $N_m = 14$ and 19 weak activity raises the aggregate size from a smaller value to the total colloid population. In contrast, at $\phi=0.5$, nearly all colloidal heads already belong to large aggregates in the absence of activity, and these assemblies persist over a broad range of propulsion strengths before undergoing substantial fragmentation. These observations suggest that the extent to which activity promotes aggregation depends on both the attractive interactions and the frequency of encounters between the colloidal heads. At lower concentrations, the passive polymer tails can hinder close approaches between attractive colloidal heads, while relatively infrequent interparticle encounters further restrict aggregate growth. Moderate propulsion may facilitate aggregation by increasing these encounters and promoting rearrangements of the attached chains, allowing neighboring aggregates to merge. At higher concentrations, the closer proximity of colloidal heads favors their association even without propulsion. As activity increases further, however, the active forces increasingly compete with colloidal cohesion, eventually promoting particle detachment and fragmentation. The observed aggregation behavior thus reflects a balance between activity-assisted assembly and disruption of attractive contacts, with the relative importance of these effects depending on attraction strength and colloid concentration.

\begin{figure*}[h!]
\centering

\begin{overpic}[width=0.48\linewidth]{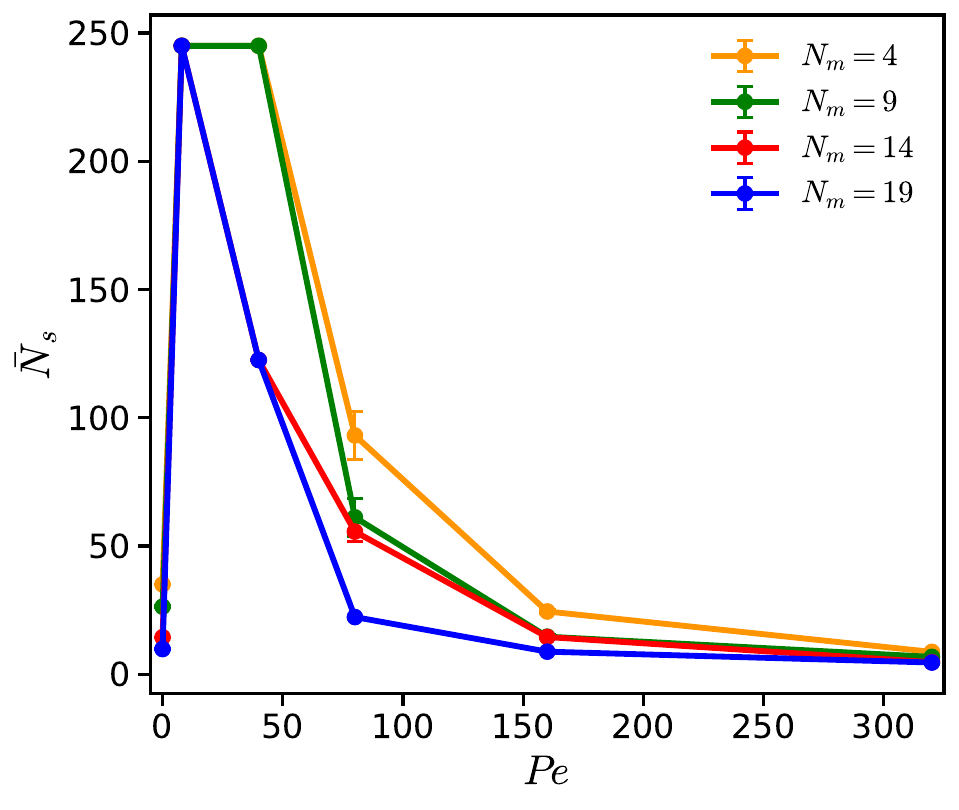}\put(-1,80){\normalsize\bfseries (a)} \end{overpic}
\hfill
\begin{overpic}[width=0.48\linewidth]{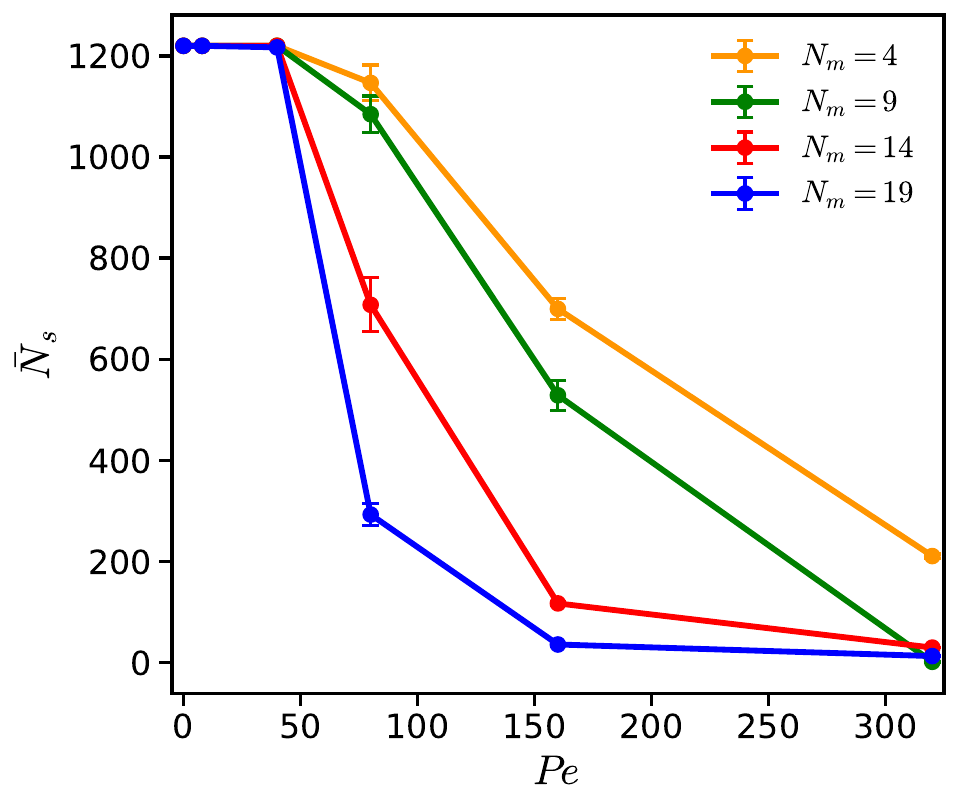}\put(-1,80){\normalsize\bfseries (b)} \end{overpic}

\caption{Mean aggregation number $\bar{N}_s$ as a function of P\'{e}clet number $Pe$ for polymer tail lengths $N_m = 4, 9, 14, 19$ at $\epsilon_{aa} = 32\,k_BT$, for area fractions (a)~$\phi = 0.1$ and (b)~$\phi = 0.5$. Error bars indicate the standard error over independent simulation runs.}
\label{fig:avg_cluster_size_plots}
\end{figure*}

To examine the role of polymer tail length in greater detail, Fig.~\ref{fig:avg_cluster_size_plots} presents the mean aggregation number $\bar N_s$ as a function of $Pe$ for different $N_m$ at $\epsilon_{aa}=32k_BT$, providing a quantitative comparison of the trends observed in Figures~\ref{fig:phase_digram}c–e. At $\phi=0.1$, $\bar N_s$ increases sharply from its passive value and approaches the total colloid population ($N=245$) at $Pe=8$, irrespective of polymer length. However, the dependence on $N_m$ becomes pronounced at higher activity. For shorter tails $N_m=4$ and 9, large aggregates persist up to $Pe=40$, whereas for longer tails $N_m=14$ and 19, the mean aggregation number has already decreased substantially. A similar trend is observed at $\phi=0.3$, where shorter tails support considerably larger aggregates than longer tails at $Pe=40$ (Figure S5). At the highest area fraction, $\phi=0.5$, the influence of polymer length becomes apparent at stronger propulsion. While large aggregates persist across all investigated polymer lengths up to $Pe=40$, their sizes differ substantially at higher activity. At $Pe=80$, the mean aggregation number remains above $10^3$ for $N_m=4$, compared with approximately 300 for $N_m=19$. This difference becomes even more pronounced at $Pe=160$, with shorter tails still retaining substantially larger aggregates. Longer passive tails therefore favor smaller aggregates under strong active driving. This reflects changes in steric constraints imposed on the association and growth of colloidal assemblies. To better understand the role of the polymeric component, we next examine the conformations of the passive tails within these assemblies.

\begin{figure*}[h!]
\centering

\begin{overpic}[width=0.50\linewidth]{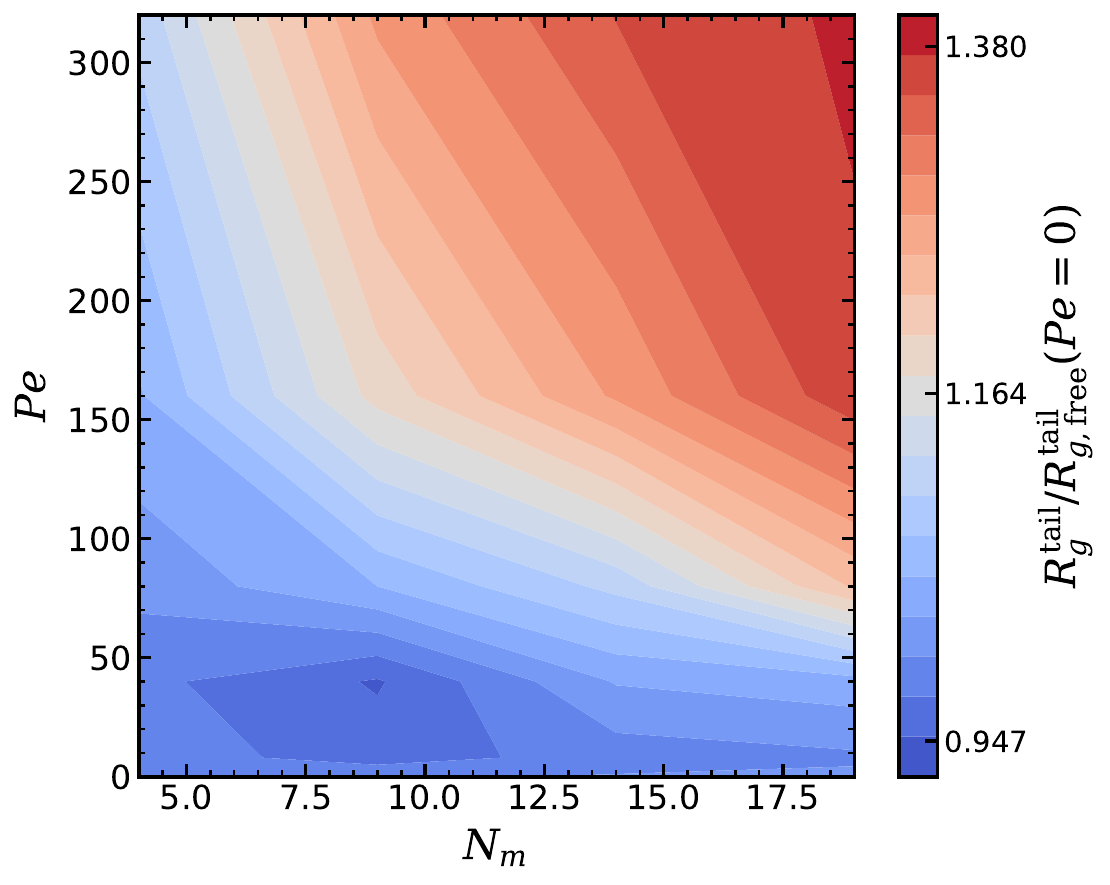}\put(-1,77){\normalsize\bfseries (a)} \end{overpic}
\hfill
\begin{overpic}[width=0.47\linewidth]{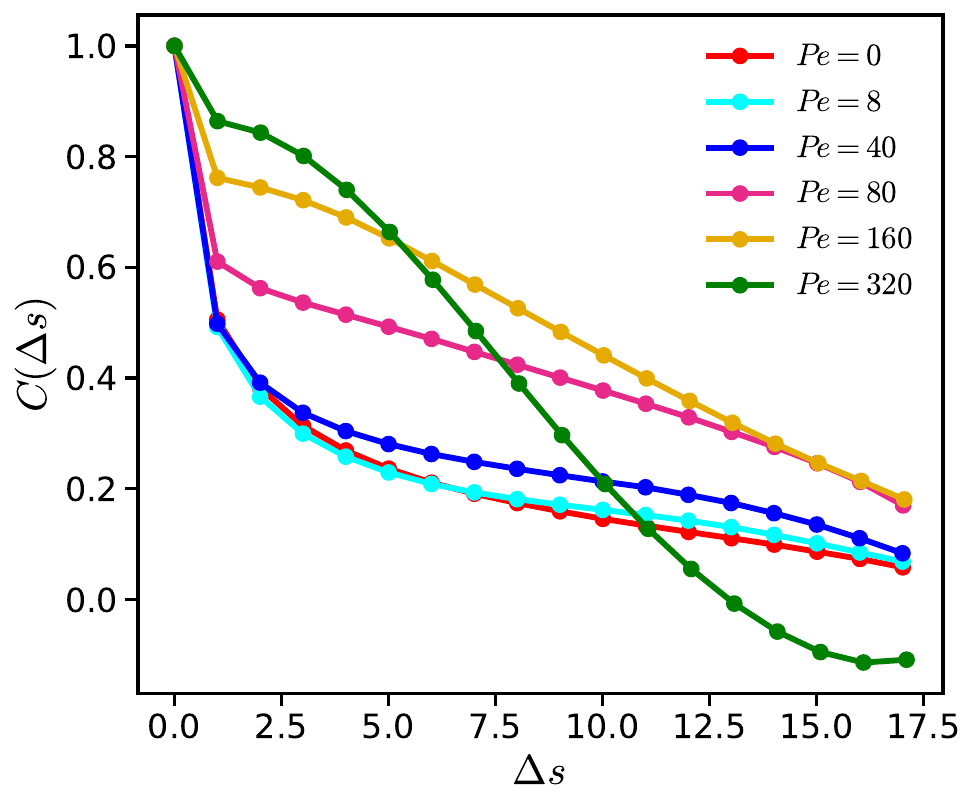}\put(-1,80){\normalsize\bfseries (b)} \end{overpic}

\caption{(a) Heat map of the scaled radius of gyration $R_g^\mathrm{tail} / R_{g,\mathrm{free}}^\mathrm{tail}(Pe=0)$ of the passive polymer tail in the $(Pe, N_m)$ plane at $\phi = 0.1$ and $\epsilon_{aa} = 32\,k_BT$. The radius of gyration is normalised by the equilibrium value of isolated molecule at $Pe = 0$ for each $N_m$. Values greater than unity indicate activity-driven stretching of the tail, while values less than unity indicate compression or coiling relative to the passive reference state. (b) Spatial bond-bond correlation function $C(\Delta s)$ of the passive polymer tail as a function of contour separation $\Delta s$ for different P\'eclet numbers at $N_m = 19$, $\phi = 0.1$, and $\epsilon_{aa} = 32\,k_BT$.}
    \label{fig:rg_heatmap}
\end{figure*}

\subsection{Conformational response of the polymer tails}

Although self-propulsion acts exclusively on the colloidal heads, forces transmitted through the head–tail bonds can alter the conformations of the attached passive polymer tails. To characterize their conformational response, we examine the radius of gyration and tangent–tangent correlations along the tail contour. The radius of gyration, $R_g^{\mathrm{tail}}$, is calculated using only the passive monomers, excluding the colloidal head. To compare relative chain dimensions across tail lengths, we normalize the radius of gyration by its value for an isolated molecule in the absence of activity, $R_{g,\mathrm{free}}^{\mathrm{tail}}(Pe=0)$, evaluated separately for each $N_m$.

Figure~\ref{fig:rg_heatmap}(a) shows the normalized radius of gyration as a function of $Pe$ and $N_m$ at $\phi=0.1$ and $\epsilon_{aa}=32k_BT$. At weak activity, the ratio remains close to unity, with a slight reduction for some chain lengths, indicating relatively small changes in the overall polymer dimensions even when multiple molecules interact. As activity increases, the tails become progressively more extended, with longer chains exhibiting a greater relative increase in $R_g^{\mathrm{tail}}$. At $Pe=320$, the normalized radius of gyration reaches approximately 1.35--1.4 for $N_m=19$, compared with considerably smaller changes for shorter tails. Interestingly, the substantial enhancement of aggregation at weak activity occurs with little change in the overall chain dimensions, whereas the pronounced extension at higher propulsion strengths accompanies a reduction in aggregate size. The same trend holds at the other attraction strengths and area fractions (Figure S6).

To investigate how these conformational changes are reflected in the organization of polymer segments, we calculate the spatial bond-bond correlation function,
\begin{equation}
C(\Delta s)= \frac{1}{N_m-\Delta s -1}\left\langle\sum_{s=1}^{N_m-\Delta s - 1}\hat{\bm{t}}(s)\cdot\hat{\bm{t}}(s+\Delta s)\right\rangle,
\end{equation}
where $\hat{\boldsymbol{t}}(s)$ is the unit vector along the bond joining monomers $s$ and $s + 1$ and $\Delta s$ denotes the contour separation between bonds. Figure~\ref{fig:rg_heatmap}(b) presents $C(\Delta s)$ for $N_m=19$ at different propulsion strengths. In the passive system, the correlations decay rapidly with contour separation, consistent with a flexible polymer backbone. The curves at $Pe=0$ and 8 nearly overlap, in agreement with the weak variation in the radius of gyration. At higher activity, particularly $Pe=80$ and 160, the correlations become stronger and extend over larger contour separations, indicating more persistent alignment of backbone segments. This behavior is consistent with the increased spatial extension of the passive tails observed in Fig.~\ref{fig:rg_heatmap}(a). Enhanced backbone alignment has also been reported for passive chains pulled by an active end bead~\cite{sappl2025locally}.

At the highest activity, $Pe=320$, nearby backbone segments show the strongest alignment, but the correlation decreases more rapidly at larger separations and eventually becomes negative at the largest contour separations. These negative correlations indicate an increased tendency for widely separated backbone segments to adopt opposing orientations, consistent with pronounced curvature or partial bending. The increase in $R_g^{\mathrm{tail}}$ is compatible with this behavior, since a chain can extend relative to its passive reference while bending around an aggregate. The configurations in Fig. S2 illustrate such curved tails at aggregate boundaries. The peripheral organization of the passive tails can sterically shield the attractive colloidal cores, hindering close approaches and coalescence between neighboring aggregates. This mechanism contributes to the suppression of aggregate growth at high activity, particularly for longer polymer tails.

Temporal bond auto-correlations provide complementary evidence of coupling between the tails and aggregate motion (Figure S7 and S8). Following a rapid initial relaxation, stationary clusters retain orientational correlations over the plotted interval, rotating and spinning aggregates exhibit oscillatory reorientation, and living clusters decorrelate rapidly. Because these correlations are evaluated in the laboratory frame, they include collective rotation as well as internal conformational relaxation.
    
\begin{figure*}[h!]
\centering
\begin{overpic}[width=0.48\linewidth]{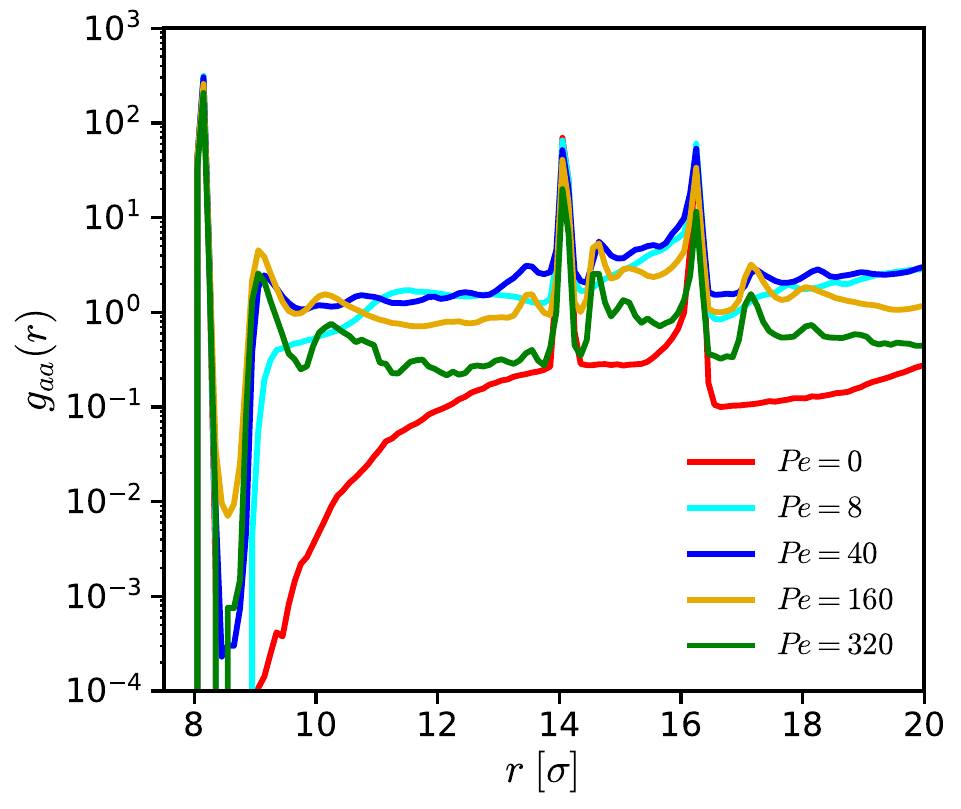}\put(-1,80){\normalsize\bfseries (a)} \end{overpic}
\begin{overpic}[width=0.48\linewidth]{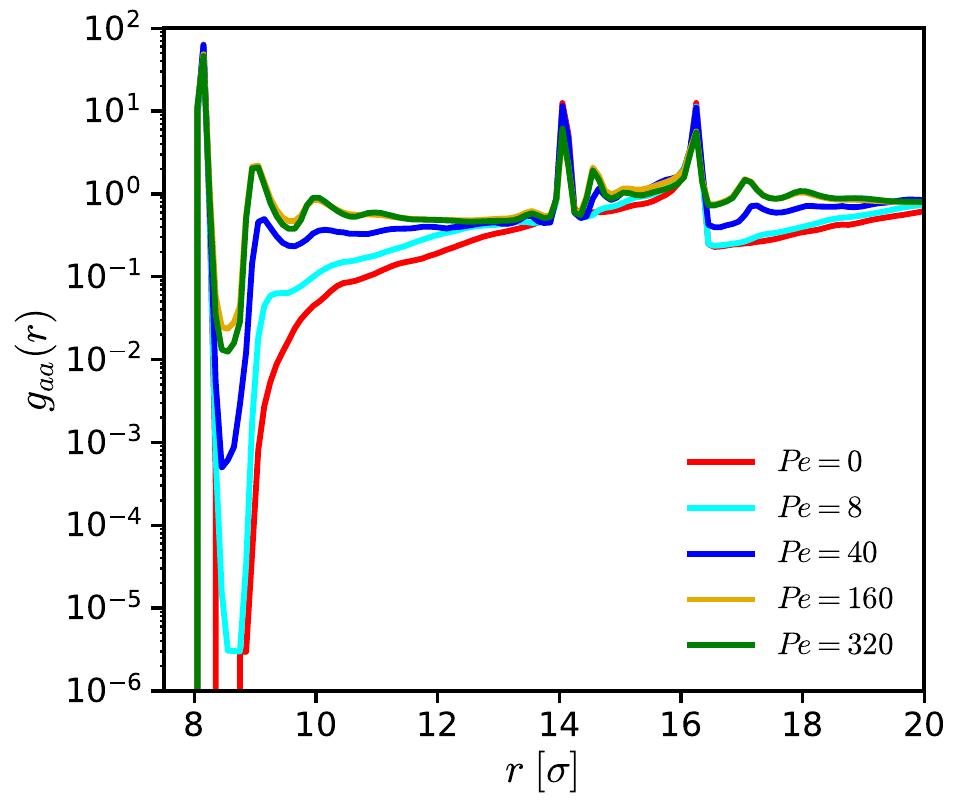}\put(-1,80){\normalsize\bfseries (b)} 
\end{overpic}
\caption{Radial distribution function $g_{aa}(r)$ of the colloidal heads as a function of head--head separation $r$ at $\epsilon_{aa} = 32\,k_BT$ for (a) $\phi = 0.1$, $N_m = 14$; (b) $\phi = 0.5$, $N_m = 14$ with P\'{e}clet numbers $Pe = 0, 8, 40, 160, 320$ as indicated in the legend. $g_{aa}(r)$ is computed from head--head pair distances and
averaged over all colloid pairs and simulation trajectories.}
\label{fig:rdf_plots}
\end{figure*}

\subsection{Structural organization of the assembled states}

We examine the internal structural organization of the different assemblies through the head–head radial distribution function $g_{aa}(r)$, the mean contact coordination, and local bond-orientational order parameter. Figure~\ref{fig:rdf_plots} shows $g_{aa}(r)$ for polymer length $N_m=14$ and selected area fractions at $\epsilon_{aa}=32k_BT$. Irrespective of activity, the distributions exhibit a pronounced nearest-neighbor peak at $r\simeq8.1\sigma$, close to the minimum of the head–head interaction, $r_{\min}=\Delta_{aa}+2^{1/6}\sigma\simeq8.12\sigma$. Additional prominent peaks near $14.1\sigma$ and $16.2\sigma$ correspond approximately to $\sqrt{3}r_{\min}$ and $2r_{\min}$, consistent with locally triangular arrangements. While these peaks persist across the investigated conditions, their relative prominence and the correlations between successive coordination shells change considerably with activity and polymer length.

At $\phi=0.1$, $g_{aa}(r)$ exhibits well-defined coordination-shell peaks in the passive system, with strongly depleted regions between them. Weak and intermediate activity increase the population of separations between these peaks as larger aggregates form. At stronger propulsion, the correlations beyond the nearest-neighbor shell become less pronounced, consistent with the fragmentation and rearrangement of the large aggregates. At $\phi=0.5$, where substantial aggregation already occurs without propulsion, $g_{aa}(r)$ reveal pronounced changes in local packing even while large aggregates persist. Increasing propulsion reduces the deep depletion immediately beyond the contact peak and broadens the distribution of local separations. The persistence of the contact peak alongside these changes indicates the relative arrangement of attractive colloidal heads without necessarily eliminating their nearest-neighbor contacts.

\begin{figure*}[h!]
\centering
\begin{overpic}[width=0.48\linewidth]{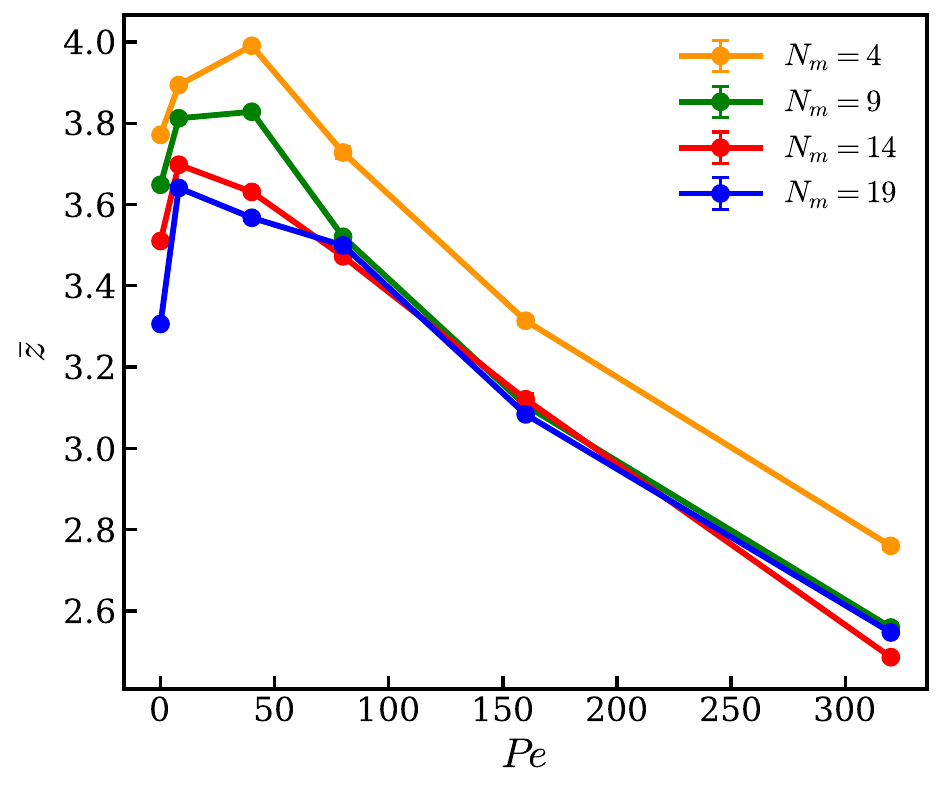}\put(-1,80){\normalsize\bfseries (a)} \end{overpic}
\hfill
\begin{overpic}[width=0.48\linewidth]{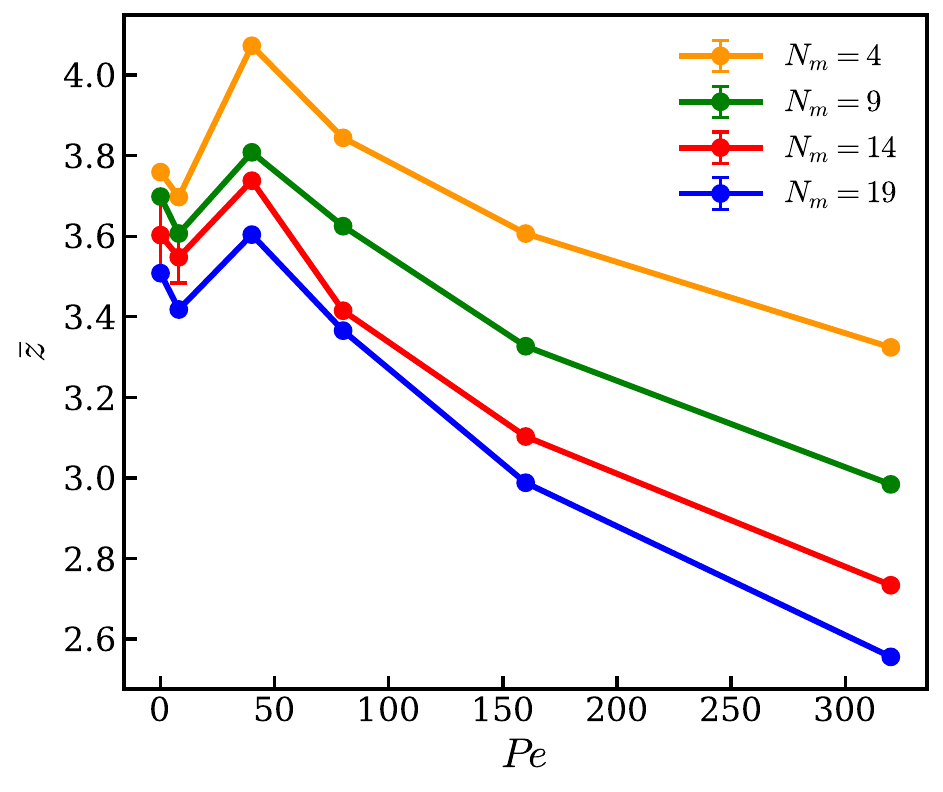}\put(-1,80){\normalsize\bfseries (b)} \end{overpic}
\caption{Mean coordination number $\bar{z}$ as a function of P\'{e}clet number $Pe$ for polymer tail lengths $N_m = 4, 9, 14, 19$ at $\epsilon_{aa} = 32\,k_BT$, for area fractions (a)~$\phi = 0.1$ and (b)~$\phi = 0.5$. $\bar{z}$ is defined as the average number of colloidal neighbors
within a cutoff distance defined by the first minimum of $g_{aa}(r)$.}
\label{fig:coordination}
\end{figure*}

To quantify the local connectivity of the colloidal heads, we calculate the mean coordination number, $\bar{z}$, defined as the average number of neighboring heads within the first minimum of the radial distribution function,
\begin{equation}
\bar{z} =\left\langle\frac{1}{N}\sum_{i=1}^{N}\sum_{j\neq i}\Theta(r_c-r_{ij})\right\rangle,
\label{eq:coordination}
\end{equation}
where $r_{ij}$ is the separation between colloidal heads $i$ and $j$, and $r_c\simeq8.45\sigma$ is the cutoff corresponding to the first minimum of $g_{aa}(r)$. The angular brackets denote averaging over sampled configurations. Figure~\ref{fig:coordination} shows the variation of $\bar{z}$ with $Pe$ for different polymer lengths. At $\phi=0.1$, weak activity increases the mean coordination number relative to the passive system, consistent with the enhanced aggregation discussed earlier. For shorter tails, $\bar{z}$ reaches a maximum at $Pe=40$, whereas for longer tails the maximum occurs at $Pe=8$. Beyond these activity ranges, $\bar{z}$ decreases substantially, reflecting the progressive loss of neighboring colloidal contacts as the aggregates fragment. At $\phi=0.5$, the initial response is different with a slight decrease in $\bar{z}$ at $Pe=8$ for all polymer lengths before increasing to a maximum around $Pe=40$. This recovery is most pronounced for shorter tails, indicating that moderate propulsion facilitates local rearrangements and increases the number of neighboring colloids even when the overall aggregation number remains nearly unchanged. At stronger driving, $\bar{z}$ decreases for all polymer lengths, with longer tails generally exhibiting lower coordination. Notably, the mean coordination remains well below six even when the aggregates are strongly connected, indicating that the colloidal structures retain substantial undercoordinated regions rather than forming uniformly packed triangular arrays. The relatively low coordination is consistent with the open head networks and polymer-containing gaps visible in the configurations in Figs. S2--S4.

\begin{figure}[h!]
    \centering
    \includegraphics[width=0.48\linewidth]{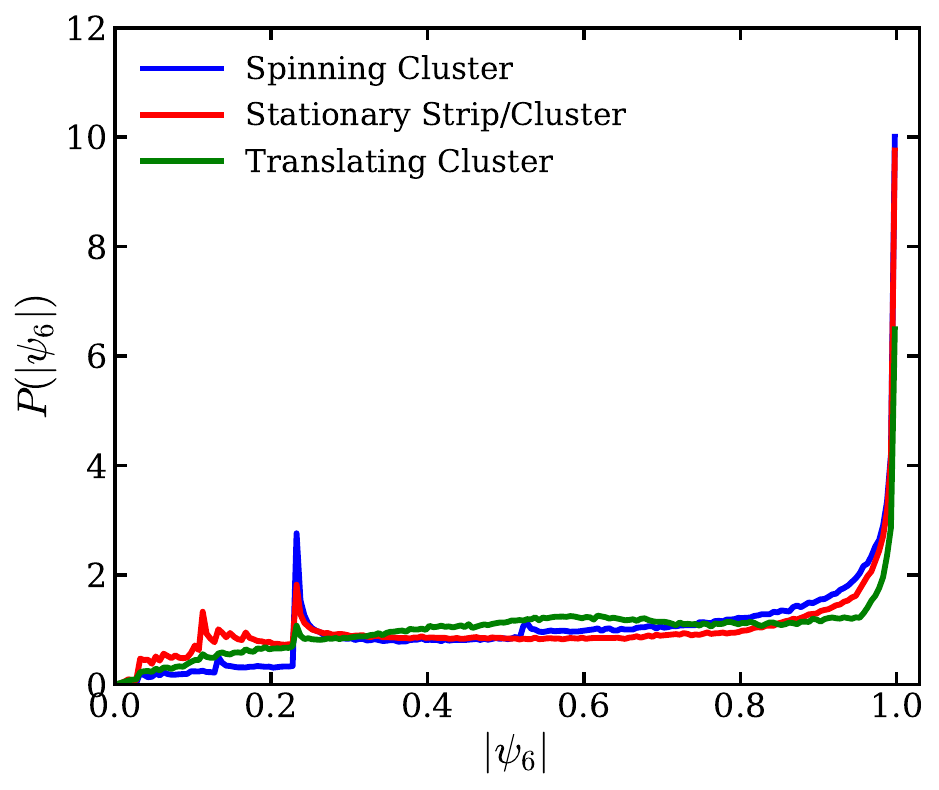}
    \caption{Probability distribution $P(|\psi_6|)$ of the magnitude of the local hexatic bond-orientational order parameter for three representative assembled phases at $\phi = 0.1$, $\epsilon_{aa} = 32\,k_BT$ and $N_m = 14$: stationary strip ($Pe = 0$), translating cluster ($Pe = 8$), and spinning cluster ($Pe = 320$).}
\label{fig:hexatic_order}
\end{figure}

While the radial distribution function and coordination number characterize positional correlations and local contact connectivity, they do not fully describe the angular arrangement of neighboring colloids. To examine this aspect, we calculate the local sixfold bond-orientational order parameter~\cite{arif2025impact,tung2015micro,digregorio2025transverse},
\begin{equation}
\psi_{6,j}=\frac{1}{N_j}\sum_{k=1}^{N_j}e^{6i\theta_{jk}},
\label{eq:psi6}
\end{equation}
where $N_j$ is the number of neighbors of colloid $j$ and $\theta_{jk}$ is the angle between the bond connecting colloids $j$ and $k$ and a fixed reference axis. The magnitude $|\psi_{6,j}|$ characterizes the sixfold angular symmetry of the neighboring bonds, with values approaching unity when their orientations are compatible with a locally hexagonal arrangement, even if fewer than six neighbors are present. Figure~\ref{fig:hexatic_order} and S13 compares the probability distributions $P(|\psi_6|)$ for representative stationary strip-like, translating, and spinning aggregates at $\phi=0.1$ and $\epsilon_{aa}=32k_BT$. The stationary clusters exhibit a pronounced peak near $|\psi_6|=1$, reflecting a strong preference for locally sixfold-compatible bond orientations despite their irregular overall morphology. The translating aggregates have a substantially broader distribution, with increased weight at intermediate values and a comparatively weaker peak near unity. Interestingly, the spinning aggregates recover a prominent peak near unity, comparable to the stationary structures, but also exhibit a secondary peak at lower $|\psi_6|$. This suggests the coexistence of locally aligned and more distorted environments within the spinning assemblies. Collective spin or rotation can therefore preserve strong local triangular organization, whereas the representative translating cluster state accommodates a more heterogeneous arrangement of neighboring colloids.

\begin{figure*}[h!]

\begin{overpic}[width=0.49\linewidth]{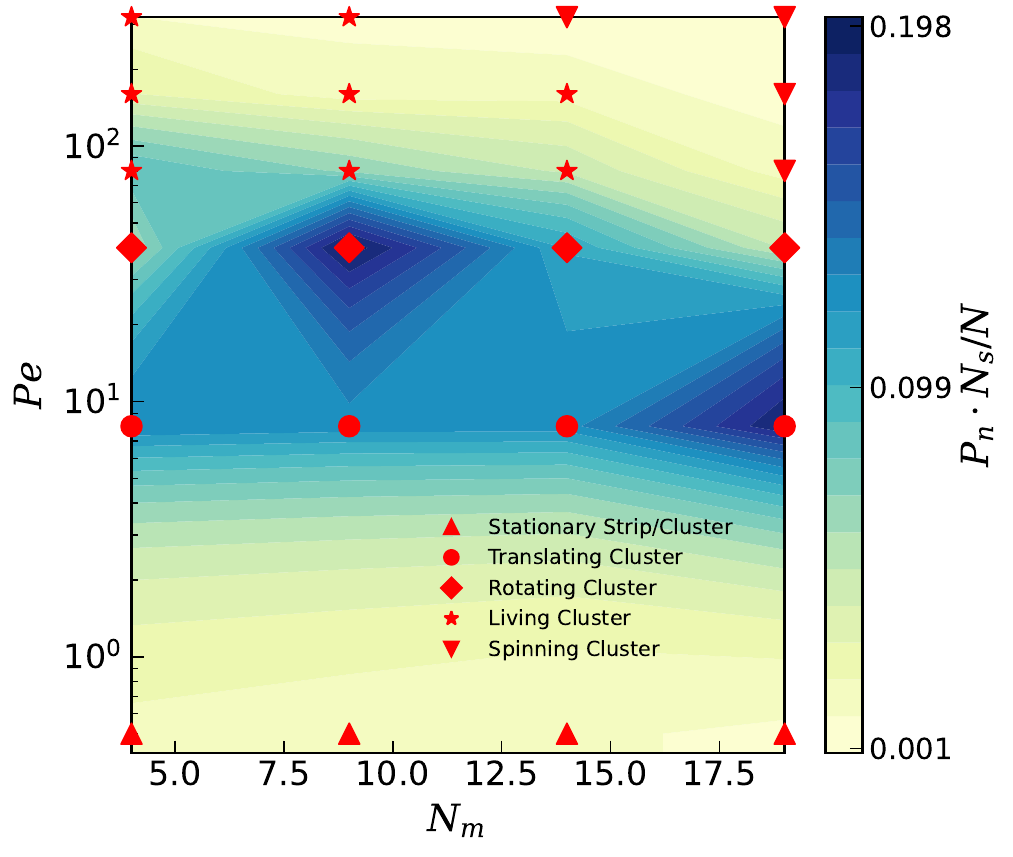}\put(-1,80){\normalsize\bfseries (a)} \end{overpic}
\begin{overpic}[width=0.49\linewidth]{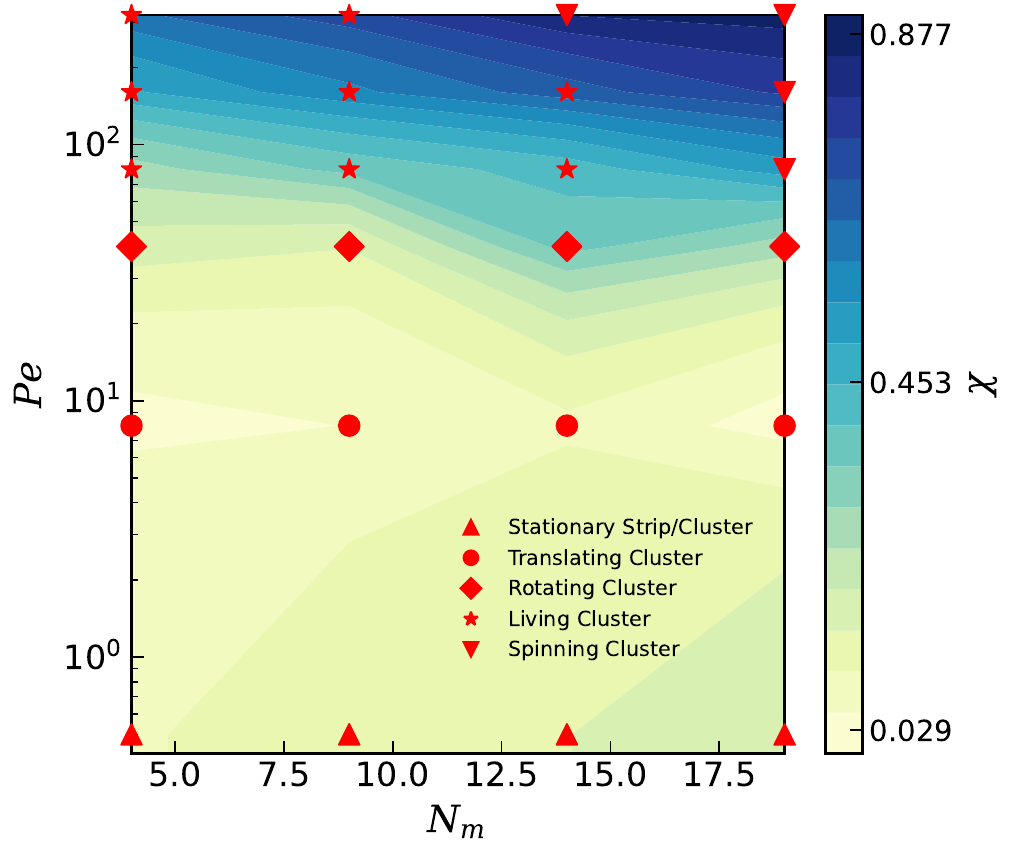}\put(-1,80){\normalsize\bfseries (b)} \end{overpic}

\caption{Heat maps in the $(Pe, N_m)$ plane at $\phi = 0.1$ and $\epsilon_{aa} = 32\,k_BT$ of (a)~the weighted cluster polarization $P_n^{\mathrm w}$ and (b)~the tangential alignment parameter $\chi$, overlaid with the same phase-state symbols as in Fig.~\ref{fig:phase_digram}. The P\'{e}clet number axis is shown on a logarithmic scale. Since $\text{Pe} = 0$ (passive limit) cannot be displayed on a logarithmic axis, it is plotted at a representative position of $\text{Pe} = 0.42$ for visualisation purposes only.}
\label{fig:propulsion_alignment}
\end{figure*}

\subsection{Propulsion alignment and collective dynamics}

Since self-propulsion acts along the instantaneous head--tail axis of each tethered molecule, the collective motion of an aggregate depends on both the alignment of individual propulsion directions and their spatial arrangement within the assembly. We characterize these features using the mean polarization $P_n$ and the tangential alignment parameter $\chi$, defined as
\begin{equation}
P_n = \left\langle\frac{1}{N_c}\left|\sum_{i\in c}\hat{\bm{n}}_i\right|\right\rangle,
\qquad
\chi =\left\langle\frac{1}{N_c}\left|\sum_{i\in c}\left(\hat{\bm{r}}_i\times\hat{\bm{n}}_i\right)\right|\right\rangle.
\label{eq:Pchi}
\end{equation}
Here, $\hat{\bm{n}}_i$ is the unit propulsion direction of colloid $i$, $\hat{\bm{r}}_i$ is its radial unit vector measured from the aggregate center, $N_c$ is the number of heads in aggregate $c$. The angular brackets denote averaging over aggregates and sampled steady-state configurations. The polarization $P_n$ measures the degree of the directional bias within an aggregate, whereas $\chi$ characterizes coherent tangential alignment of propulsion directions around the aggregate center. Taking the absolute value after summing the tangential components makes $\chi$ sensitive to their common sense of circulation without distinguishing clockwise from counterclockwise organization. To relate directional alignment to the extent of aggregation, we introduce the weighted polarization $P_n^{\mathrm w}=P_n\bar{N}_s/N$ using the mean aggregation number $\bar{N}_s$. This quantity emphasizes states in which appreciable total polarization accompanies the aggregates. The unweighted polarization is presented in Figure S14.

Figure~\ref{fig:propulsion_alignment} shows $P_n^{\mathrm w}$ and $\chi$ in the $Pe$--$N_m$ plane at $\phi=0.1$ and $\epsilon_{aa}=32k_BT$. In the passive stationary strips, the weighted polarization is small as the colloids form relatively small aggregates. Although individual clusters exhibit finite unweighted head--tail alignment, the small factor $\bar{N}_s/N$ limits the resulting $P_n^{\mathrm w}$. Introducing weak propulsion at $Pe=8$ promotes the formation of large aggregates, substantially increasing the weighted polarization even though the bare polarization does not increase uniformly. The enhanced $P_n^{\mathrm w}$ therefore reflects directional alignment within assemblies containing a substantial fraction of the colloids. Its largest value in the translating-cluster regime occurs for $N_m=19$. The small values of $\chi$ in this regime indicate weak coherent tangential organization, consistent with predominantly translational motion. At $Pe=40$, the rotating aggregates retain appreciable weighted polarization, while their tangential alignment increases relative to the translating states. The simultaneous presence of a polar component and tangential organization is consistent with the combination of translation and rotation observed in these aggregates. At stronger propulsion, $P_n^{\mathrm w}$ decreases markedly as the assemblies become smaller. This decrease does not imply a general loss of polarization within individual clusters. The unweighted map shows appreciable, and in several cases increased, polarization in the livin regime, particularly for $N_m=4$, 9, and 14 at $Pe=80$--160. Individual aggregates can therefore retain a directional bias while particle exchange and structural rearrangements continually alter their composition and motion. Meanwhile, $\chi$ generally increases with activity and reaches its largest values in the strongly driven spinning states. For longer tails, these states combine strong tangential alignment with reduced bare polarization, consistent with substantial cancellation of the propulsion directions in their vectorial sum and predominantly rotational motion. The comparison of the two maps thus reveals how the organization of propulsion directions changes with activity and polymer tail length, giving rise to different combinations of translational and rotational motion.

The temporal evolution of propulsion orientations provides further insight into these collective states. The directional autocorrelation functions presented in Figs. S17 and S18 of the Supporting Information exhibit slowly varying oscillatory correlations for translating aggregates and more regular periodic oscillations for rotating aggregates. The former are consistent with gradual changes in the direction of collective translation, whereas the latter indicate persistent rotational reorientation accompanying the enhanced tangential alignment observed in Fig.~\ref{fig:propulsion_alignment}(b). Living aggregates exhibit more rapidly decaying correlations, consistent with the loss of directional persistence during particle exchange and structural rearrangement. We next examine how these distinct modes of collective motion are reflected in the mean-squared displacements of individual colloids.

\begin{figure}[h!]
    \centering
    \includegraphics[width=0.48\linewidth]{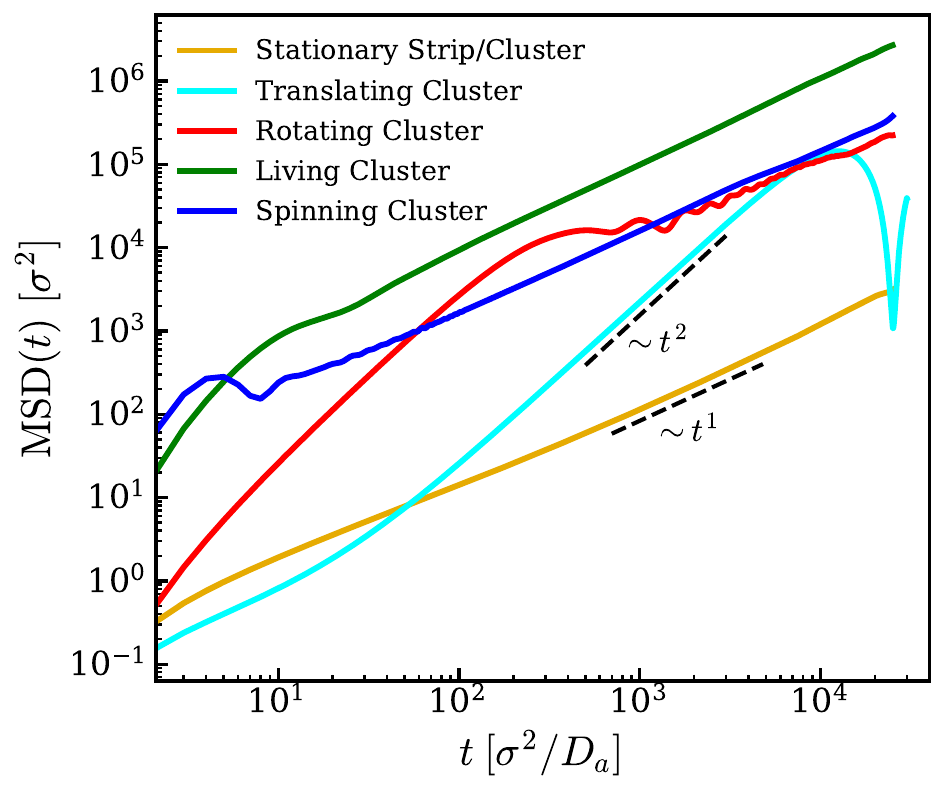}
\caption{Mean-squared displacement (MSD) of the colloids as a function of lag time $t$ for five representative collective states at $\phi = 0.1$ and $\epsilon_{aa} = 32\,k_BT$: stationary strip/cluster ($Pe = 0$, $N_m = 14$), translating cluster ($Pe = 8$, $N_m = 14$), rotating cluster ($Pe = 40$, $N_m = 14$), living cluster ($Pe = 160$, $N_m = 14$), and spinning cluster ($Pe = 320$, $N_m = 14$), as indicated in the legend. The average is taken over all colloids and multiple time origins. Dashed lines show power-law fits $\mathrm{MSD}(t) \propto t^{\alpha}$, with $\alpha=2$ for ballistic motion and $\alpha=1$ for diffusive motion.}
\label{fig:msd}
\end{figure}

We calculate the mean-squared displacement (MSD) of the colloidal heads, defined as
\begin{equation}
\mathrm{MSD}(t) = \left\langle \left( \bm{r}_i(t+t_0) - \bm{r}_i(t_0) \right)^2 \right\rangle_{i,t0}
\end{equation}
where $\bm{r}_i(t)$ denotes the position of colloid $i$, and the average is taken over all colloids and different time origins. Figure~\ref{fig:msd} and S19 compares the MSDs of representative assembled states at $\phi=0.1$ and $\epsilon_{aa}=32k_BT$. The stationary strip and cluster states in the passive limit exhibit the smallest displacements, with a relatively slow, approximately linear increase in the MSD over the observation window. This behavior demonstrates the substantially reduced colloidal mobility compared with the actively translating aggregates. In contrast, the translating-cluster state exhibits a pronounced regime of nearly ballistic growth, $\mathrm{MSD}(t)\sim t^2$, over intermediate times, consistent with coherent translational motion. At longer lag times, the MSD deviates from this scaling, reaches a maximum, and subsequently oscillates. This nonmonotonic behavior reflects the gradual reorientation of the aggregates and curved trajectories, as also suggested by the long-period oscillations in the propulsion-direction autocorrelation function in Fig. S17 and S18. The rotating-cluster state initially exhibits a similarly rapid increase in the MSD, approximately following a ballistic scaling. However, this growth is interrupted at longer times, where the displacement becomes nonmonotonic and can develop pronounced oscillations. These oscillations reflect the recurring spatial motion of colloids within rotating aggregates, where particles can repeatedly and rapidly return toward previously occupied positions. The finite displacement observed alongside these oscillations is consistent with the coexistence of rotational and translational motion discussed in the propulsion alignment analysis. The corresponding MSD therefore differs substantially from that of the translating clusters, whose displacement continues to increase over a longer intermediate-time interval before turning over.

The living aggregates at higher activities exhibit a distinctly different behavior, with the largest MSD over most of the observation window. Their MSD increases approximately linearly with time, $\mathrm{MSD}(t)\sim t$, over an extended time interval, indicating diffusive motion despite the substantial spatial displacement of individual colloids. In this regime, colloids continuously detach from existing aggregates and join others, undergoing frequent changes in their local environment and propulsion direction. These rearrangements disrupt directional persistence and progressively decorrelate their motion, consistent with the rapid decay of the propulsion-direction autocorrelation shown in Fig. S17 and S18. The MSD therefore reflects extensive spatial exploration facilitated by continuous particle exchange and reorientation, rather than sustained translation along a preferred direction. Spinning aggregates, on the other hand, exhibit an initial increase in MSD followed by more frequent oscillatory variations at short and intermediate times. These features are consistent with the repeated displacement of colloids around the centers of spinning aggregates. At longer times, the MSD resumes a slower diffusive increase, indicating that the individual colloids are not completely localized even though the aggregates exhibit little sustained translation as a whole. Together with the polarization and tangential alignment measurements, these results demonstrate that colloidal motion depends not only on the spatial organization of propulsion directions but also on their temporal evolution and the continuous rearrangement of aggregates.

\begin{figure*}[h!]
\centering

\begin{overpic}[width=0.48\linewidth]{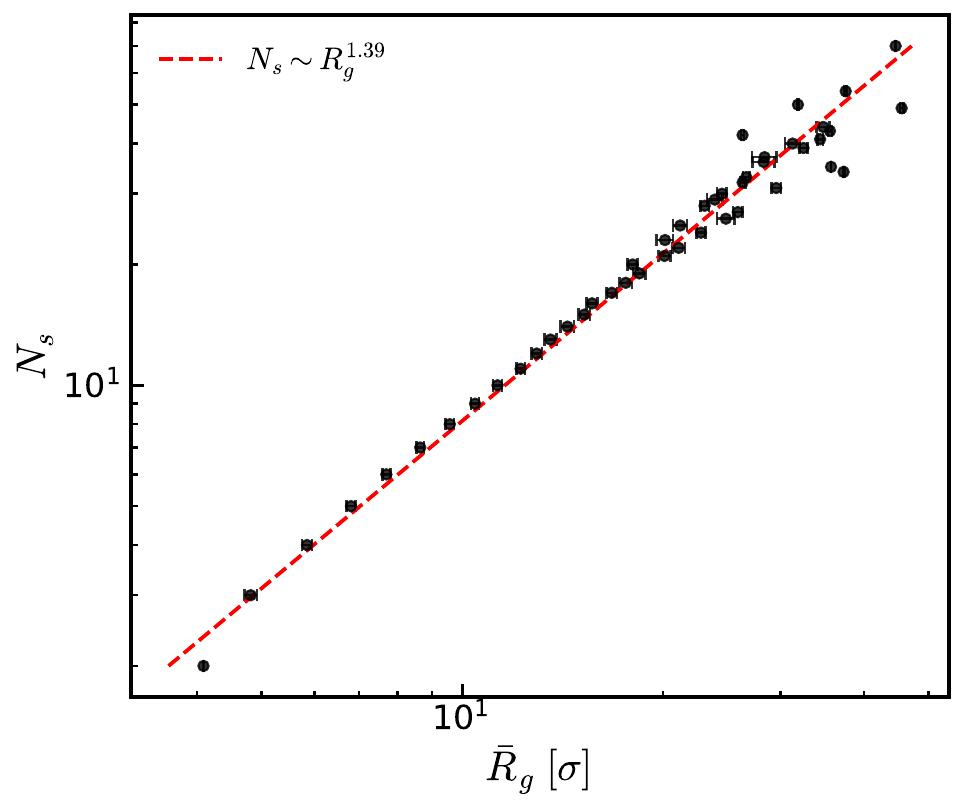}\put(-1,80){\normalsize\bfseries (a)} \end{overpic}
\hfill
\begin{overpic}[width=0.48\linewidth]{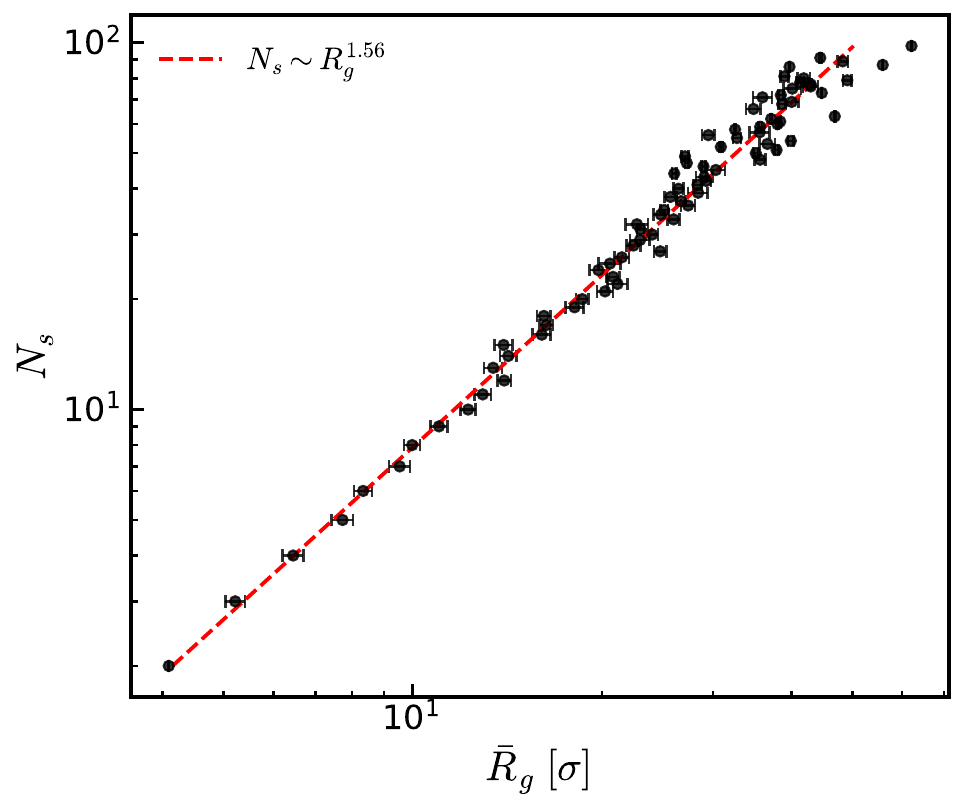}\put(-1,80){\normalsize\bfseries (b)} \end{overpic}

\caption{Scaling relation $N_s \sim R_g^{d_f}$ used to determine the effective fractal dimension $d_f$ for (a)~the stationary strip phase ($Pe = 0$, $N_m = 9$, $d_f = 1.39$) and (b)~the translating cluster phase ($Pe = 8$, $N_m = 9$, $d_f = 1.56$), both at $\epsilon_{aa} = 32\,k_BT$ and $\phi = 0.1$. Error bars indicate the standard error across multiple independent runs. The dashed red lines are power-law fits determining $d_f$.}
\label{fig:mass_size}
\end{figure*}

\subsection{Aggregate geometry and growth kinetics}

The collective states also differ in how their aggregates grow from the initial homogeneously dispersed configuration. To understand these differences, we examine the evolving geometry and coarsening kinetics of representative stationary strip-like, translating, and spinning aggregates at $\phi=0.1$ and $\epsilon_{aa}=32k_BT$. We first characterize the aggregate geometry through the relationship between aggregation number and radius of gyration. For an aggregate $k$ containing $N_k$ colloids, the radius of gyration is defined as
\begin{equation}
R_{g,k}(t)= \left[\frac{1}{N_k}\sum_{i=1}^{N_k}\left|\bm{r}_i(t)-\bm{r}_{\mathrm{cm},k}(t)\right|^2\right]^{1/2},
\end{equation}
where $\bm{r}_{\mathrm{cm},k}(t)$ denotes its center of mass. The mean radius of gyration $\bar{R}_g(N_s)$ for clusters with a given aggregation number ${N}_s$ is obtained by averaging $R_{g,k}$ over all such aggregates present in the system. The resulting values are used to determine the mass--size scaling relation
\begin{equation}
{N}_s\sim\bar{R}_g^{d_f},
\label{eq:mass_size_scaling}
\end{equation}
where $d_f$ is the effective fractal dimension. In two dimensions, $d_f=1$ corresponds to a linear arrangement of colloids, whereas $d_f=2$ represents a compact, space-filling structure. Figure~\ref{fig:mass_size} shows the mass--size scaling for stationary strip-like ($Pe=0$, $N_m=9$) and translating ($Pe=8$, $N_m=9$) aggregates. The passive strips exhibit $d_f=1.39$, consistent with their elongated and relatively open morphology. This is within the range of values $d_f \approx 1.38$--1.5 known for diffusion-limited cluster--cluster aggregation in two dimensions~\cite{meakin1983formation,kolb1983scaling}. For the translating aggregates, the exponent increases to $d_f=1.56$, indicating a more space-filling organization. This difference is consistent with the enhanced mobility of the active aggregates, which facilitates encounters and growth in different directions, as can also be observed in the snapshots in Supporting Information. The measured fractal dimensions provide the connection between aggregate mass and spatial extent required for analyzing their growth kinetics.

\begin{figure*}[h!]
\centering

\begin{overpic}[width=0.49\linewidth]{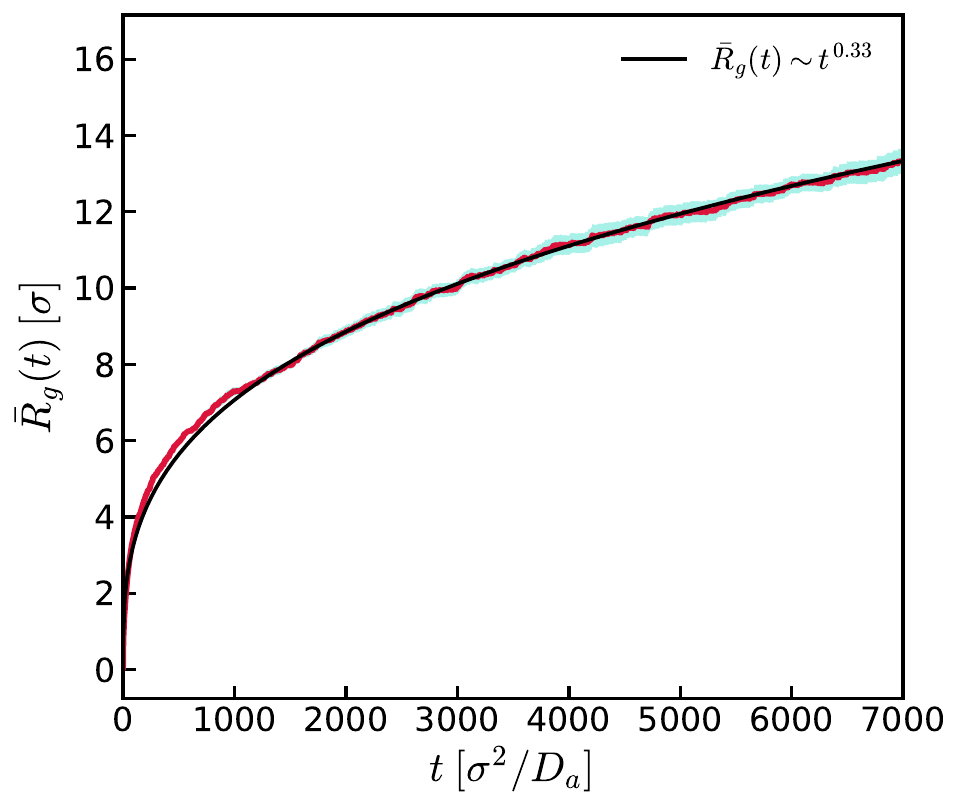}\put(-1,80){\normalsize\bfseries (a)} \end{overpic}
\begin{overpic}[width=0.49\linewidth]{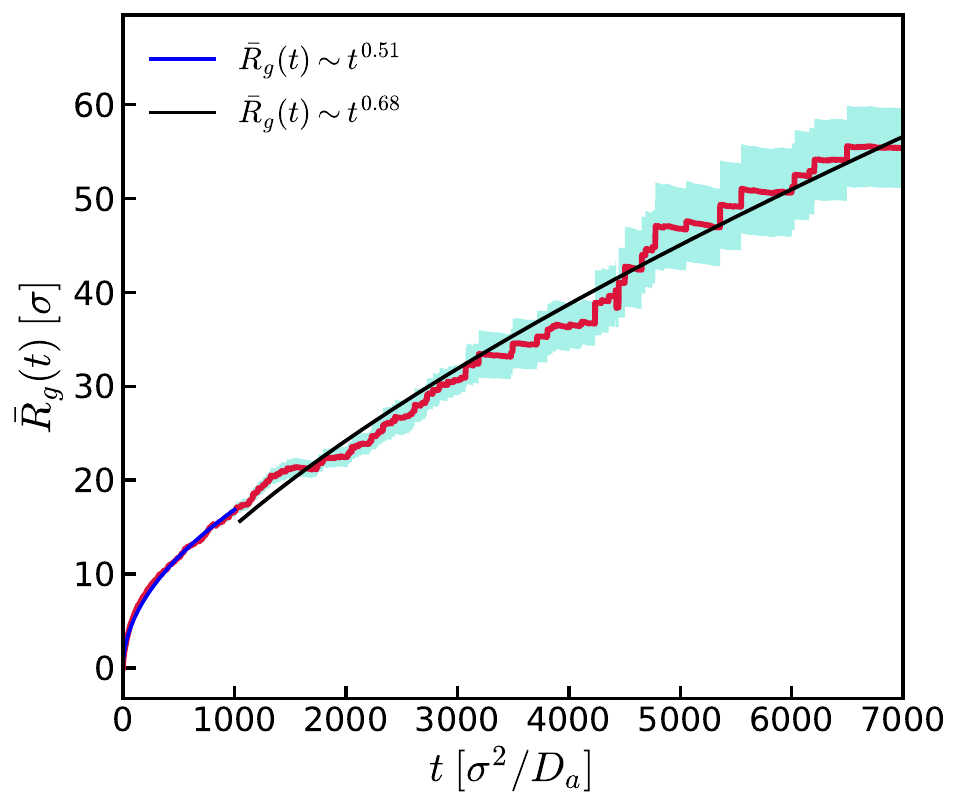}\put(-1,80){\normalsize\bfseries (b)} \end{overpic}

\begin{overpic}[width=0.49\linewidth]
{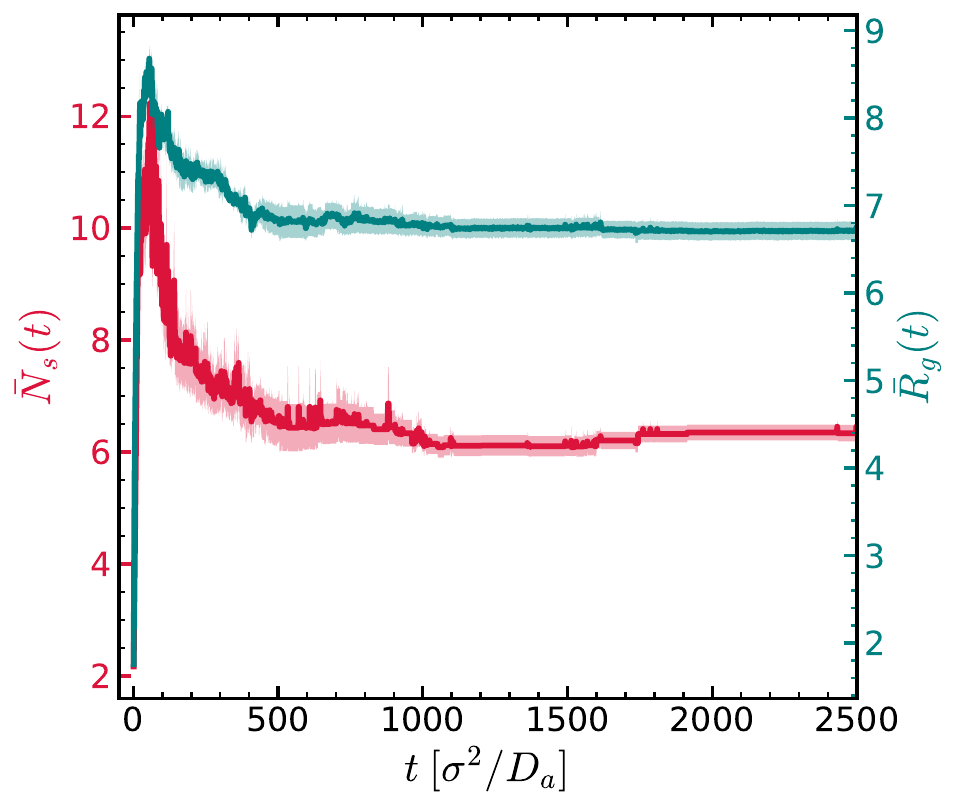}\put(-1,80){\normalsize\bfseries (c)} \end{overpic}
\begin{overpic}[width=0.49\linewidth]{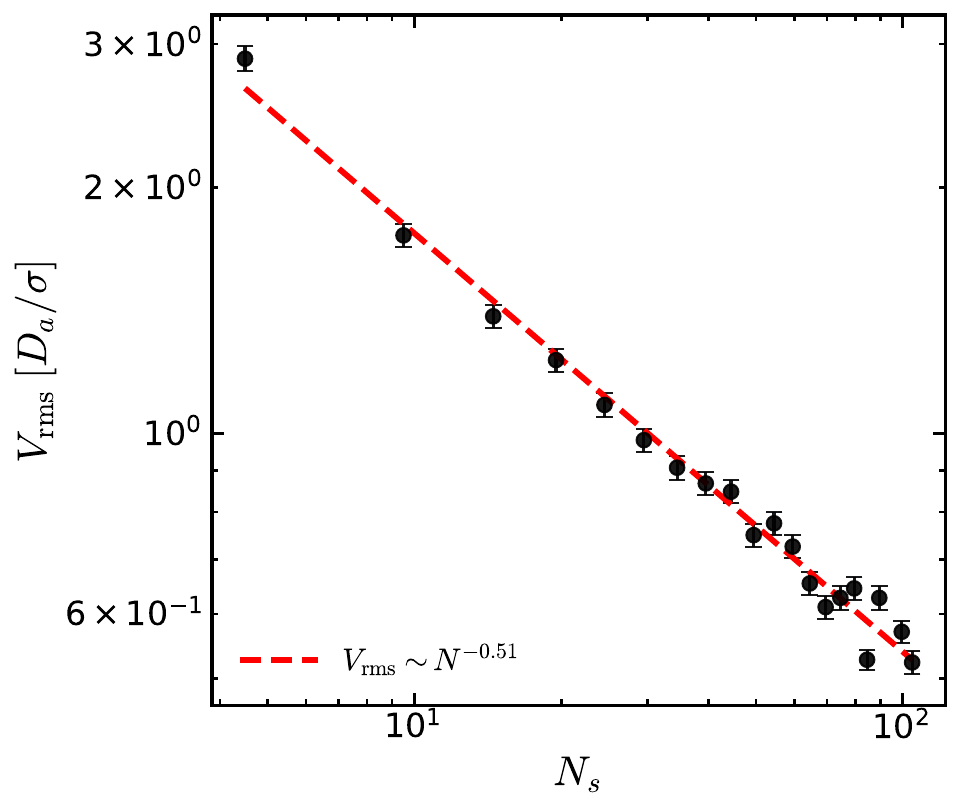}\put(-1,80){\normalsize\bfseries (d)} \end{overpic}

\caption{Growth kinetics of representative assembled states at $\epsilon_{aa} = 32\,k_BT$ and $\phi = 0.1$. Mean radius of gyration $\bar{R}_g(t)$ as a function of time for (a)~the stationary strip phase ($Pe = 0$, $N_m = 9$) and (b)~the translating cluster phase ($Pe = 8$, $N_m = 9$). The shaded teal band represents the standard error across runs. Black solid lines are power-law fits $\bar{R}_g(t) \sim t^n$, yielding $n = 0.33$ for the stationary strip and $n = 0.68$ for the translating cluster at late times. (c)~Time evolution of both the mean aggregation number $\bar{N}_s(t)$ (left axis, red) and the mean radius of gyration $\bar{R}_g(t)$ (right axis, teal) for the spinning cluster phase ($Pe = 320$, $N_m = 19$), showing non-monotonic kinetics. (d)~Root-mean-square cluster velocity $V_{\mathrm{rms}}$ as a function of cluster aggregation number $N_s$ for the translating cluster phase ($Pe = 8$, $N_m = 9$). The dashed red line is a power-law fit
$V_{\mathrm{rms}} \sim N_s^{-\beta}$ with $\beta = 0.51$. Shaded bands and error bars show the spread over the independent runs.}
\label{fig:Rg_growth}
\end{figure*}

Figure~\ref{fig:Rg_growth}(a--c) compares the temporal evolution of the aggregates in the three representative states. The stationary strips exhibit gradual growth of their average size following $\bar{R}_g(t)\sim t^{0.33}$ over the fitted interval. For the translating clusters a fit of $\bar{R}_g(t) = A t^{n}$ over the initial time window, $1 \le t \le 1000\,\sigma^{2}/D_a$, gives $n = 0.51$, and the growth is faster at late times, with $n \simeq 0.68$ for $t \ge 1000\sigma^{2}/D_a$. The stepwise increases at later times correspond to individual merger events as the number of remaining aggregates becomes small. The mean aggregation number grows as $\bar{N}_s(t) \sim t^{m}$ with $m = 0.5$ for the strips and $m = 1.03$ for the translating clusters over the whole time window (Figure~S20). In contrast, the spinning-cluster state ($Pe = 320$, $N_m = 19$) exhibits a nonmonotonic evolution of both average aggregate number $\bar{N}_s(t)$ and aggregate size $\bar{R}_g(t)$. Initially, attractive interactions between the colloidal heads promote the formation of relatively large aggregates, resulting in a rapid increase in both quantities. However, the strong active driving at $Pe=320$ eventually destabilizes these aggregates, causing them to fragment into smaller structures, as reflected by the subsequent decrease in $\bar{N}_s(t)$ and $\bar{R}_g(t)$. The passive polymer tails, which develop curved conformations at high activity, tend to surround and shield the attractive colloidal cores, creating a steric barrier that hinders further coalescence as described above. This tail-mediated protection helps maintain the resulting smaller spinning aggregates, with both $\bar{N}_s(t)$ and $\bar{R}_g(t)$ approaching approximately stationary values at longer times. Thus, while the passive and translating states exhibit sustained coarsening, the spinning regime is characterized by initial aggregation followed by fragmentation to a finite stationary size.

The increased growth rate of translating aggregates suggests an important role of their translational mobility. Figure~\ref{fig:Rg_growth}(d) shows the root-mean-square velocity of the cluster center of mass, $V_{\mathrm{rms}}$, measured from displacements over a lag time $0.25\sigma^2/D_a$, as a function of aggregation number. It follows
\begin{equation}
V_{\mathrm{rms}}\sim{N}_s^{-\beta},
\qquad \beta\simeq 0.51,
\label{eq:velocity_scaling}
\end{equation}
indicating a systematic decrease in cluster velocity with increasing size. An exponent of $1/2$ is expected when the $N_s$ propulsion forces point in uncorrelated directions and their vector sum grows as $N_s^{1/2}$, whereas the total drag, which is additive in the absence of hydrodynamic interactions, grows as $N_s$. This is consistent with observed partial cancellation of the individual propulsion forces as the aggregates grow. This velocity dependence, together with the measured mass--size scaling, allows us to examine the observed growth laws using a simple kinetic framework.

We consider a characteristic growth time $\tau_g$ associated with an appreciable increase in aggregate size. If this time scales with the characteristic radius of gyration as $\tau_g\sim\bar{R}_g^z$, then
\begin{equation}
\frac{d\bar{R}_g}{dt}
\sim\frac{\bar{R}_g}{\tau_g}
\sim\bar{R}_g^{1-z}.
\end{equation}
Integration gives the growth laws $\bar{R}_g(t)\sim t^n$, $\bar{N}_s(t)\sim t^m$, with $n=1/z$, $m=d_f/z=nd_f$. The growth exponents are therefore determined by the aggregate geometry and the characteristic time scale of the coarsening process. We consider two limiting mechanisms consistent with the distinct dynamics of the passive and translating states.

For the stationary strips, the weak colloidal motion observed in the preceding MSD analysis motivates a diffusion-mediated growth description. If $n_c(t)$ denotes the number density of aggregates, conservation of the colloid population gives $n_c(t)\bar{N}_s(t)\sim\mathrm{constant}$. In two dimensions, the characteristic interaggregate separation consequently scales as
\begin{equation}
\ell(t)\sim n_c(t)^{-1/2}\sim\bar{N}_s(t)^{1/2}.
\label{eq:spacing}
\end{equation}
In the passive system the head--head bonds, of strength $32\,k_BT$, are effectively permanent on the simulated time scale, so the strips grow by diffusing and merging as whole objects. Without hydrodynamic interactions the friction of a strip is the sum of the frictions of its tethered colloids, and its diffusion coefficient therefore scales as $D_c \sim N_s^{-1}$. The time to diffuse over the spacing is
\begin{equation}
\tau_D \sim \frac{\ell^{2}}{D_c} \sim \bar{N}_s^{\,2} \sim \bar{R}_g^{\,2 d_f},
\label{eq:tauD}
\end{equation}
corresponding to $z_D = 2 d_f$, $n_D = 1/(2 d_f)$ and $m_D = 1/2$ as per our kinetic framework. Using $d_f=1.39$ gives $n_D \simeq 0.36$ and $m_D = 0.5$, close to the measured exponents $n \simeq 0.33$ and $m \simeq 0.5$.

For translating aggregates, the persistent translational motion and nearly ballistic colloidal displacement over intermediate times suggest that encounters between mobile clusters are set by drift, not diffusion. A cluster that drifts at speed $V_{\mathrm{rms}}$ meets a neighbor after it has traveled a distance of the order of spacing $\ell$, and the collision time is
\begin{equation}
\tau_B \sim \frac{\ell}{V_{\mathrm{rms}}} \sim \bar{N}_s^{\,1/2+\beta} \sim \bar{R}_g^{\,d_f(1/2+\beta)},
\label{eq:tauB}
\end{equation}
where we used Eqs.~\ref{eq:mass_size_scaling},~\ref{eq:velocity_scaling} and~\ref{eq:spacing}. This gives $z_B = d_f(1/2+\beta)$, $n_B = 1/z_B$ and $m_B = d_f/z_B = 1/(1/2+\beta)$. Using the measured velocity exponent $\beta = 0.51$ and the fractal dimension $d_f = 1.56$ we obtain $z_B \simeq 1.57$, $n_B \simeq 0.64$ and $m_B \simeq 0.99$. Because $\beta$ is close to $1/2$, the collision time is proportional to the aggregation number, $\tau_B \sim \bar{N}_s$. Equations~15 and~17 then give a constant growth rate of the aggregation number, $\bar{N}_s(t) \simeq A t$. The measured $\bar{N}_s(t)$ has this form over the whole run, with the fitted exponent $m \simeq 1.03$ (Figure~S20b). The prediction $n_B \simeq 0.64$ for $\bar{R}_g(t)$ applies once $\bar{R}_g$ and $\bar{N}_s$ are related by eq~15. Early in the run most clusters are single tethered colloids, which contribute $R_g = 0$ to the mean, and $\bar{R}_g$ stays below the value $4\sigma$ of two heads in contact until $t \approx 55\sigma^{2}/D_a$. The fit over the initial time window includes this stage and gives the lower value $n \simeq 0.51$. For $t \ge 1000\sigma^{2}/D_a$, where the mean cluster contains more than 20 colloids, $\bar{R}_g(t)$ grows with $n \simeq 0.68$, in close agreement with $n_B$.

Equation~\ref{eq:tauB} is the ballistic counterpart of Eq.~\ref{eq:tauD}. In both cases, the characteristic growth time $\tau_g$ is set by the time required for an aggregate to traverse the typical interaggregate spacing $\ell$, either through diffusion, $\tau_D\sim\ell^2/D_c$, or through directed motion, $\tau_B\sim\ell/V_{\mathrm{rms}}$. The difference in coarsening kinetics arises from the distinct size dependence of these timescales. For passive strips, $\tau_D\sim\bar{N}_s^2$ leads to a relatively large dynamic exponent $z_D=2d_f\simeq2.78$ and consequently slow coarsening. For translating clusters, the weaker size dependence, $\tau_B\sim\bar{N}_s^{1/2+\beta}\simeq\bar{N}_s$, yields a smaller dynamic exponent $z_B\simeq d_f\simeq1.57$, accounting for their faster growth. The size dependence of the cluster velocity, together with the fractal dimension of the aggregates, thus accounts for the faster coarsening of the translating state, in line with scaling arguments for coagulating active particles~\cite{cremer2014scaling}. The same kinetic framework remains applicable under other conditions, providing reasonable estimates of the growth exponents for stationary and translating aggregates with polymer tail length $N_m=14$ (Figs.~S21 and S22).

\section{Conclusions}

We have investigated the nonequilibrium self-assembly and collective dynamics of attractive active colloids, each tethered to a flexible passive polymer tail, using two-dimensional Brownian dynamics simulations. The competition between head--head attraction, head-localized propulsion, tail length, and area fraction produces a range of cluster morphologies and dynamical states. A central finding is that cluster size depends nonmonotonically on activity. At low concentration the passive system forms only small clusters; weak propulsion merges them into a single large cluster, and stronger driving breaks that cluster up again. Stronger attraction and higher concentration extend the range of propulsion over which large clusters persist, whereas longer tails generally favor smaller aggregates at high activity.

The passive polymer tails also exhibit a distinct conformational response to active driving. Their overall dimensions change little at weak propulsion, even where aggregation is strongly enhanced, whereas higher activity extends them, the more so the longer the tail. Backbone-orientational correlations further reveal that at the highest activity the tails are also curved, which shield the attractive cores and hinder further aggregation. The passive tails thus influence assembly not only through their length and excluded volume but also through their activity-dependent conformation.

The assembled structures exhibit distinct internal organization and collective dynamics. The radial distribution functions and coordination-number analyses reveal that activity modifies both the number of neighboring colloidal heads and their spatial arrangement, while the preferred head--head contact separation remains largely unchanged. Strong local sixfold-compatible bond orientations persist in both stationary and spinning aggregates despite their different dynamics. Polarization and tangential alignment measurements further distinguish the organization of propulsion directions associated with different collective states. These differences are reflected in the mean-squared displacements of individual colloids, including superdiffusive motion in translating aggregates, oscillatory behavior associated with rotation, and approximately diffusive transport in living aggregates undergoing continuous particle exchange.

The aggregate growth kinetics further highlight the connection between collective mobility and self-assembly. Stationary strips coarsen slowly, with $\bar{R}_g(t) \sim t^{0.33}$, whereas translating clusters grow considerably faster, with $\bar{R}_g(t) \sim t^{0.68}$ at late times. Both exponents are close to scaling estimates in which clusters meet by diffusion in the weak-activity case and by persistent drift in the translating case, using the independently measured fractal dimensions and the size dependence of the cluster mobility. In contrast, the strongly driven spinning aggregates undergo initial growth and fragmentation before settling at finite characteristic sizes. Sustained growth therefore depends not simply on the strength of the driving but on whether the resulting motion brings clusters together or breaks them apart.

Although the present model is restricted to two dimensions and neglects hydrodynamic interactions, the results establish how flexible polymer connectivity and localized active driving jointly regulate the structure, stability, and dynamics of nonequilibrium colloidal assemblies. The specific active-head/passive-tail architecture considered here is yet to be realized experimentally, but its essential building blocks have been demonstrated. Tadpole-like Janus nanoparticles consisting of a colloidal head attached to a single polymer chain have been synthesized~\cite{wang2020large,yang2020responsive}. Incorporating a propulsion mechanism into the colloidal head could provide an experimental realization of our model, with tail stiffness and the number of grafted chains offering additional parameters for controlling collective assembly.

\section*{Acknowledgements}

S.D. thanks ANRF India (File Number: ANRF/IRG/2024/000482/PS) and IISc for financial support.

\section*{Supporting information}

The Supporting Information contains additional plots supporting the results and discussion of the paper.

\printbibliography

@article{das2022designing,
  title={Designing active colloidal folders},
  author={Das, Shibananda and Lange, Malte and Cacciuto, Angelo},
  journal={The Journal of Chemical Physics},
  volume={156},
  number={9},
  year={2022},
  publisher={AIP Publishing}
}

@article{prathyusha2022emergent,
  title={Emergent conformational properties of end-tailored transversely propelling polymers},
  author={Prathyusha, KR and Ziebert, Falko and Golestanian, Ramin},
  journal={Soft Matter},
  volume={18},
  number={15},
  pages={2928--2935},
  year={2022},
  publisher={The Royal Society of Chemistry}
}

@article{das2021coil,
  title={The coil--globule transition in self-avoiding active polymers},
  author={Das, S and Kennedy, N and Cacciuto, A},
  journal={Soft Matter},
  volume={17},
  number={1},
  pages={160--164},
  year={2021},
  publisher={The Royal Society of Chemistry}
}

@article{bianco2018globulelike,
  title={Globulelike conformation and enhanced diffusion of active polymers},
  author={Bianco, Valentino and Locatelli, Emanuele and Malgaretti, Paolo},
  journal={Physical review letters},
  volume={121},
  number={21},
  pages={217802},
  year={2018},
  publisher={APS}
}

@article{eisenstecken2016conformational,
  title={Conformational properties of active semiflexible polymers},
  author={Eisenstecken, Thomas and Gompper, Gerhard and Winkler, Roland G},
  journal={Polymers},
  volume={8},
  number={8},
  pages={304},
  year={2016}
}

@article{farage2015effective,
  title={Effective interactions in active Brownian suspensions},
  author={Farage, Thomas FF and Krinninger, Philip and Brader, Joseph M},
  journal={Physical Review E},
  volume={91},
  number={4},
  pages={042310},
  year={2015},
  publisher={APS}
}

@article{van2016removing,
  title={Removing grain boundaries from three-dimensional colloidal crystals using active dopants},
  author={van der Meer, Berend and Dijkstra, Marjolein and Filion, Laura},
  journal={Soft Matter},
  volume={12},
  number={25},
  pages={5630--5635},
  year={2016},
  publisher={The Royal Society of Chemistry}
}

@article{das2019active,
  title={Active sculpting of colloidal crystals},
  author={Das, S and Lee Bowers, M and Bakker, C and Cacciuto, A},
  journal={The Journal of chemical physics},
  volume={150},
  number={13},
  year={2019},
  publisher={AIP Publishing}
}

@article{bricard2013emergence,
  title={Emergence of macroscopic directed motion in populations of motile colloids},
  author={Bricard, Antoine and Caussin, Jean-Baptiste and Desreumaux, Nicolas and Dauchot, Olivier and Bartolo, Denis},
  journal={Nature},
  volume={503},
  number={7474},
  pages={95--98},
  year={2013},
  publisher={Nature Publishing Group UK, London}
}

@article{theurkauff2012dynamic,
  title={Dynamic clustering in active colloidal suspensions with chemical signaling},
  author={Theurkauff, Isaac and Cottin-Bizonne, C{\'e}cile and Palacci, J{\'e}r{\'e}mie and Ybert, Christophe and Bocquet, Lydric},
  journal={Physical review letters},
  volume={108},
  number={26},
  pages={268303},
  year={2012},
  publisher={APS}
}

@article{redner2013structure,
  title={Structure and dynamics of a phase-separating active colloidal fluid},
  author={Redner, Gabriel S and Hagan, Michael F and Baskaran, Aparna},
  journal={Physical review letters},
  volume={110},
  number={5},
  pages={055701},
  year={2013},
  publisher={APS}
}

@article{fily2012athermal,
  title={Athermal phase separation of self-propelled particles with no alignment},
  author={Fily, Yaouen and Marchetti, M Cristina},
  journal={Physical review letters},
  volume={108},
  number={23},
  pages={235702},
  year={2012},
  publisher={APS}
}

@article{elgeti2013wall,
  title={Wall accumulation of self-propelled spheres},
  author={Elgeti, Jens and Gompper, Gerhard},
  journal={Europhysics Letters},
  volume={101},
  number={4},
  pages={48003},
  year={2013},
  publisher={EDP Sciences, IOP Publishing and Societ{\`a} Italiana di Fisica}
}

@article{sappl2025locally,
  title={Locally tuned hydrodynamics of active polymer chains},
  author={Sappl, Lisa and Likos, Christos N and Z{\"o}ttl, Andreas},
  journal={The Journal of Chemical Physics},
  volume={163},
  number={18},
  year={2025},
  publisher={AIP Publishing}
}

@article{akcora2009anisotropic,
  title={Anisotropic self-assembly of spherical polymer-grafted nanoparticles},
  author={Akcora, Pinar and Liu, Hongjun and Kumar, Sanat K and Moll, Joseph and Li, Yu and Benicewicz, Brian C and Schadler, Linda S and Acehan, Devrim and Panagiotopoulos, Athanassios Z and Pryamitsyn, Victor and others},
  journal={Nature materials},
  volume={8},
  number={4},
  pages={354--359},
  year={2009},
  publisher={Nature Publishing Group UK, London}
}

@article{bozorgui2010phase,
  title={Phase behavior of repulsive polymer-tethered colloids},
  author={Bozorgui, Behnaz and Sen, Maya and Miller, William L and Pamies, Josep C and Cacciuto, Angelo},
  journal={The Journal of chemical physics},
  volume={132},
  number={1},
  year={2010},
  publisher={AIP Publishing}
}

@article{das2018confined,
  title={Confined active Brownian particles: theoretical description of propulsion-induced accumulation},
  author={Das, Shibananda and Gompper, Gerhard and Winkler, Roland G},
  journal={New Journal of Physics},
  volume={20},
  number={1},
  pages={015001},
  year={2018},
  publisher={IOP Publishing}
}

@article{prymidis2015self,
  title={Self-assembly of active attractive spheres},
  author={Prymidis, Vasileios and Sielcken, Harmen and Filion, Laura},
  journal={Soft Matter},
  volume={11},
  number={21},
  pages={4158--4166},
  year={2015},
  publisher={The Royal Society of Chemistry}
}

@article{mognetti2013living,
  title={Living clusters and crystals from low-density suspensions of active colloids},
  author={Mognetti, Bortolo Matteo and {\v{S}}ari{\'c}, An{\dj}ela and Angioletti-Uberti, Stefano and Cacciuto, A and Valeriani, C and Frenkel, Daan},
  journal={Physical review letters},
  volume={111},
  number={24},
  pages={245702},
  year={2013},
  publisher={APS}
}

@article{maruyama1955continuous,
  title={Continuous Markov processes and stochastic equations},
  author={Maruyama, Gisiro},
  journal={Rendiconti del Circolo Matematico di Palermo},
  volume={4},
  number={1},
  pages={48--90},
  year={1955},
  publisher={Springer}
}

@article{redner2013reentrant,
  title={Reentrant phase behavior in active colloids with attraction},
  author={Redner, Gabriel S and Baskaran, Aparna and Hagan, Michael F},
  journal={Physical Review E—Statistical, Nonlinear, and Soft Matter Physics},
  volume={88},
  number={1},
  pages={012305},
  year={2013},
  publisher={APS}
}

@article{yang2020responsive,
  title={Responsive single-chain/colloid composite Janus nanoparticle},
  author={Yang, Liping and Xu, Jingjing and Wang, Jiawei and Lang, Fengzheng and Liu, Bing and Yang, Zhenzhong},
  journal={Macromolecules},
  volume={53},
  number={6},
  pages={2264--2270},
  year={2020},
  publisher={ACS Publications}
}

@article{wang2020large,
  title={Large scale synthesis of single-chain/colloid Janus nanoparticles with tunable composition},
  author={Wang, Jiawei and Chen, Xi and Lang, Fengzheng and Yang, Liping and Qiu, Dong and Yang, Zhenzhong},
  journal={Chemical Communications},
  volume={56},
  number={27},
  pages={3875--3878},
  year={2020},
  publisher={The Royal Society of Chemistry}
}

@article{cremer2014scaling,
  title={Scaling of cluster growth for coagulating active particles},
  author={Cremer, Peet and L{\"o}wen, Hartmut},
  journal={Physical Review E},
  volume={89},
  number={2},
  pages={022307},
  year={2014},
  publisher={APS}
}

@article{kolb1983scaling,
  title={Scaling of kinetically growing clusters},
  author={Kolb, Max and Botet, Robert and Jullien, Rmi},
  journal={Physical Review Letters},
  volume={51},
  number={13},
  pages={1123},
  year={1983},
  publisher={APS}
}

@article{meakin1983formation,
  title={Formation of fractal clusters and networks by irreversible diffusion-limited aggregation},
  author={Meakin, Paul},
  journal={Physical Review Letters},
  volume={51},
  number={13},
  pages={1119},
  year={1983},
  publisher={APS}
}

@article{mallory2019activity,
  title={Activity-enhanced self-assembly of a colloidal kagome lattice},
  author={Mallory, Stewart A and Cacciuto, Angelo},
  journal={Journal of the American Chemical Society},
  volume={141},
  number={6},
  pages={2500--2507},
  year={2019},
  publisher={ACS Publications}
}

@article{buttinoni2013dynamical,
  title = {Dynamical Clustering and Phase Separation in Suspensions of Self-Propelled Colloidal Particles},
  author = {Buttinoni, Ivo and Bialk{\'e}, Julian and K{\"u}mmel, Felix and L{\"o}wen, Hartmut and Bechinger, Clemens and Speck, Thomas},
  journal = {Phys. Rev. Lett.},
  volume = {110},
  issue = {23},
  pages = {238301},
  numpages = {5},
  year = {2013},
  month = {Jun},
  publisher = {American Physical Society},
}

@article{palacci2013living,
  title={Living crystals of light-activated colloidal surfers},
  author={Palacci, Jeremie and Sacanna, Stefano and Steinberg, Asher Preska and Pine, David J and Chaikin, Paul M},
  journal={Science},
  volume={339},
  number={6122},
  pages={936--940},
  year={2013},
  publisher={American Association for the Advancement of Science}
}

@Article{digregorio2025transverse,
AUTHOR = {Digregorio, Pasquale and Caporusso, Claudio Basilio and Carenza, Lucio Mauro and Gonnella, Giuseppe and Moretti, Daniela and Negro, Giuseppe and Semeraro, Massimiliano and Suma, Antonio},
TITLE = {Transverse Self-Propulsion Enhances the Aggregation of Active Dumbbells},
JOURNAL = {Entropy},
VOLUME = {27},
YEAR = {2025},
NUMBER = {7},
PAGES = {692},
}

@Article{arif2025impact,
    author ="Arif, Mariam and Schofield, Andrew B. and Laidlaw, Fraser H. J. and Poon, Wilson C. K. and Thijssen, Job H. J.",
    title  ="Impact of particle-size polydispersity on the quality of thin-film colloidal crystals",
    journal  ="Soft Matter",
    year  ="2025",
    volume  ="21",
    issue  ="42",
    pages  ="8122-8129",
    publisher  ="The Royal Society of Chemistry",
    doi  ="10.1039/D5SM00754B",
}

@article{howard2019struc,
    author = {Howard, Michael P. and Jadrich, Ryan B. and Lindquist, Beth A. and Khabaz, Fardin and Bonnecaze, Roger T. and Milliron, Delia J. and Truskett, Thomas M.},
    title = {Structure and phase behavior of polymer-linked colloidal gels},
    journal = {The Journal of Chemical Physics},
    volume = {151},
    number = {12},
    pages = {124901},
    year = {2019},
    month = {09},
    issn = {0021-9606},
    doi = {10.1063/1.5119359},
}

@article{xu2024dynamic,
  title={Dynamic surfactants drive anisotropic colloidal assembly},
  author={Xu, Yaxin and Jandhyala, Prabhat and Takatori, Sho C},
  journal={The Journal of Chemical Physics},
  volume={161},
  number={6},
  year={2024},
  publisher={AIP Publishing}
}

@article{sahoo2025target,
  title={Target search of a polymer with an active head},
  author={Sahoo, Rajiblochan and Saini, Arvind and Chakrabarti, Rajarshi},
  journal={Soft Matter},
  volume={21},
  number={25},
  pages={5128--5137},
  year={2025},
  publisher={The Royal Society of Chemistry}
}

@article{shen2024adsorption,
  title={Adsorption of active polymers on attractive nanoparticles},
  author={Shen, Yi-Fan and Hu, Han-Xian and Luo, Meng-Bo},
  journal={Soft Matter},
  volume={20},
  number={3},
  pages={621--628},
  year={2024},
  publisher={The Royal Society of Chemistry}
}

@article{li2023nonequilibrium,
  title={Nonequilibrium structural and dynamic behaviors of polar active polymer controlled by head activity},
  author={Li, Jia-Xiang and Wu, Song and Hao, Li-Li and Lei, Qun-Li and Ma, Yu-Qiang},
  journal={Physical Review Research},
  volume={5},
  number={4},
  pages={043064},
  year={2023},
  publisher={APS}
}

@article{hu2022dynamics,
  title={Dynamics of a two-dimensional active polymer chain with a rotation-restricted active head},
  author={Hu, Han-Xian and Shen, Yi-Fan and Wang, Chao and Luo, Meng-Bo},
  journal={Soft Matter},
  volume={18},
  number={46},
  pages={8820--8829},
  year={2022},
  publisher={The Royal Society of Chemistry}
}

@article{tung2015micro,
  title={Micro-phase separation in two dimensional suspensions of self-propelled spheres and dumbbells},
  author={Tung, Clarion and Harder, Joseph and Valeriani, Chantal and Cacciuto, Angelo},
  journal={Soft Matter},
  volume={12},
  number={2},
  pages={555--561},
  year={2015},
  publisher={The Royal Society of Chemistry}
}

@article{pilla2022competing,
  title={Competing effects of rotational diffusivity and activity on finite-sized clusters},
  author={Pilla, Ravi Thej and Mani, Ethayaraja},
  journal={Journal of Physics: Condensed Matter},
  volume={34},
  number={24},
  pages={245101},
  year={2022},
  publisher={IOP Publishing}
}

@article{mallory2016activity,
  title={Activity-assisted self-assembly of colloidal particles},
  author={Mallory, SA and Cacciuto, A},
  journal={Physical Review E},
  volume={94},
  number={2},
  pages={022607},
  year={2016},
  publisher={APS}
}

@article{mallory2018active,
  title={An active approach to colloidal self-assembly},
  author={Mallory, Stewart A and Valeriani, Chantal and Cacciuto, Angelo},
  journal={Annual review of physical chemistry},
  volume={69},
  pages={59--79},
  year={2018},
  publisher={Annual Reviews}
}

@article{bechinger2016active,
  title={Active particles in complex and crowded environments},
  author={Bechinger, Clemens and Di Leonardo, Roberto and L{\"o}wen, Hartmut and Reichhardt, Charles and Volpe, Giorgio and Volpe, Giovanni},
  journal={Reviews of modern physics},
  volume={88},
  number={4},
  pages={045006},
  year={2016},
  publisher={APS}
}

@article{abdi2025stability,
  title={Stability and Anomalous Aggregation in Suspensions of Polymer-Grafted Nanoparticles},
  author={Abdi, Masoud and Amirsadri, David and Andreu, Irene and Poling-Skutvik, Ryan},
  journal={Macromolecules},
  volume={58},
  number={22},
  pages={12154},
  year={2025}
}

@article{jin2026controlling,
  title={Controlling the Discrete Aggregation of Single-Polymer-Grafted Nanoparticles via Size-Dependent Steric Effects},
  author={Jin, Hui-Yang and Li, Bing and Sun, Zhao-Yan},
  journal={Macromolecules},
  volume={59},
  number={12},
  pages={6936--6949},
  year={2026},
  publisher={ACS Publications}
}

@article{li2020self,
  title={Self-assembly of single-polymer-tethered nanoparticle amphiphiles upon varying tail length},
  author={Li, Qingxiao and Zhu, You-Liang and Zhang, Xinhui and Xu, Kaidong and Wang, Jina and Li, Zhixin and Bao, Yun},
  journal={Nanomaterials},
  volume={10},
  number={11},
  pages={2108},
  year={2020},
  publisher={MDPI}
}

@article{li2018self,
  title={Self-assembly of giant amphiphiles based on polymer-tethered nanoparticle in selective solvents},
  author={Li, Qingxiao and Wang, Zheng and Yin, Yuhua and Jiang, Run and Li, Baohui},
  journal={Macromolecules},
  volume={51},
  number={8},
  pages={3050--3058},
  year={2018},
  publisher={ACS Publications}
}

@article{ma2015self,
  title={Self-assembly of polymer tethered molecular nanoparticle shape amphiphiles in selective solvents},
  author={Ma, Shiying and Hu, Yi and Wang, Rong},
  journal={Macromolecules},
  volume={48},
  number={9},
  pages={3112--3120},
  year={2015},
  publisher={ACS Publications}
}

\clearpage
\setcounter{page}{1}
\setcounter{figure}{0}
\setcounter{table}{0}
\setcounter{equation}{0}
\setcounter{footnote}{0}
\renewcommand{\thepage}{S\arabic{page}}
\renewcommand{\thefigure}{S\arabic{figure}}
\renewcommand{\thetable}{S\arabic{table}}
\renewcommand{\theequation}{S\arabic{equation}}

\makeSItitle

\begin{figure}[h!]
\centering
\includegraphics[width=0.8\linewidth]
{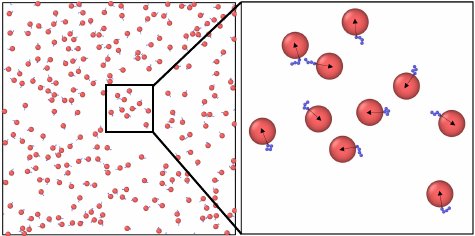}
\caption{Initial configurations of polymer-grafted active colloids at $\epsilon_{aa} = 32\,k_BT$ for $\phi = 0.1$. Each polymer consists of one large active colloidal head (red sphere, diameter $\sigma_a = 8\sigma$) with a bead-spring passive tail (smaller blue beads, diameter $\sigma_p = \sigma$) grafted to its surface; the black arrow indicates the instantaneous self-propulsion direction $\hat{n}_m$. Colloids are placed at random non-overlapping positions in a square periodic box of side $L = 350\sigma$ with periodic boundary conditions. These configurations serve as the starting point for all simulation runs.}
\label{fig:initial_configuration}
\end{figure}

\begin{figure}[h!]
\centering 
\includegraphics[width=0.8\linewidth]{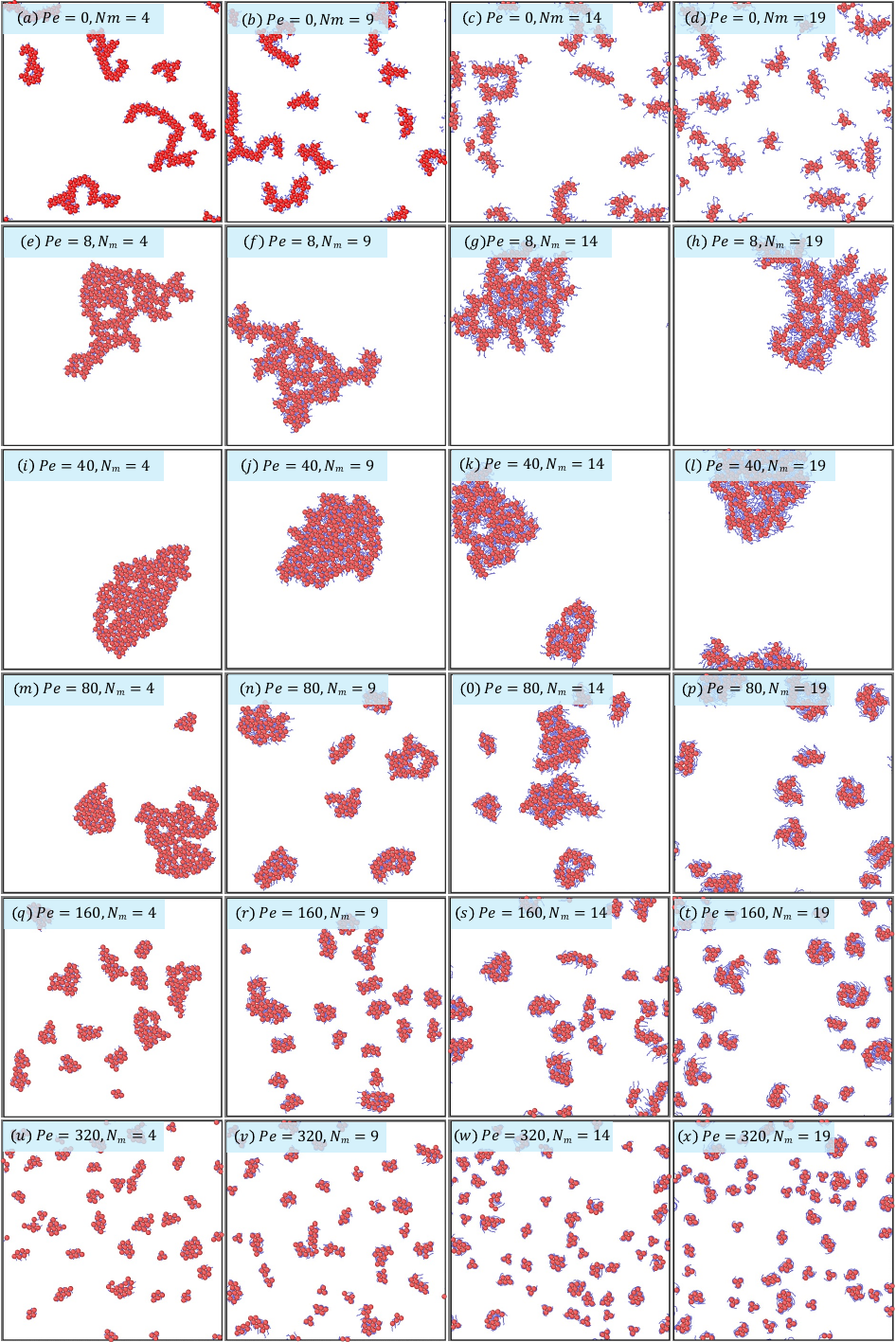}
\caption{Steady-state configuration snapshots of polymer-grafted active colloids at $\phi = 0.1$ and $\epsilon_{aa} = 32\,k_BT$ for all combinations of P\'{e}clet number $Pe \in \{0, 8, 40, 80, 160, 320\}$ (rows, top to bottom) and tail length $N_m \in \{4, 9, 14, 19\}$ (columns, left to right). Each snapshot is taken at the end of a production run of at least $2\times10^9$ simulation steps.}
\label{fig:phases32_0.1}
\end{figure}

\begin{figure*}[h!]
\centering
\begin{overpic}[width=0.8\linewidth]{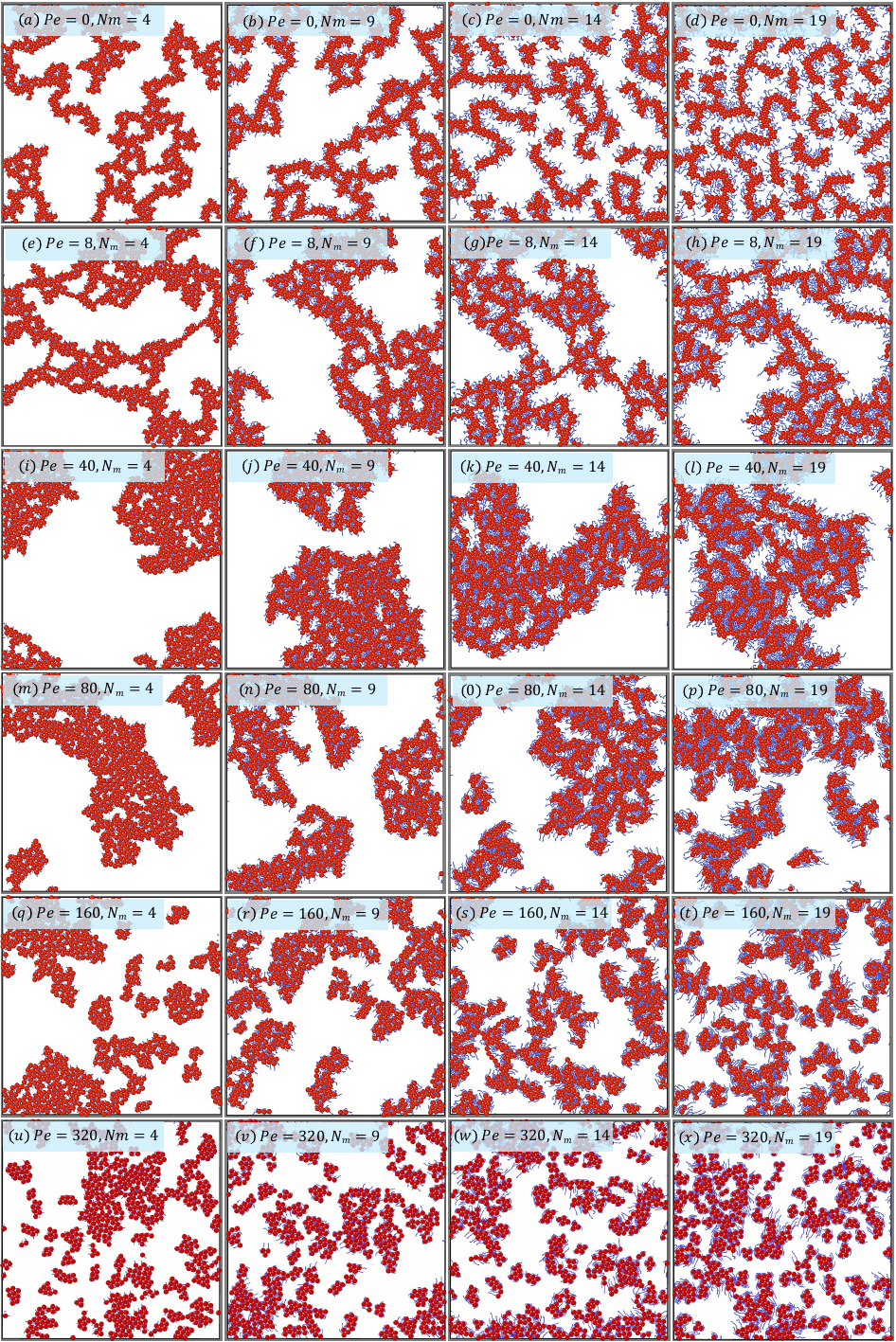}
\end{overpic}
\caption{Steady-state configuration snapshots at $\phi = 0.3$ and $\epsilon_{aa} = 32\,k_BT$ for all combinations of P\'{e}clet number $Pe \in \{0, 8, 40, 80, 160, 320\}$ (rows, top to bottom) and tail length $N_m \in \{4, 9, 14, 19\}$ (columns, left to right). Compared with $\phi = 0.1$  Figure~\ref{fig:phases32_0.1}, the higher area fraction produces larger aggregates at all $Pe$ values, and the onset of collective motion occurs at lower propulsion strength.}
\label{fig:phases32_0.3}
\end{figure*}

\begin{figure*}[h!]
\centering
\begin{overpic}[width=0.8\linewidth]{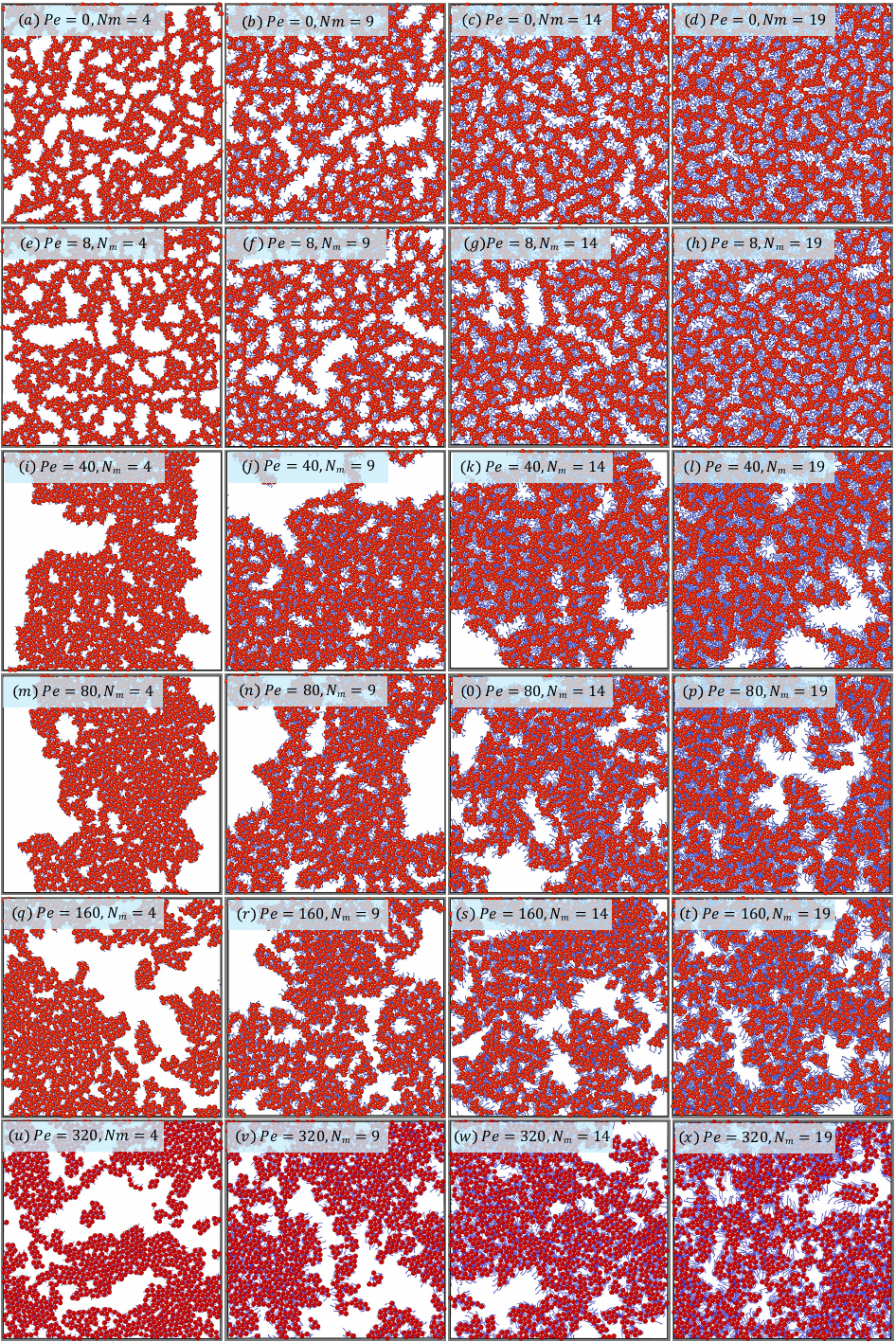}
\end{overpic}
\caption{Steady-state configuration snapshots at $\phi = 0.3$ and $\epsilon_{aa} = 32\,k_BT$ for all combinations of P\'{e}clet number $Pe \in \{0, 8, 40, 80, 160, 320\}$ and tail length $N_m \in \{4, 9, 14, 19\}$.}
\label{fig:phases32_0.5}
\end{figure*}

\begin{figure*}[h!]
\centering
\begin{overpic}[width=0.45\linewidth]{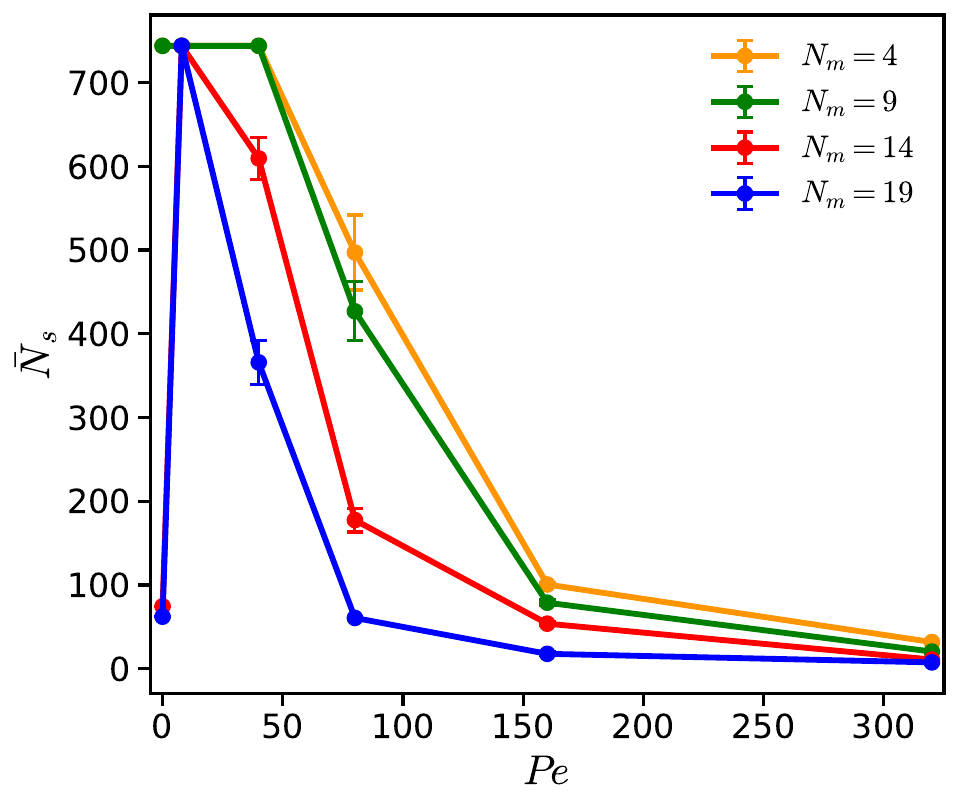}
\end{overpic}
\hfill
\caption{Mean aggregation number $\bar{N}_s$ vs.\ P\'{e}clet number at $\phi = 0.3$, $\epsilon_{aa} = 32\,k_BT$ for tail lengths $N_m = 4$, 9, 14, and 19. The non-monotonic dependence of $\bar{N}_s$ on Pe reflects the competition between activity-enhanced aggregation at moderate Pe and activity-driven cluster dissolution at high Pe.}
\label{fig:Cluster analysis}
\end{figure*}

\begin{figure*}[h!]
\centering
\begin{overpic}[width=0.45\linewidth]{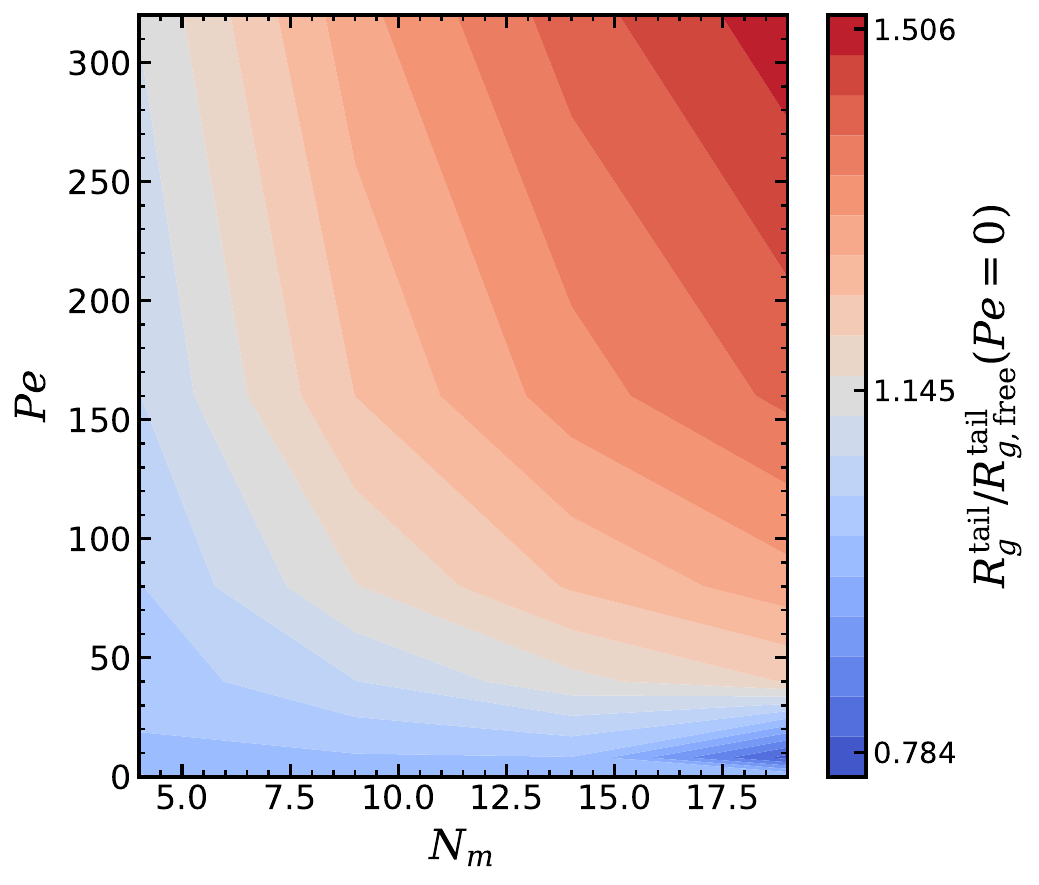}
    \put(-2,80){\normalsize\bfseries (a)}
\end{overpic}
\begin{overpic}[width=0.45\linewidth]{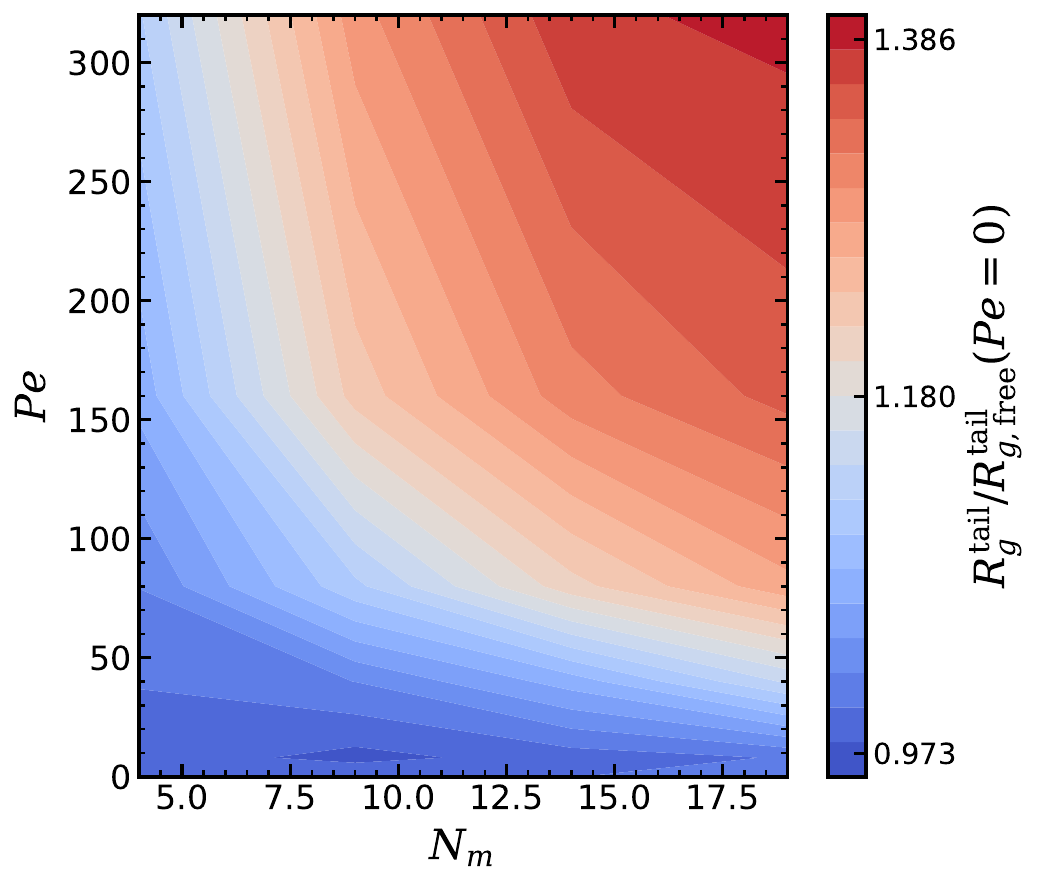}
    \put(-2,80){\normalsize\bfseries (b)}
\end{overpic}
\begin{overpic}[width=0.45\linewidth]{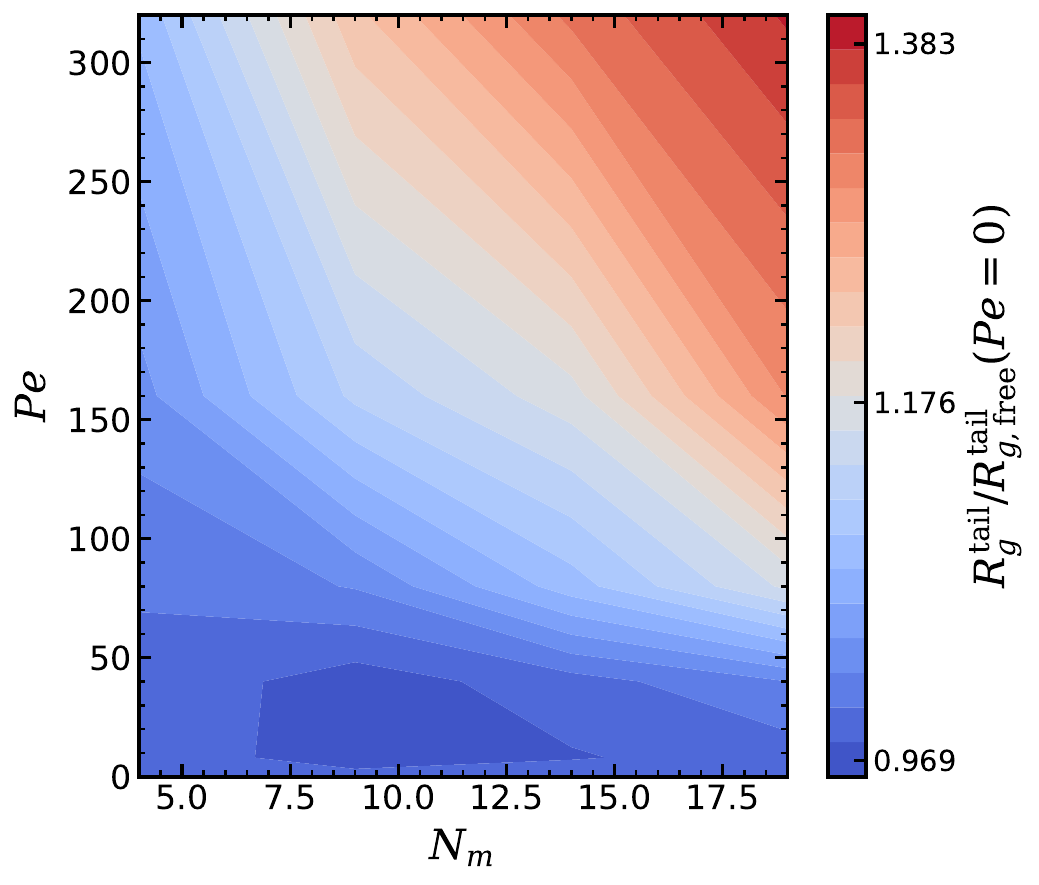}
    \put(-2,80){\normalsize\bfseries (c)}
\end{overpic}
\begin{overpic}[width=0.45\linewidth]{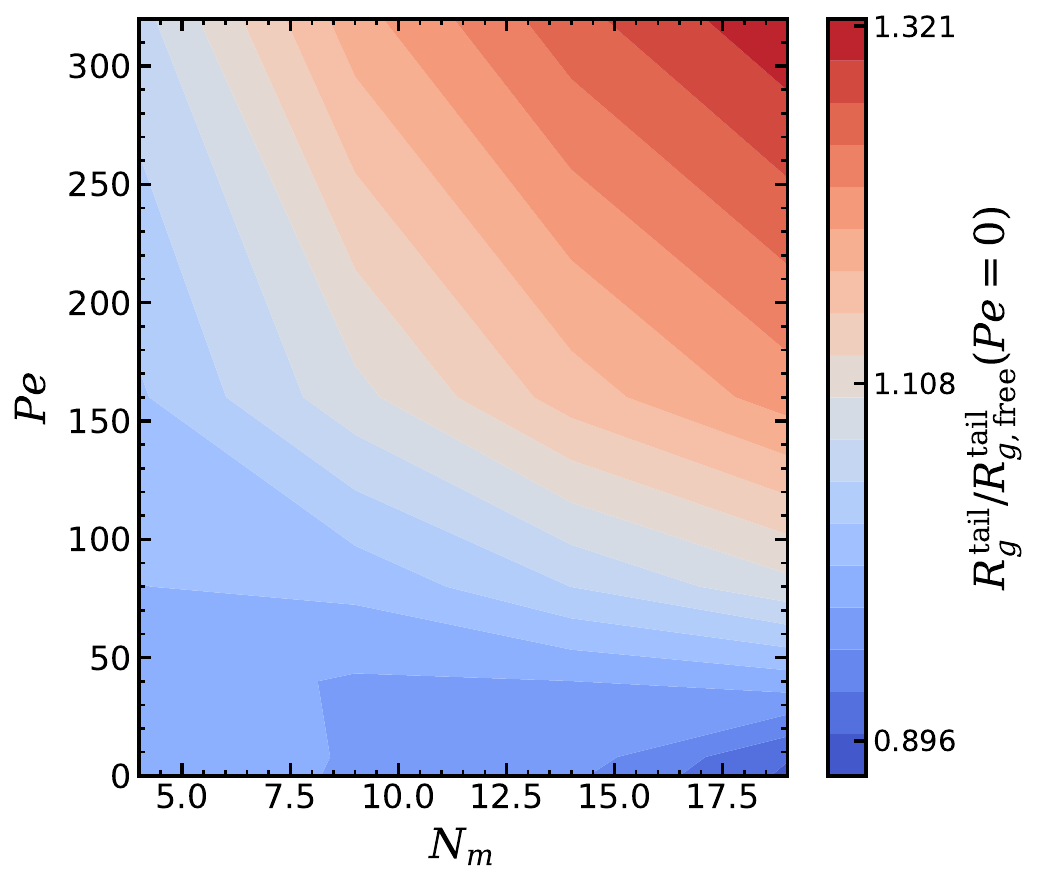}
    \put(-2,80){\normalsize\bfseries (d)}
\end{overpic}

\caption{Heat maps of the normalised tail radius of gyration
$R_g^{\rm tail}/R_{g,\rm free}^{\rm tail}(Pe=0)$ across the $(Pe,N_m)$ plane. Each panel shows the ratio of the tail radius of gyration in the active suspension to that of an isolated passive molecule at
(a)~$\epsilon_{aa} = 10\,k_BT$, $\phi = 0.1$;
(b)~$\epsilon_{aa} = 20\,k_BT$, $\phi = 0.1$;
(c)~$\epsilon_{aa} = 32\,k_BT$, $\phi = 0.3$;
(d)~$\epsilon_{aa} = 32\,k_BT$, $\phi = 0.5$.}
\label{fig:avg_rg}
\end{figure*}

\begin{figure*}[h!]
\begin{overpic}[width=0.4\linewidth]{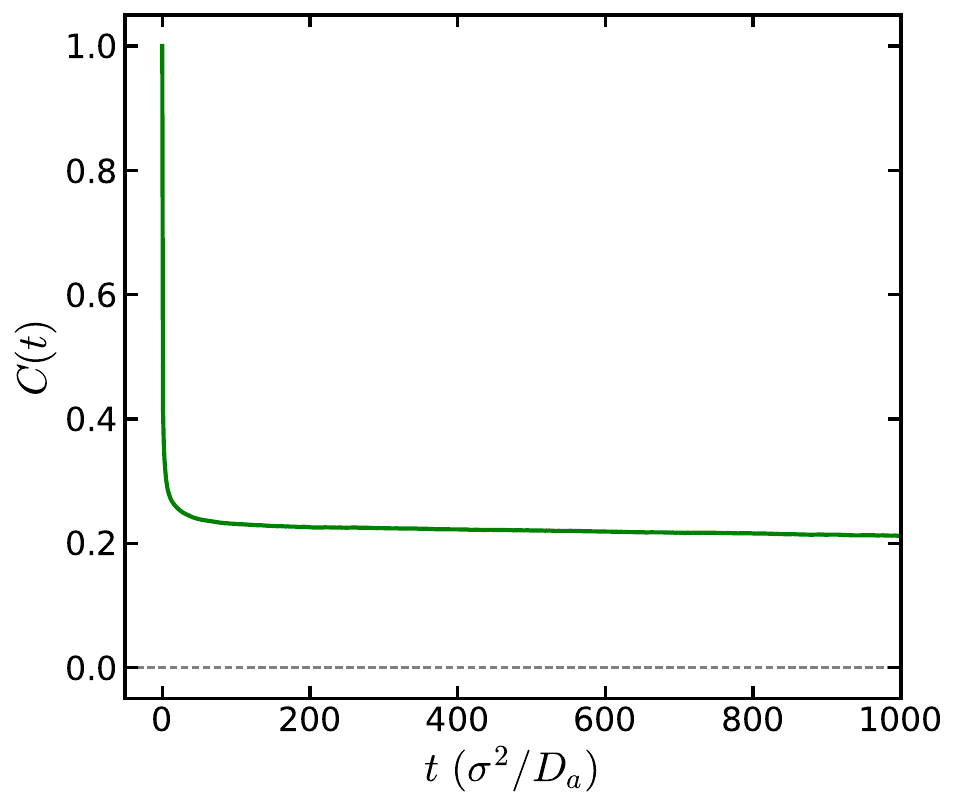}
\put(-2.5,80){\normalsize\bfseries (a)}
\end{overpic}
\begin{overpic}[width=0.4\linewidth]{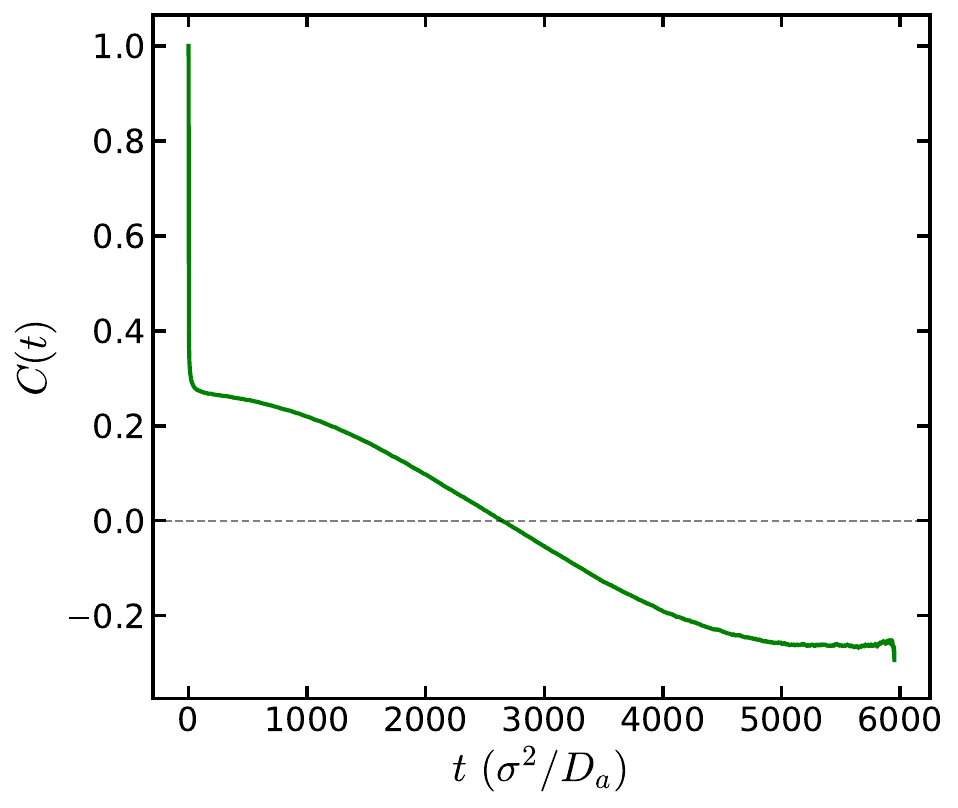}
\put(-0.5,80){\normalsize\bfseries (b)}
\end{overpic}
\begin{overpic}[width=0.4\linewidth]{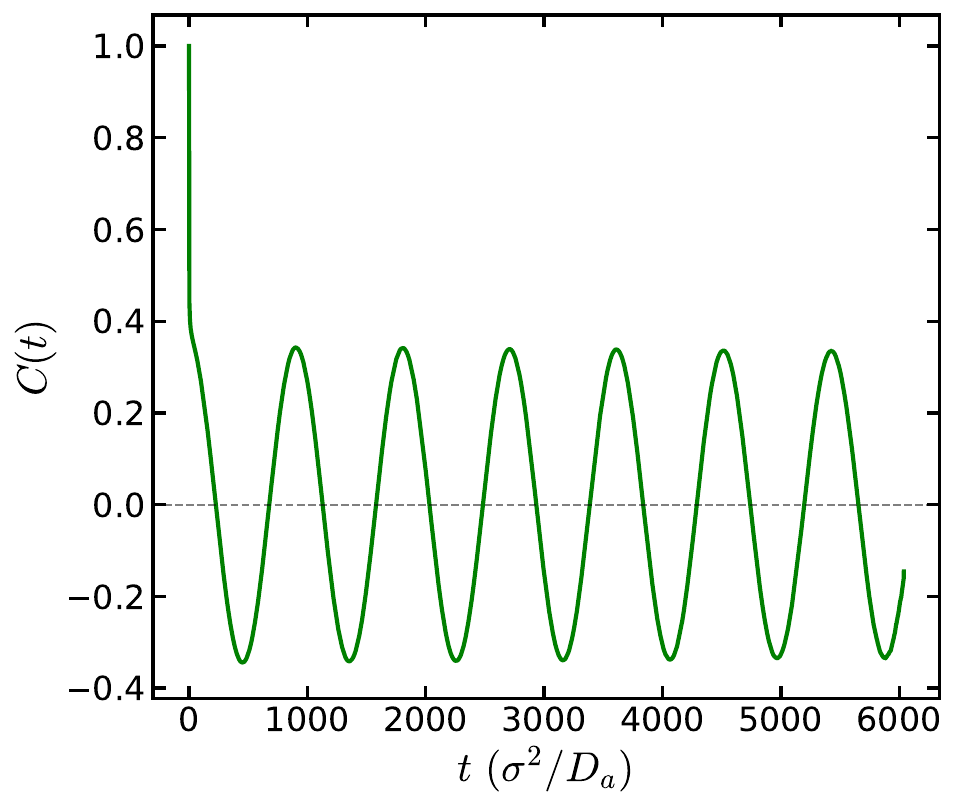}
\put(-0,80){\normalsize\bfseries (c)}
\end{overpic}
\begin{overpic}[width=0.4\linewidth]{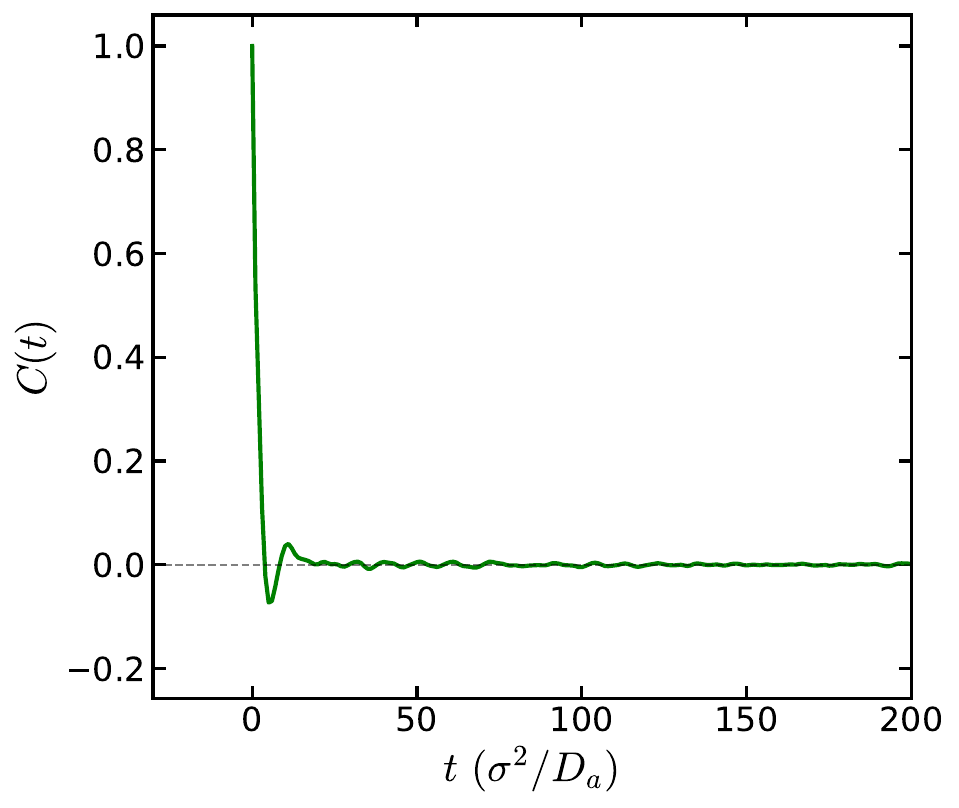}
\put(-0.5,80){\normalsize\bfseries (d)}
\end{overpic}
\begin{overpic}[width=0.4\linewidth]{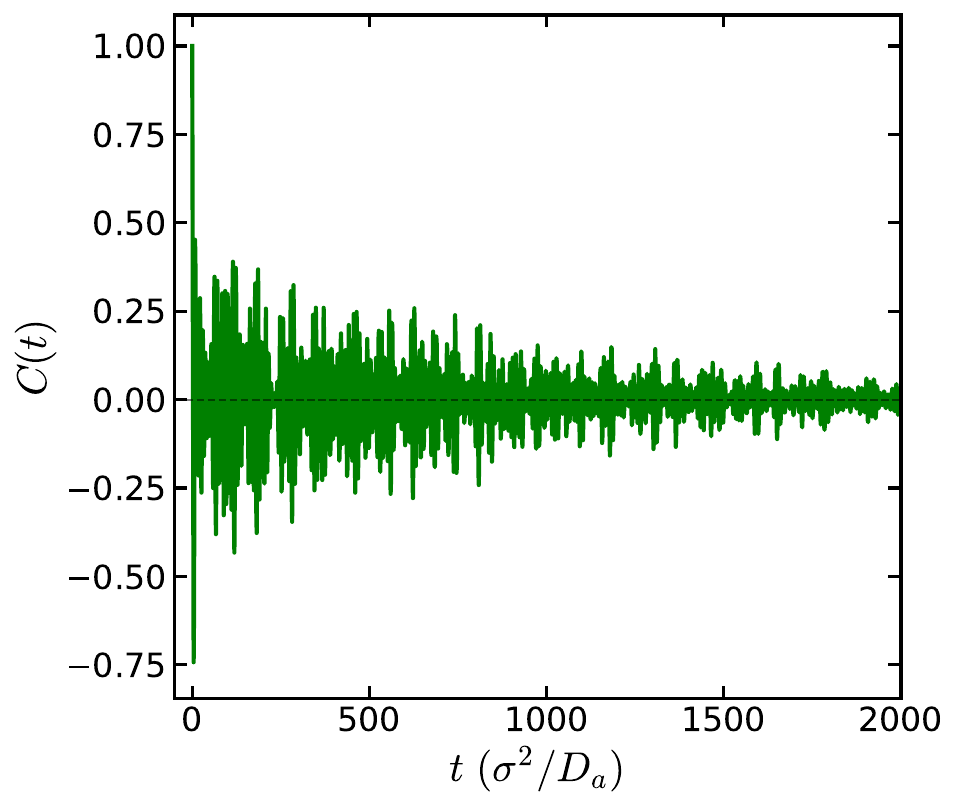}
\put(-0,80){\normalsize\bfseries (e)}
\end{overpic}

\caption{Auto-correlation function $C(t) = \langle{\hat{\bm{t}}(t)\cdot\hat{\bm{t}}(0)\rangle}$ of polymer tail bonds for five emergent phases at $\phi = 0.1$, $\epsilon_{aa} = 32\,k_BT$. Here $\hat{\bm{t}}(t)$ is the unit bond vector connecting adjacent monomers in the bead-spring tail.
(a) Stationary strip ($Pe = 0$, $N_m = 9$): $C(t)$ decays very fast and retains a residual value $\approx 0.2$ at $t = 100\,\sigma^2/D_a$. 
(b) Translating cluster ($\text{Pe} = 8$, $N_m = 9$): $C(t)$ decays slowly, eventually crossing zero and reaching small negative values, as bonds in the tail undergo slow but complete orientational relaxation during cluster translation and reorientation. 
(c) Rotating cluster ($Pe = 40$, $N_m = 19$): $C(t)$ exhibits pronounced oscillations with the cluster rotation period, because rotation of the cluster periodically returns each tail bond to its original orientation.
(d) Living cluster ($Pe = 160$, $N_m = 4$): $C(t)$ drops sharply to zero within $\sim 40\,\sigma^2/D_a$. 
(e) Spinning cluster ($Pe = 320$, $N_m = 19$): $C(t)$ shows rapid, noisy oscillations that decay to zero within a few hundred $\sigma^2/D_a$, consistent with small, fast-spinning clusters in which bond orientations cycle through all angles on a short timescale.}
\label{fig:bacf_old}
\end{figure*}

\begin{figure*}[h!]
\centering
\begin{overpic}[width=0.4\linewidth]{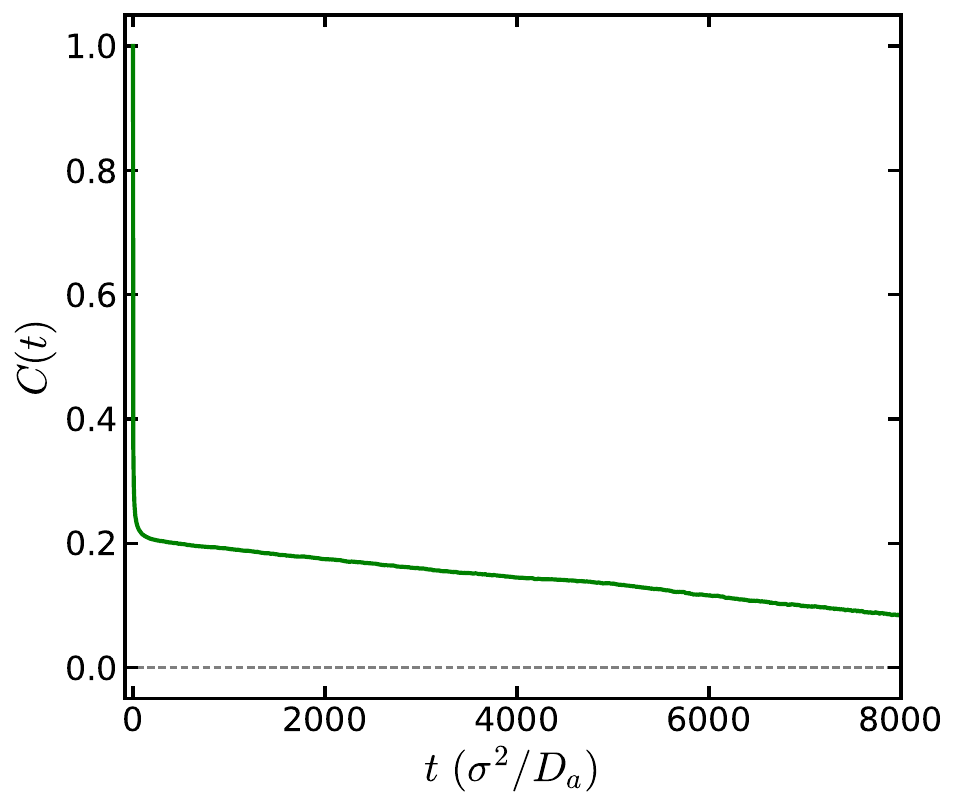}
\put(-2.5,80){\normalsize\bfseries (a)}
\end{overpic}
\begin{overpic}[width=0.4\linewidth]{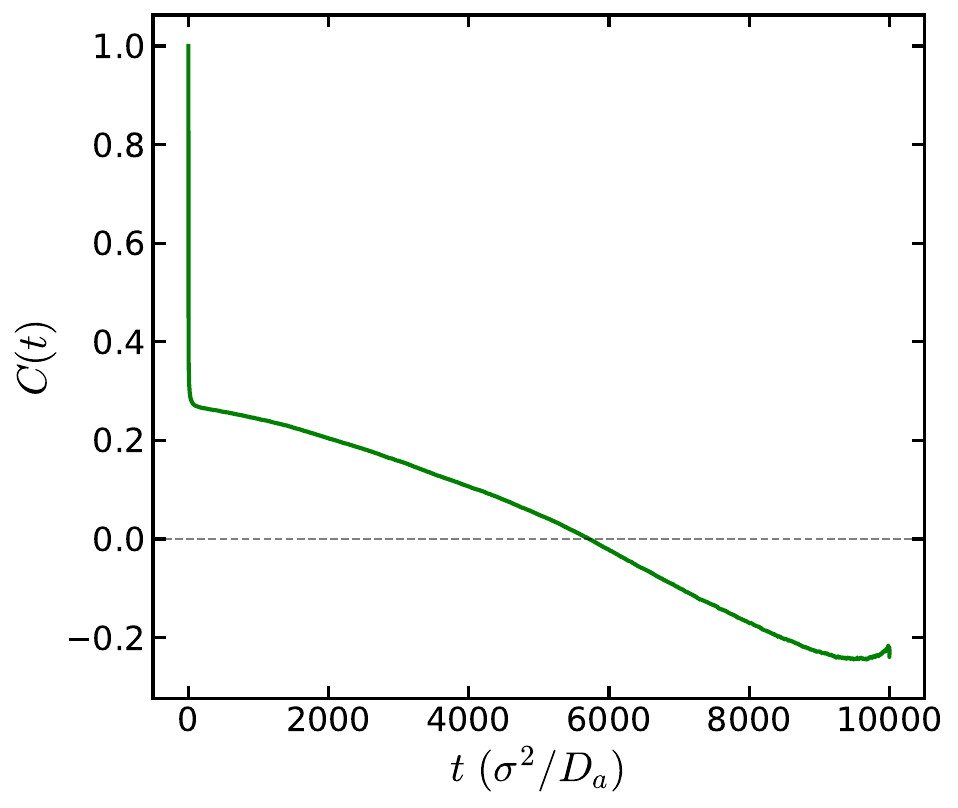}
\put(-0.5,80){\normalsize\bfseries (b)}
\end{overpic}
\begin{overpic}[width=0.4\linewidth]{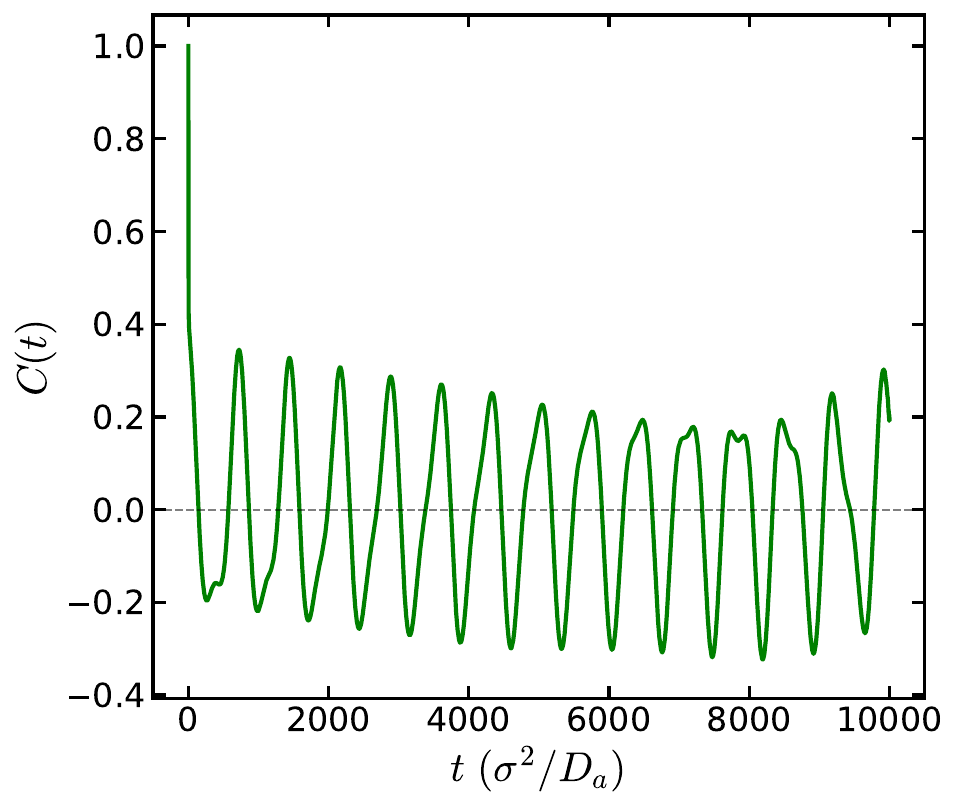}
\put(-0,80){\normalsize\bfseries (c)}
\end{overpic}
\begin{overpic}[width=0.4\linewidth]{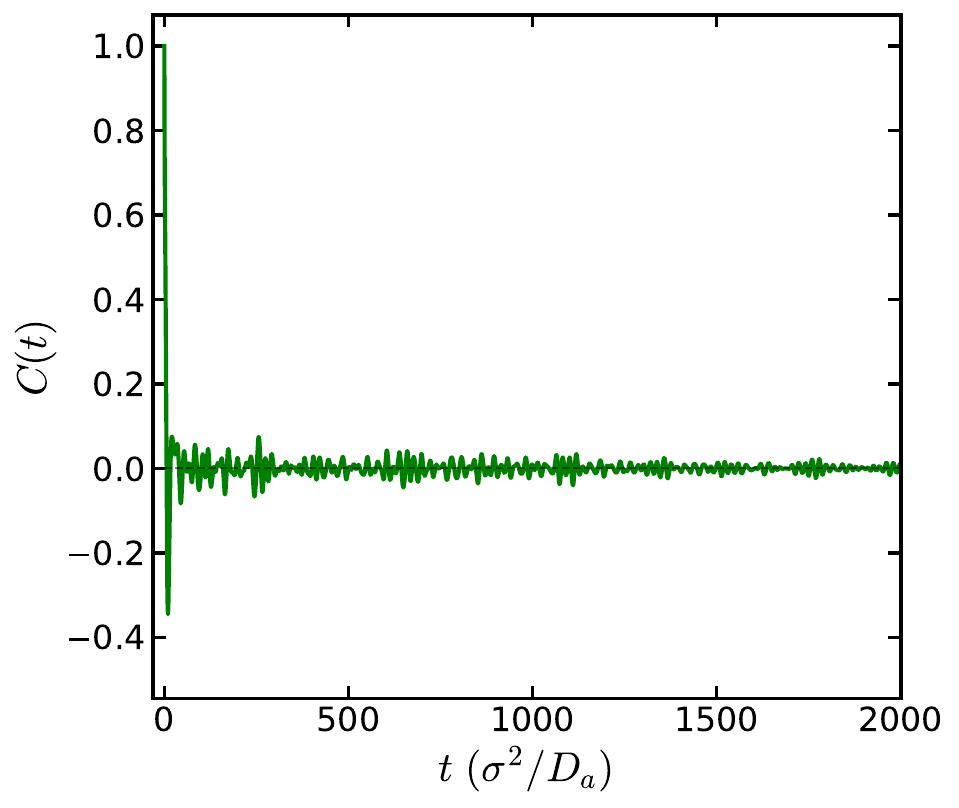}
\put(-0.5,80){\normalsize\bfseries (d)}
\end{overpic}
\begin{overpic}[width=0.4\linewidth]{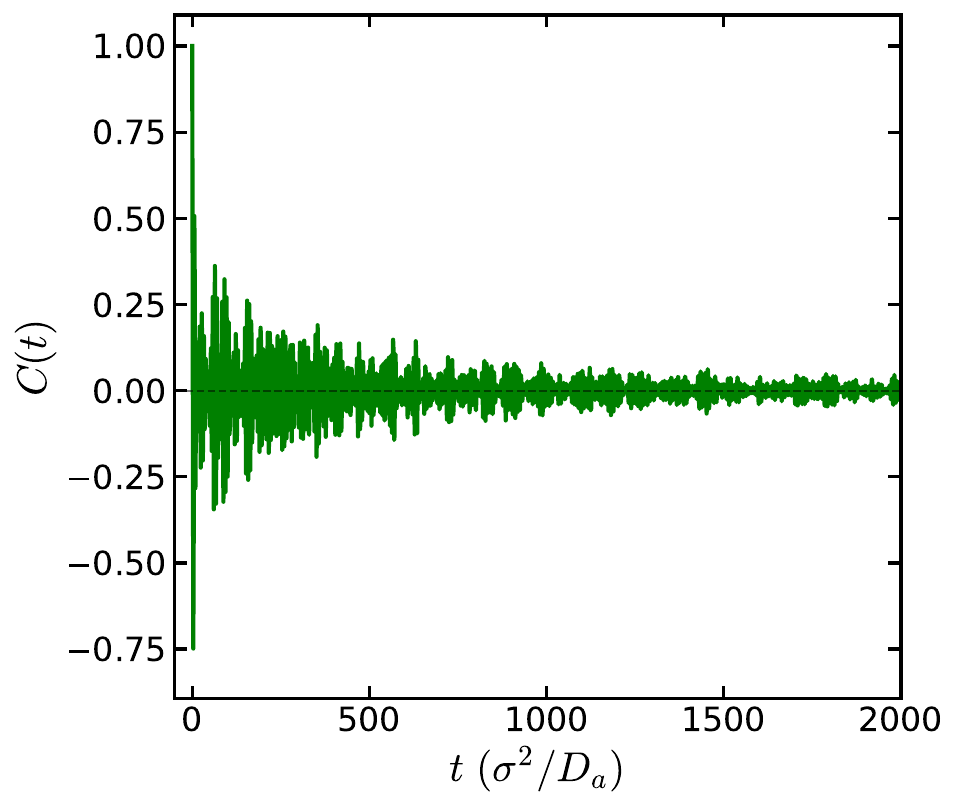}
\put(-0,80){\normalsize\bfseries (e)}
\end{overpic}

\caption{Auto-correlation function $C(t) = \langle{\hat{\bm{t}}(t)\cdot\hat{\bm{t}}(0)\rangle}$ of polymer tail bonds for five emergent phases at $\phi = 0.1$, $\epsilon_{aa} = 32\,k_BT$. Here $\hat{\bm{t}}(t)$ is the unit bond vector connecting adjacent monomers in the bead-spring tail.
(a) Stationary strip ($Pe = 0$, $N_m = 14$): $C(t)$ decays very fast and retains a residual value $\approx 0.2$ at $t = 100\,\sigma^2/D_a$. 
(b) Translating cluster ($\text{Pe} = 8$, $N_m = 14$): $C(t)$ decays slowly, eventually crossing zero and reaching small negative values, as bonds in the tail undergo slow but complete orientational relaxation during cluster translation and reorientation. 
(c) Rotating cluster ($Pe = 40$, $N_m = 14$): $C(t)$ exhibits pronounced oscillations with the cluster rotation period, because rotation of the cluster periodically returns each tail bond to its original orientation.
(d) Living cluster ($Pe = 160$, $N_m = 14$): $C(t)$ drops sharply to zero within $\sim 40\,\sigma^2/D_a$. 
(e) Spinning cluster ($Pe = 320$, $N_m = 14$): $C(t)$ shows rapid, noisy oscillations that decay to zero within a few hundred $\sigma^2/D_a$, consistent with small, fast-spinning clusters in which bond orientations cycle through all angles on a short timescale.}
\label{fig:bacf}
\end{figure*}

\begin{figure*}[h!]
\centering
\begin{overpic}[width=0.45\linewidth]{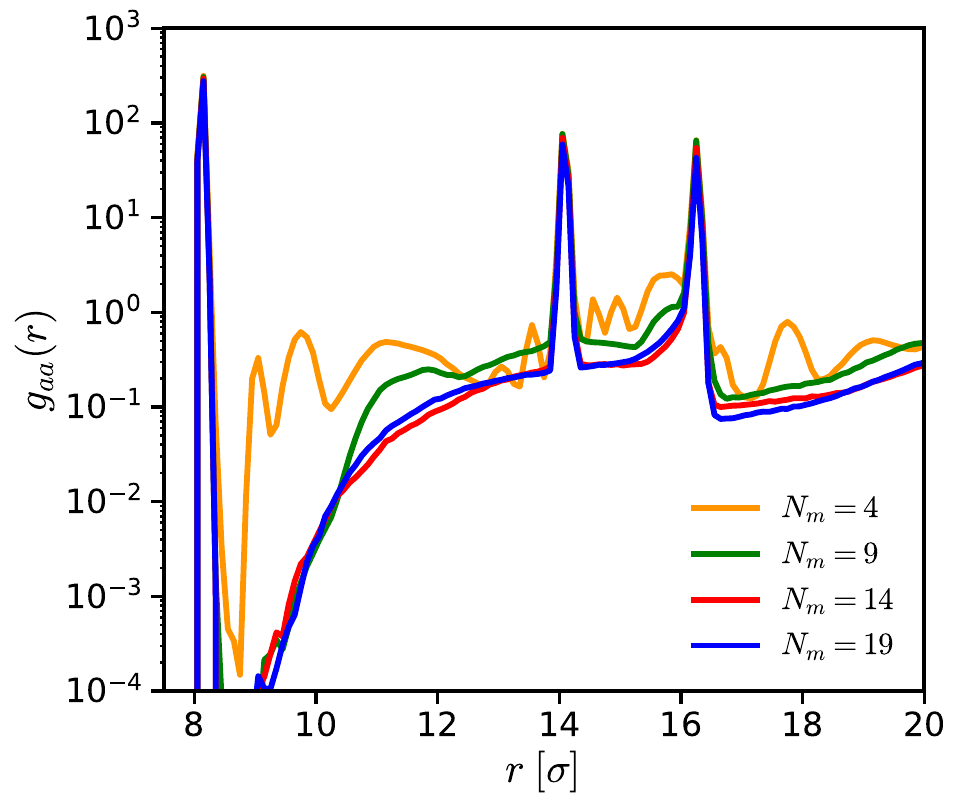}\put(-1,80){\normalsize\bfseries (a)} \end{overpic}
\begin{overpic}[width=0.45\linewidth]{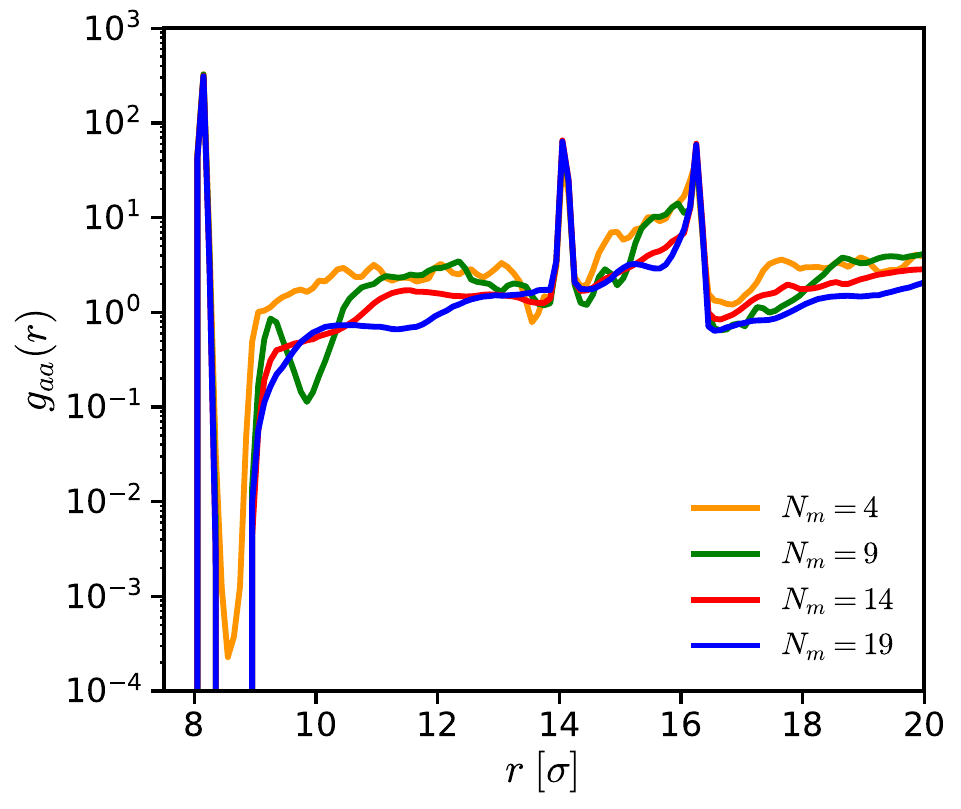}\put(-1,80){\normalsize\bfseries (b)} \end{overpic}
\begin{overpic}[width=0.45\linewidth]{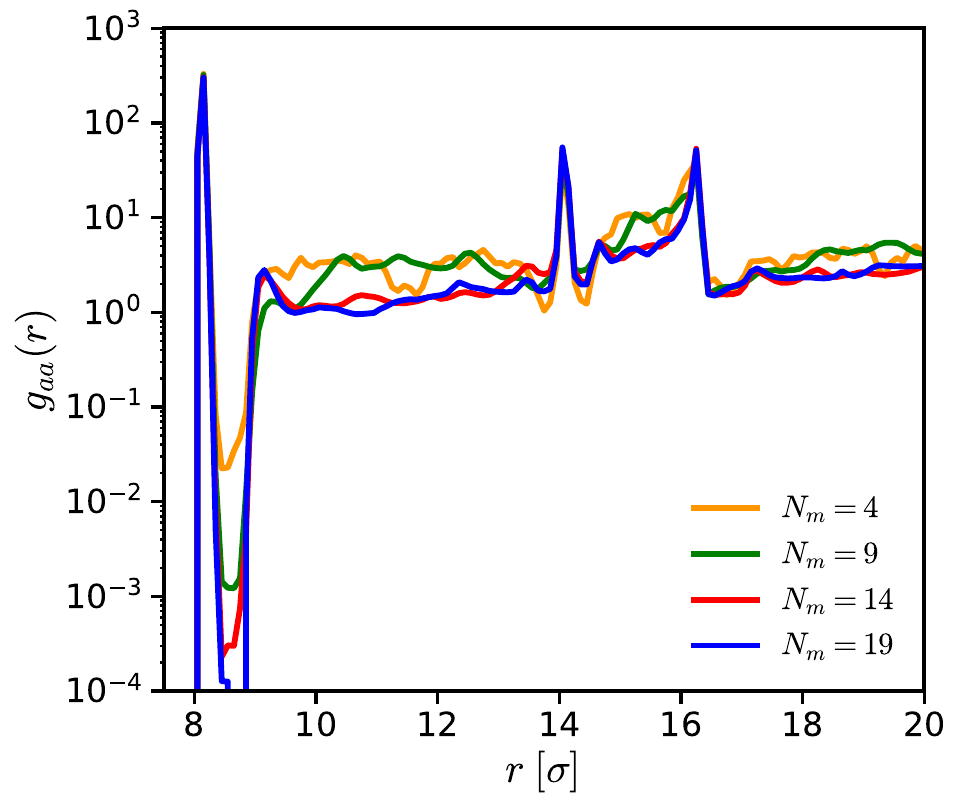}\put(-1,80){\normalsize\bfseries (c)} \end{overpic}
\begin{overpic}[width=0.45\linewidth]{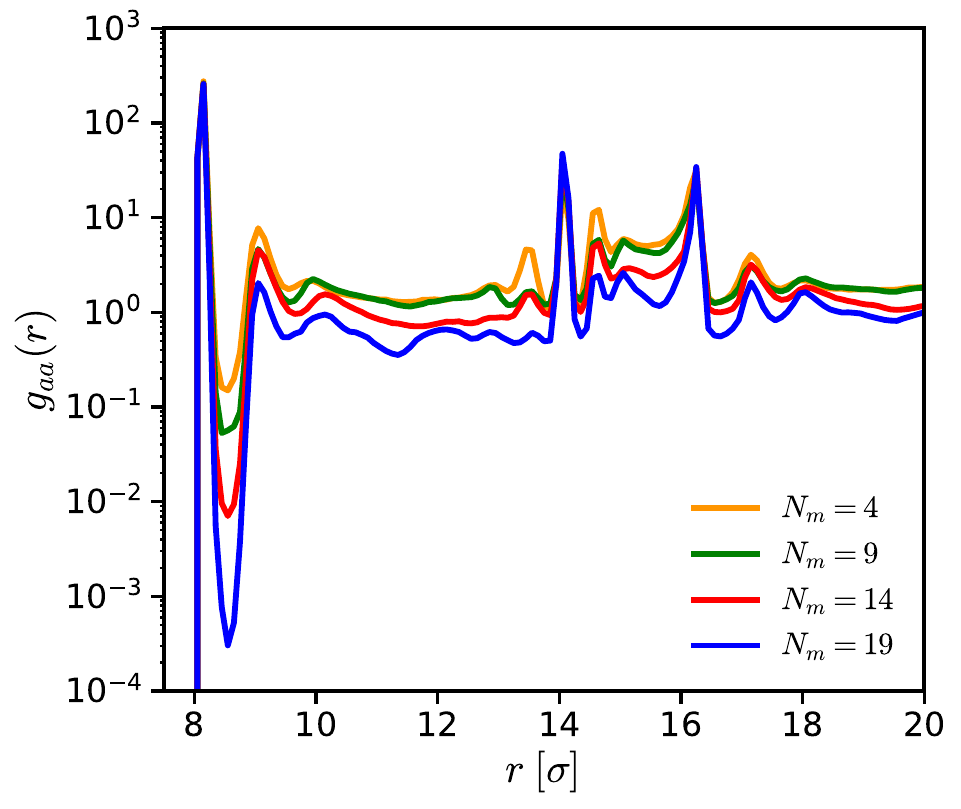}\put(-1,80)
{\normalsize\bfseries (d)} \end{overpic}
\begin{overpic}[width=0.45\linewidth]{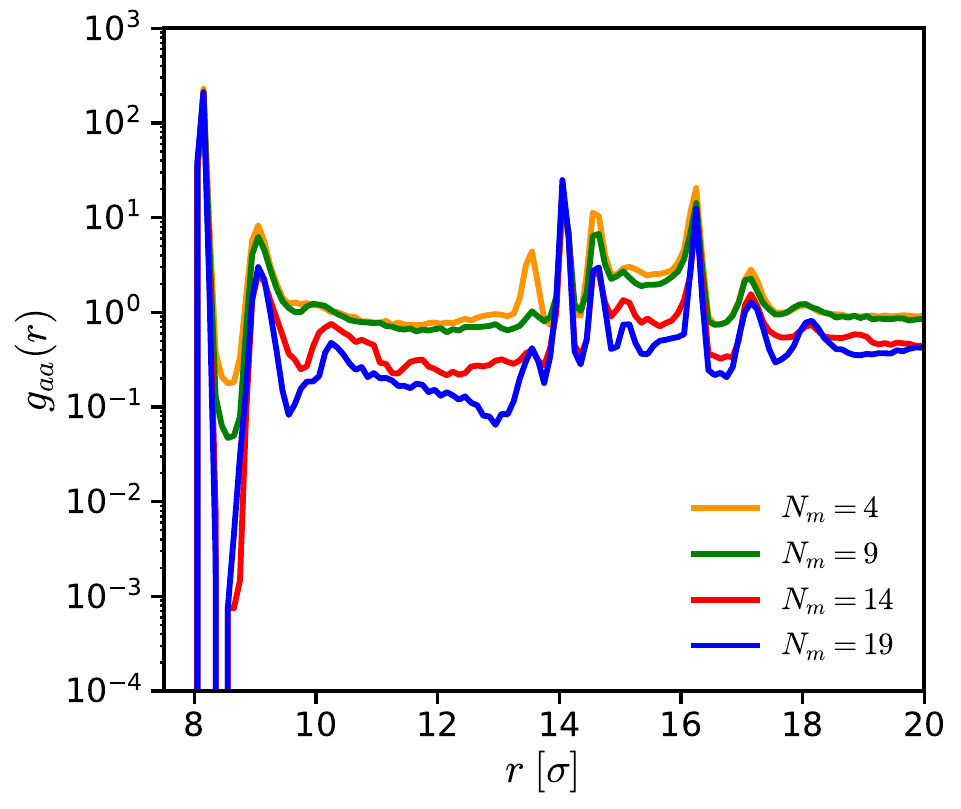}\put(-1,80){\normalsize\bfseries (e)} \end{overpic}

\caption{Radial distribution function $g_{aa}(r)$ of active colloidal heads at $\phi = 0.1$, $\epsilon_{aa} = 32\,k_BT$ for all four tail lengths $N_m = 4$, 9, 14, and 19 with (a)~$Pe = 0$, (b)~$Pe = 8$, (c)~$Pe = 40$, (d)~$Pe = 160$, and (e)~$Pe = 320$.}
\label{fig:rdf_0.1}
\end{figure*}

\begin{figure*}[h!]
\centering
\begin{overpic}[width=0.45\linewidth]{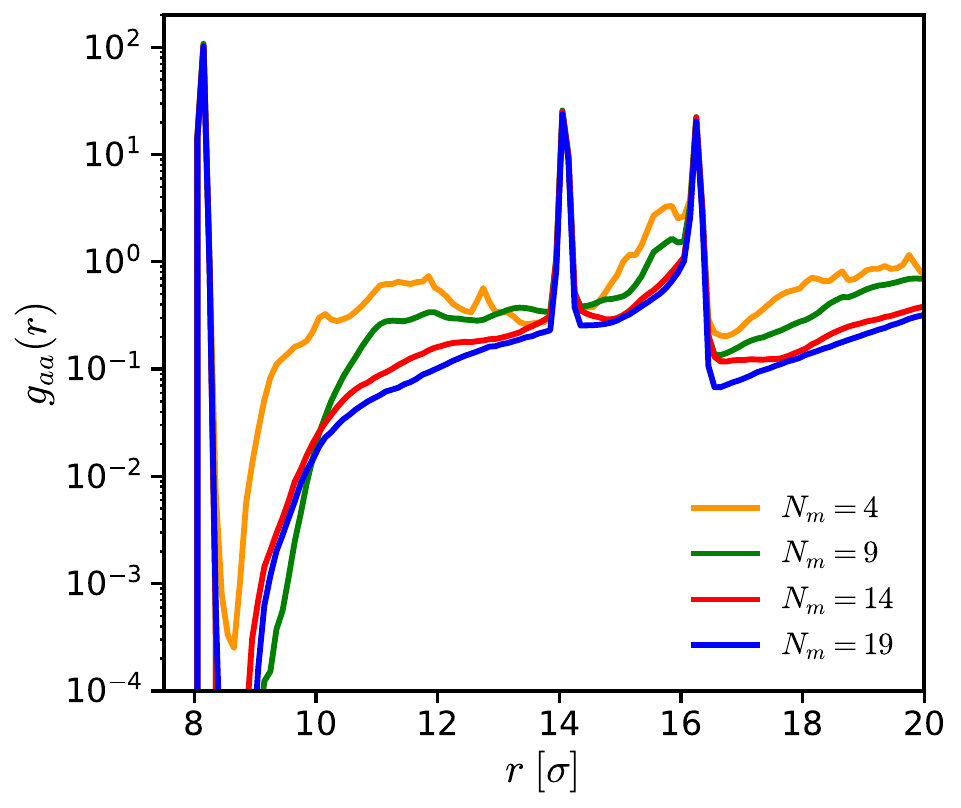}\put(-1,80){\normalsize\bfseries (a)} \end{overpic}
\begin{overpic}[width=0.45\linewidth]{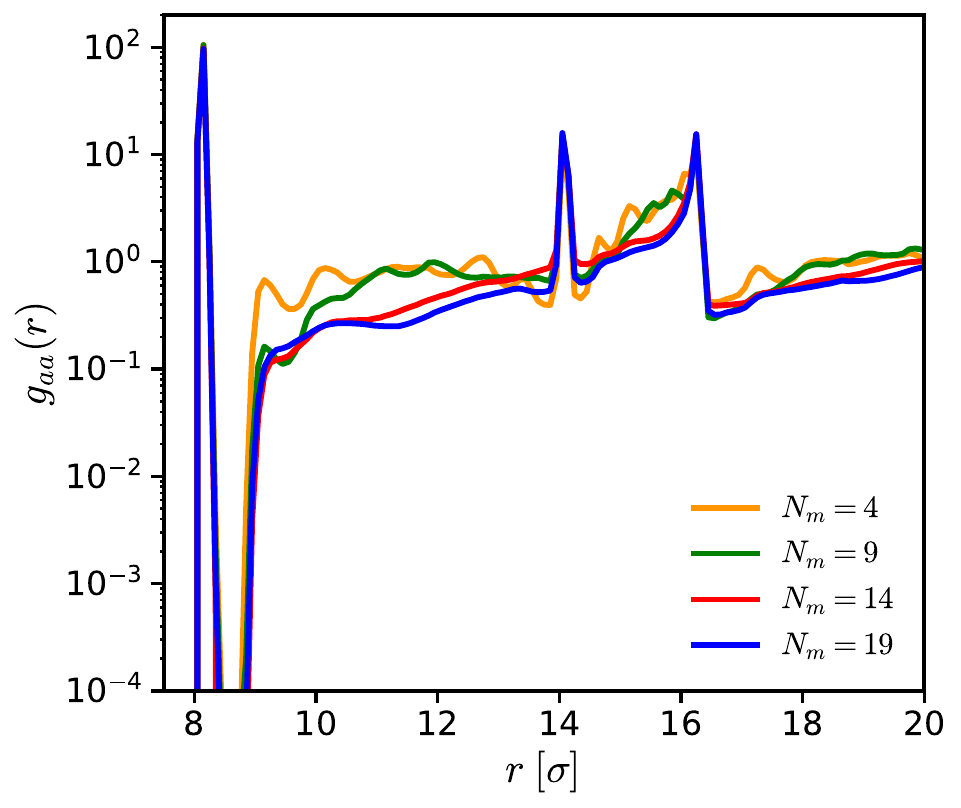}\put(-1,80){\normalsize\bfseries (b)} \end{overpic}
\begin{overpic}[width=0.45\linewidth]{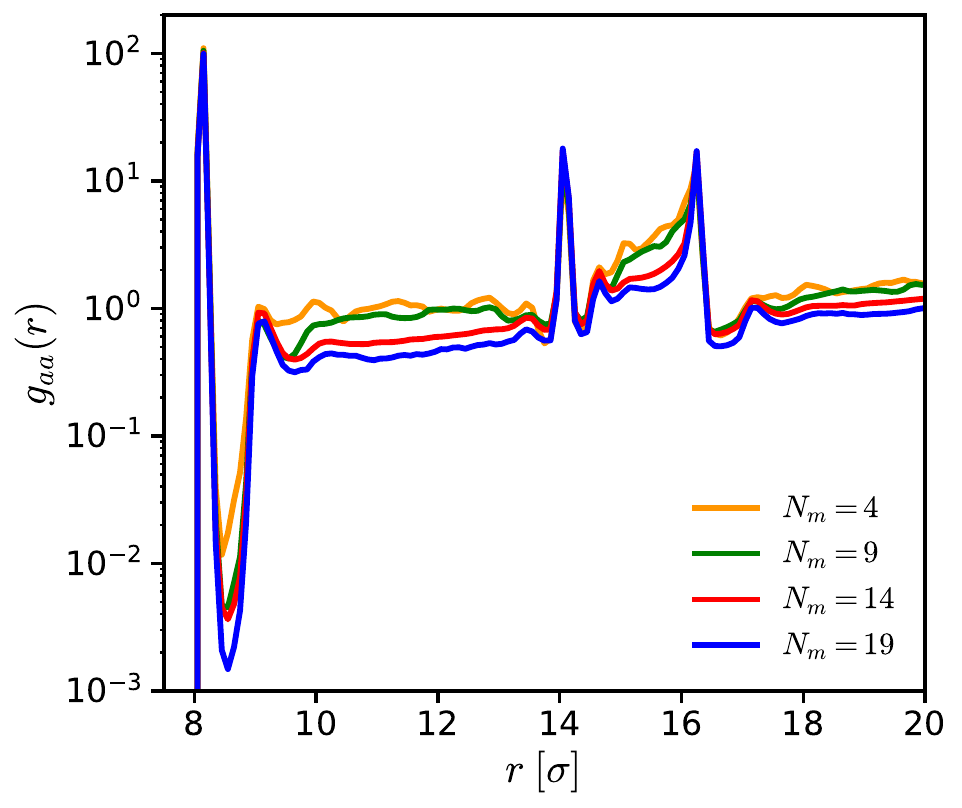}\put(-1,80){\normalsize\bfseries (c)} \end{overpic}
\begin{overpic}[width=0.45\linewidth]{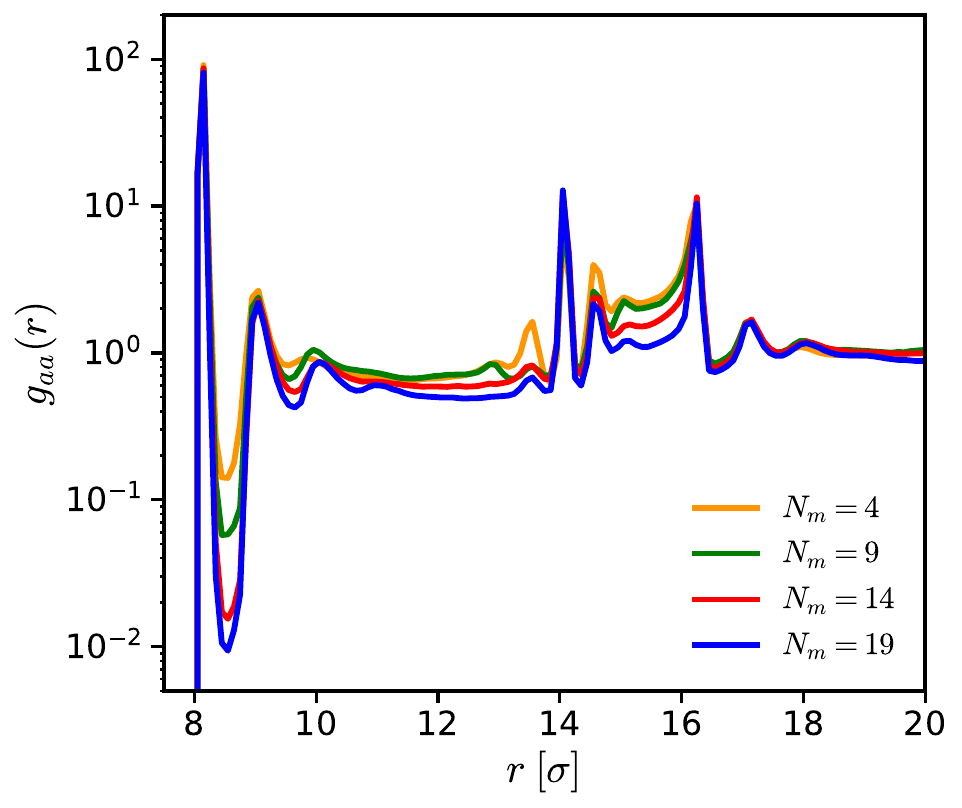}\put(-1,80){\normalsize\bfseries (d)} \end{overpic}
\begin{overpic}[width=0.45\linewidth]{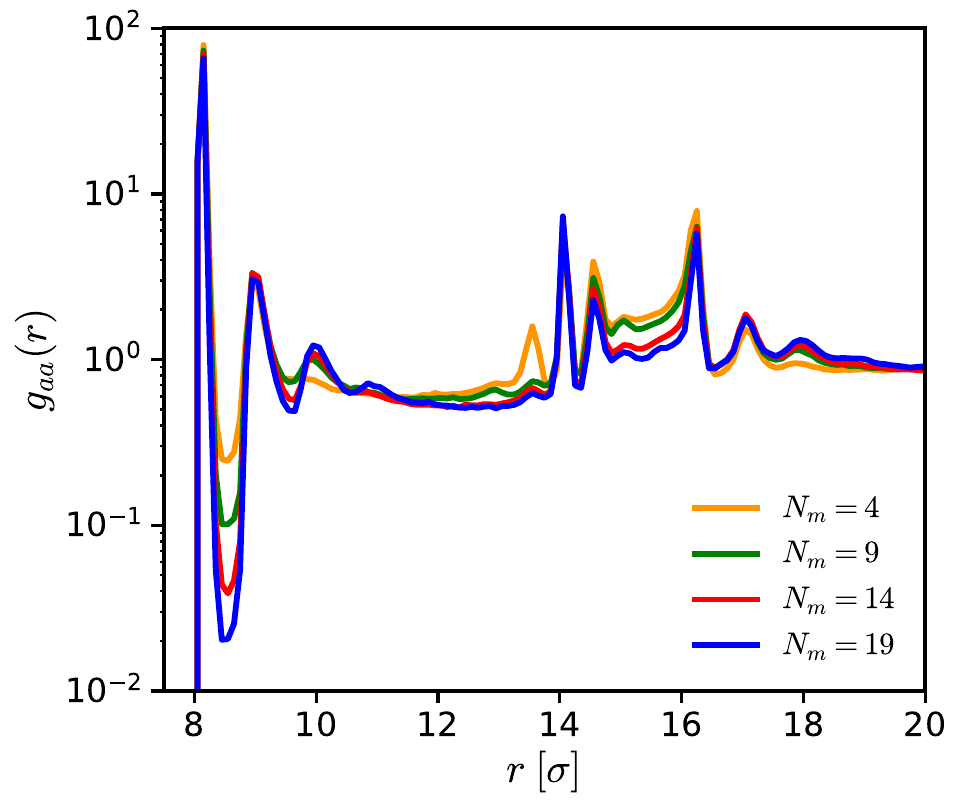}\put(-1,80){\normalsize\bfseries (e)} \end{overpic}

\caption{Radial distribution function $g_{aa}(r)$ of active colloidal heads at $\phi = 0.3$, $\epsilon_{aa} = 32\,k_BT$ for all four tail lengths $N_m = 4$, 9, 14, and 19 with (a)~$Pe = 0$, (b)~$Pe = 8$, (c)~$Pe = 40$, (d)~$Pe = 160$, and (e)~$Pe = 320$.}
\label{fig:rdf_0.3}
\end{figure*}

\begin{figure*}[h!]
\centering
\begin{overpic}[width=0.45\linewidth]{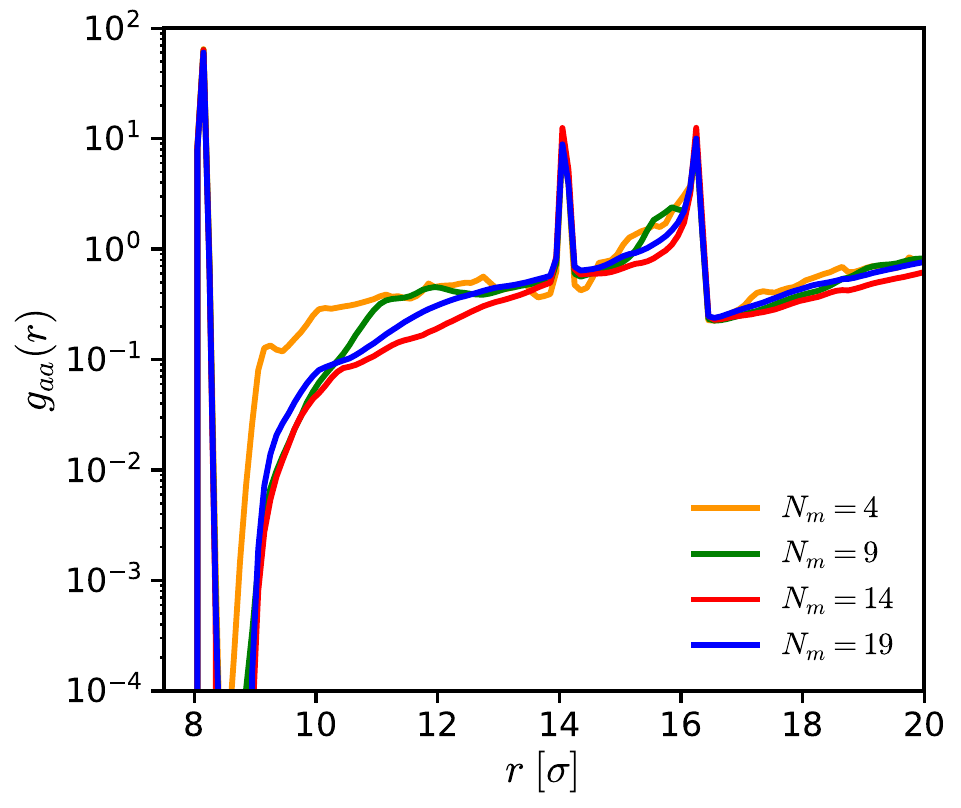}\put(-1,80){\normalsize\bfseries (a)} \end{overpic}
\begin{overpic}[width=0.45\linewidth]{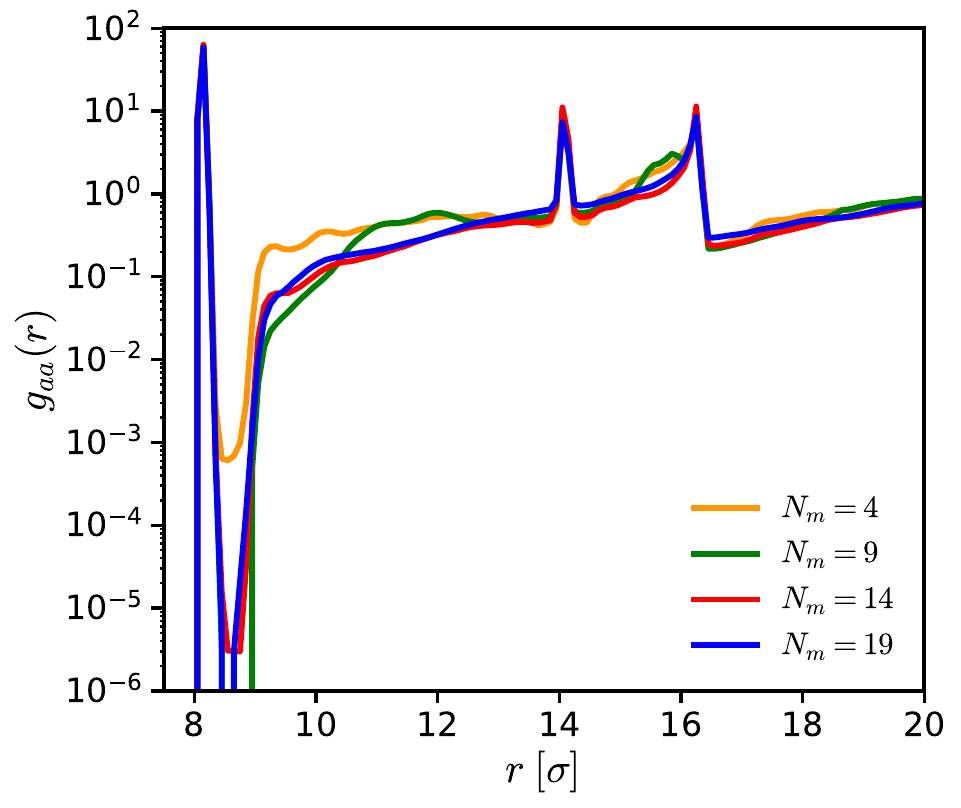}\put(-1,80){\normalsize\bfseries (b)} \end{overpic}
\begin{overpic}[width=0.45\linewidth]{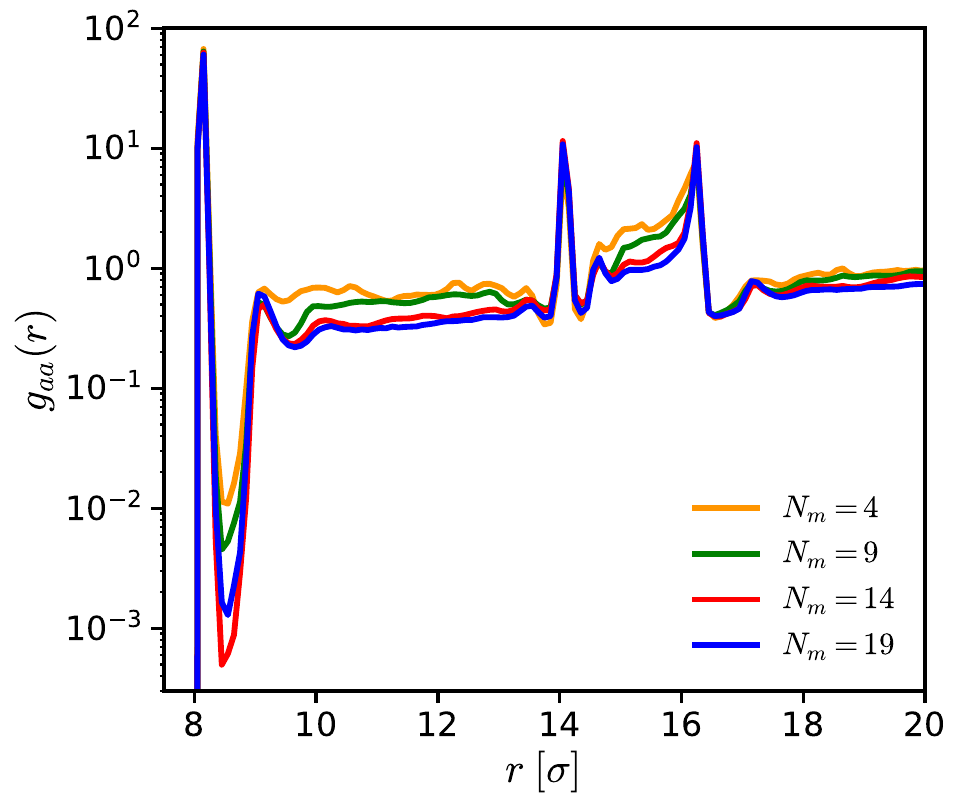}\put(-1,80){\normalsize\bfseries (c)} \end{overpic}
\begin{overpic}[width=0.45\linewidth]{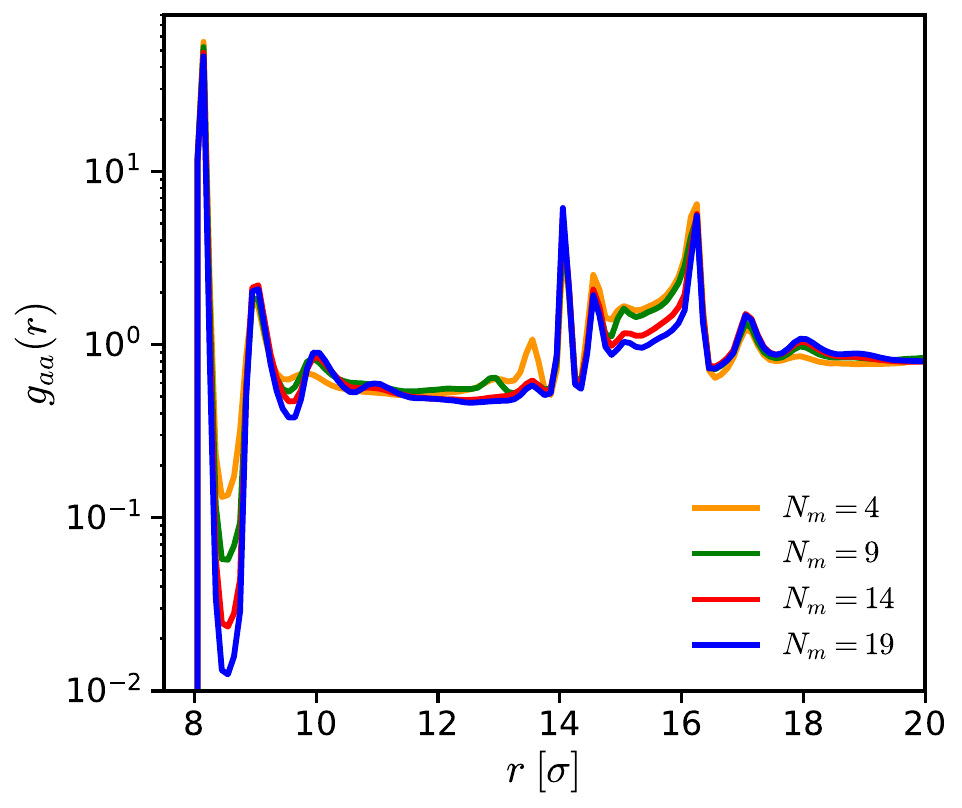}\put(-1,80){\normalsize\bfseries (d)} \end{overpic}
\begin{overpic}[width=0.45\linewidth]{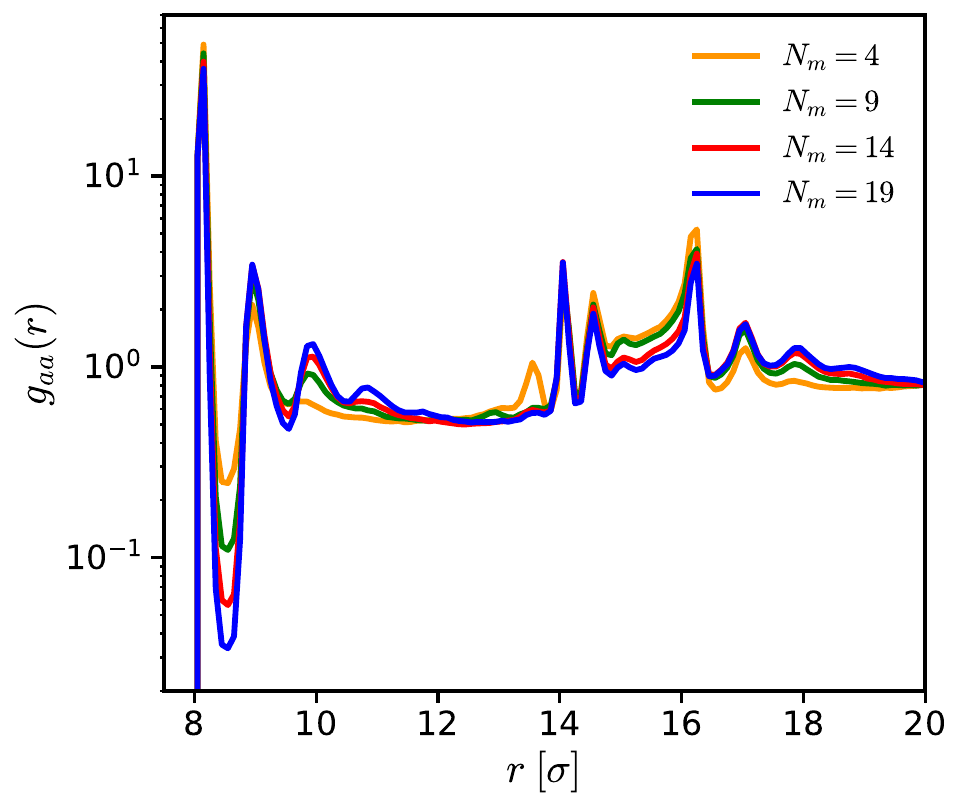}\put(-1,80){\normalsize\bfseries (e)} \end{overpic}

\caption{Radial distribution function $g_{aa}(r)$ of active colloidal heads at $\phi = 0.5$, $\epsilon_{aa} = 32\,k_BT$ for all four tail lengths $N_m = 4$, 9, 14, and 19 with (a)~$Pe = 0$, (b)~$Pe = 8$, (c)~$Pe = 40$, (d)~$Pe = 160$, and (e)~$Pe = 320$.}
\label{fig:rdf_0.5}
\end{figure*}

\begin{figure*}[h!]
\centering
\begin{overpic}[width=0.45\linewidth]{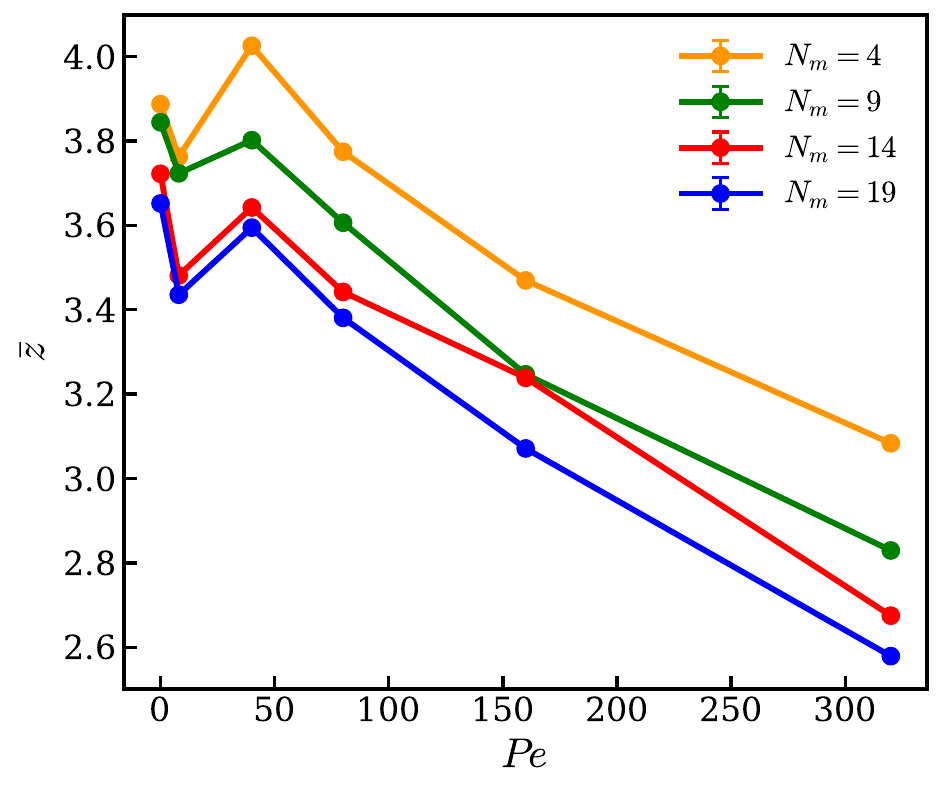}\put(-1,80){\normalsize\bfseries (a)} \end{overpic}
\caption{Mean coordination number $\bar{z}$ as a function of P\'{e}clet number at $\phi = 0.3$, $\epsilon_{aa} = 32\,k_BT$ for $N_m = 4$, 9, 14, and 19. $\bar{z}$ counts the average number of active heads in direct contact with a reference head, providing a simple scalar measure of local cluster cohesion.}
\label{fig:S2}
\end{figure*}

\begin{figure*}[h!]
\centering
\begin{overpic}[width=0.45\linewidth]{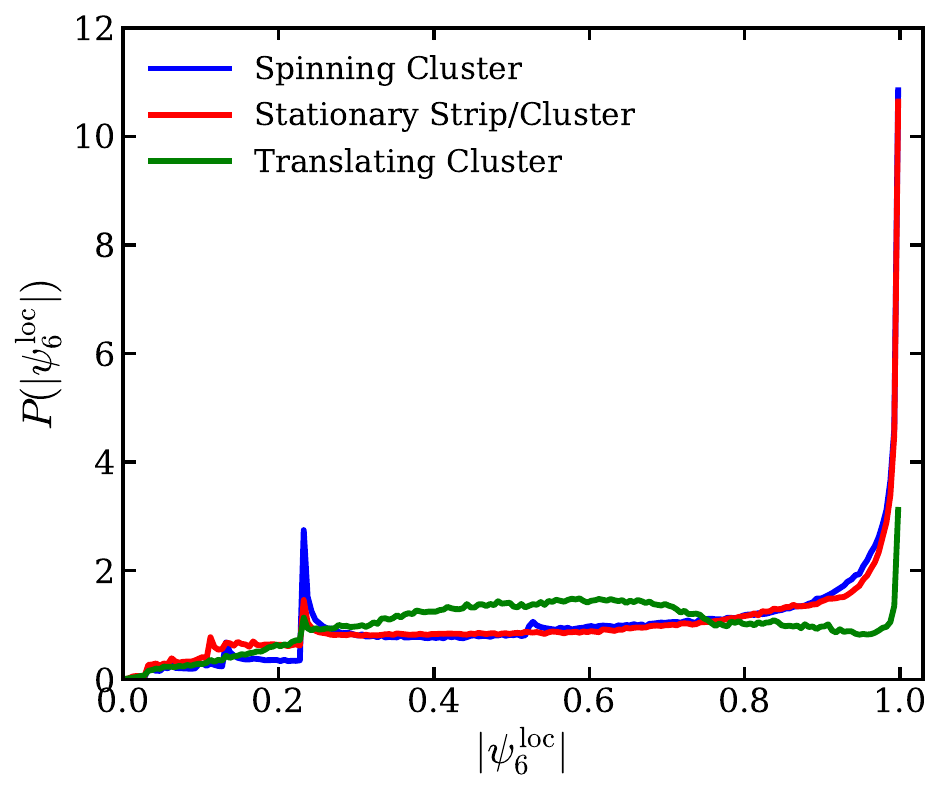}\put(-1,80){\normalsize\bfseries (a)} \end{overpic}
\begin{overpic}[width=0.45\linewidth]{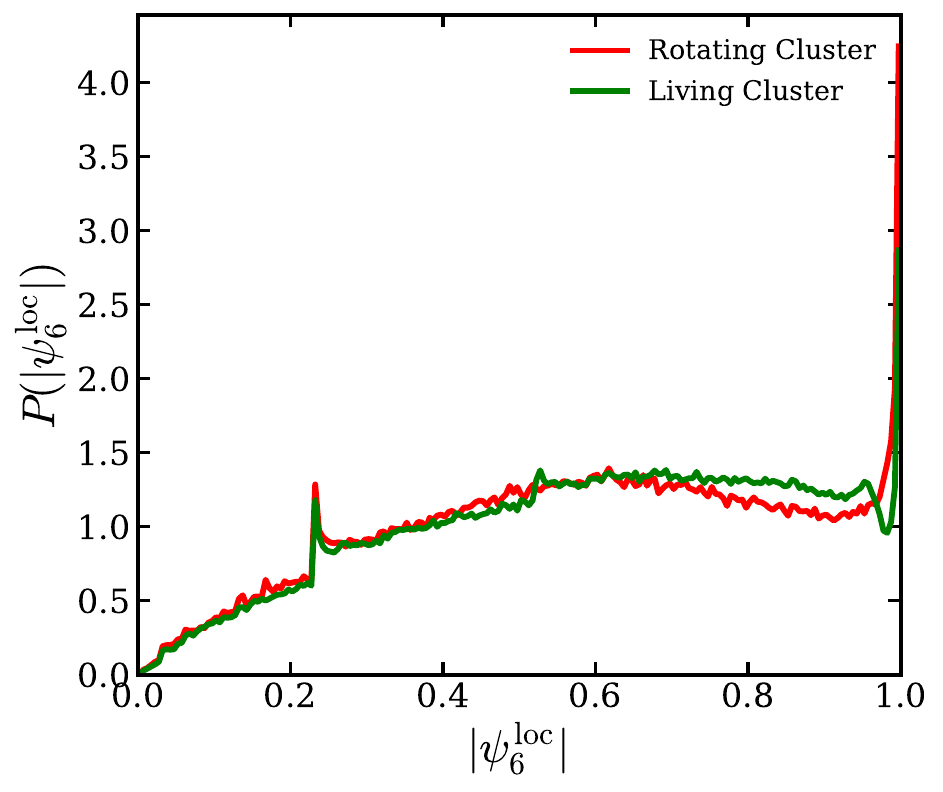}\put(-1,80){\normalsize\bfseries (b)} \end{overpic}

\caption{Probability distribution of the local bond-orientational order parameter
$P(|\psi_6^{\rm loc}|)$ at $\phi = 0.1$,
$\epsilon_{aa} = 32\,k_BT$ for (b) stationary strip/cluster ($Pe = 0$, $N_m = 9$), translating cluster ($Pe = 8$, $N_m = 9$), and spinning cluster ($\text{Pe} = 320$, $N_m = 19$) and (c) rotating cluster ($Pe = 40$, $N_m = 19$), and living cluster ($\text{Pe} = 160$, $N_m = 4$). The stationary strip state is strongly peaked near $|\psi_6| \approx 1$, reflecting the compact hexagonally packed interior of the dense aggregates. The rotating cluster shows a broad distribution with a secondary peak near unity, consistent with partial crystalline order inside clusters. The living cluster has the broader distribution and the smaller peak near unity, indicating reduced hexatic order in clusters that continuously exchange members with the surrounding.}
\label{fig:psi6}
\end{figure*}

\begin{figure*}[h!]
\centering
\includegraphics[width=0.49\linewidth]{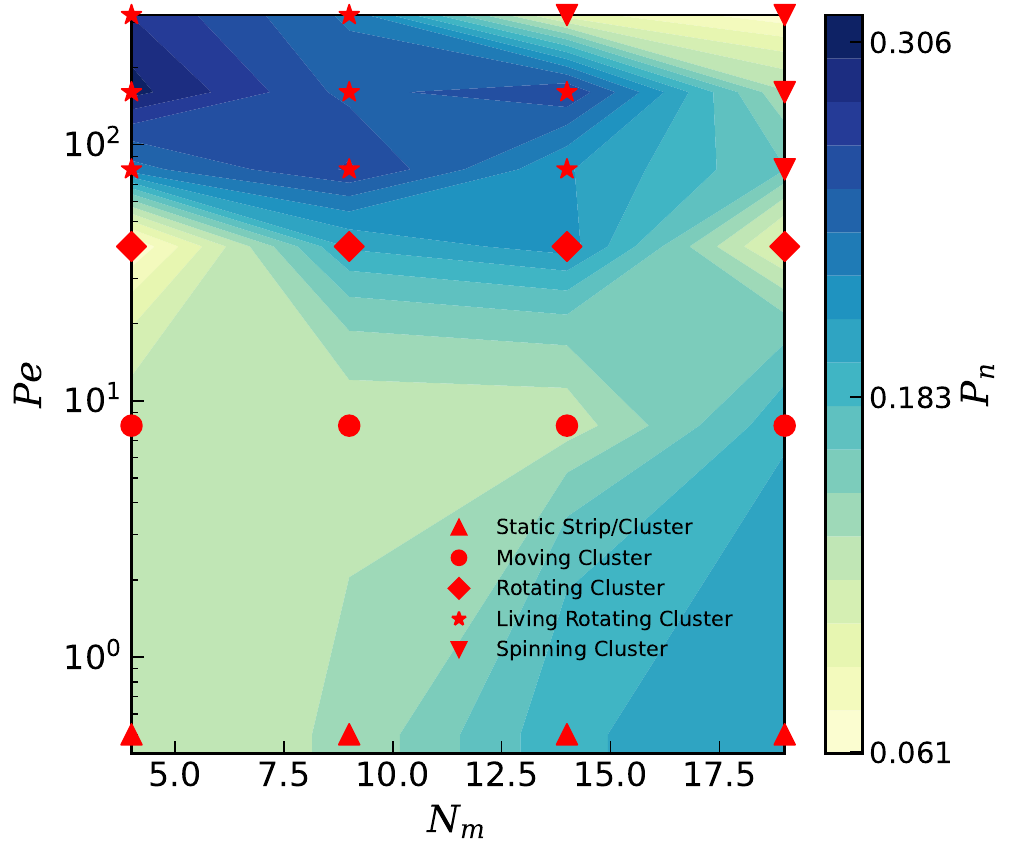}

\caption{Heat map in the $(Pe, N_m)$ plane at $\phi = 0.1$ and $\epsilon_{aa} = 32\,k_BT$ of the unweighted cluster polarization $P_n$, overlaid with the same phase-state symbols as in Fig. 1 of the main text. The P\'{e}clet number axis is shown on a logarithmic scale. Since $\text{Pe} = 0$ (passive limit) cannot be displayed on a logarithmic axis, it is plotted at a representative position of $\text{Pe} = 0.42$ for visualisation purposes only.}
\label{si:fig:propulsion_alignment}
\end{figure*}

\begin{figure}[h!]
\centering
\begin{overpic}[width=0.4\linewidth]{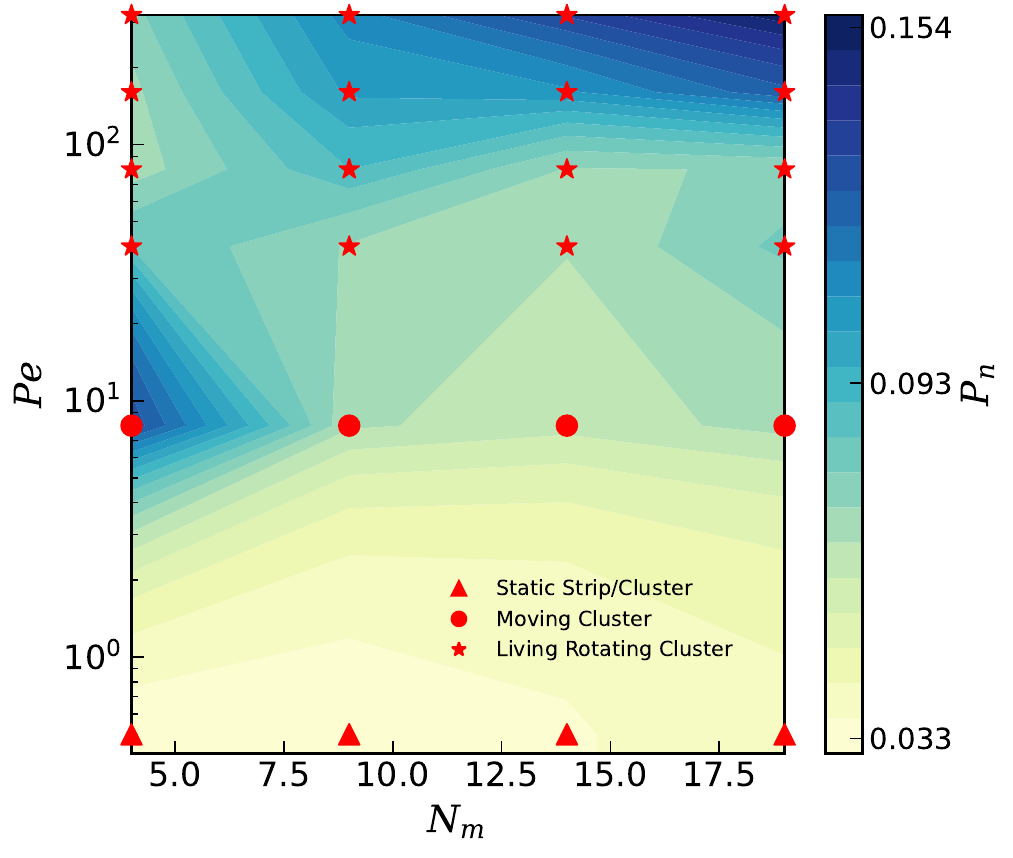}
    \put(-2,80){\normalsize\bfseries (a)}
\end{overpic}
\begin{overpic}[width=0.4\linewidth]{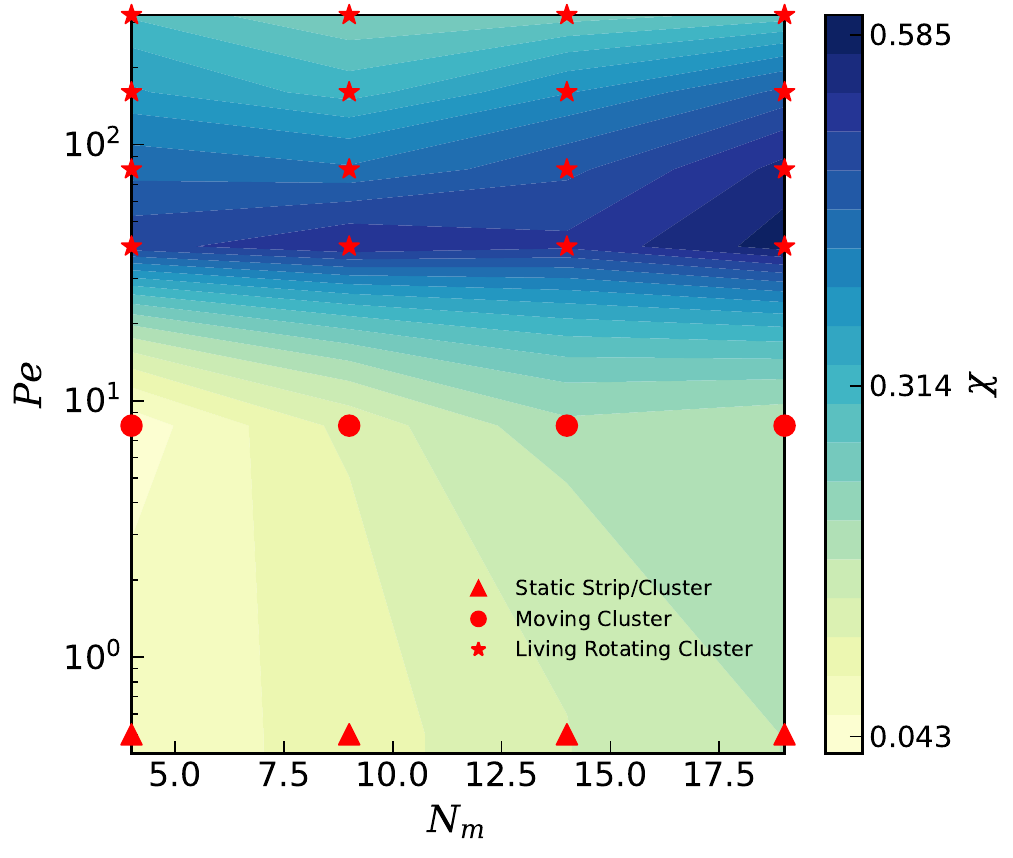}
    \put(-2,80){\normalsize\bfseries (b)}
\end{overpic}
\begin{overpic}[width=0.4\linewidth]{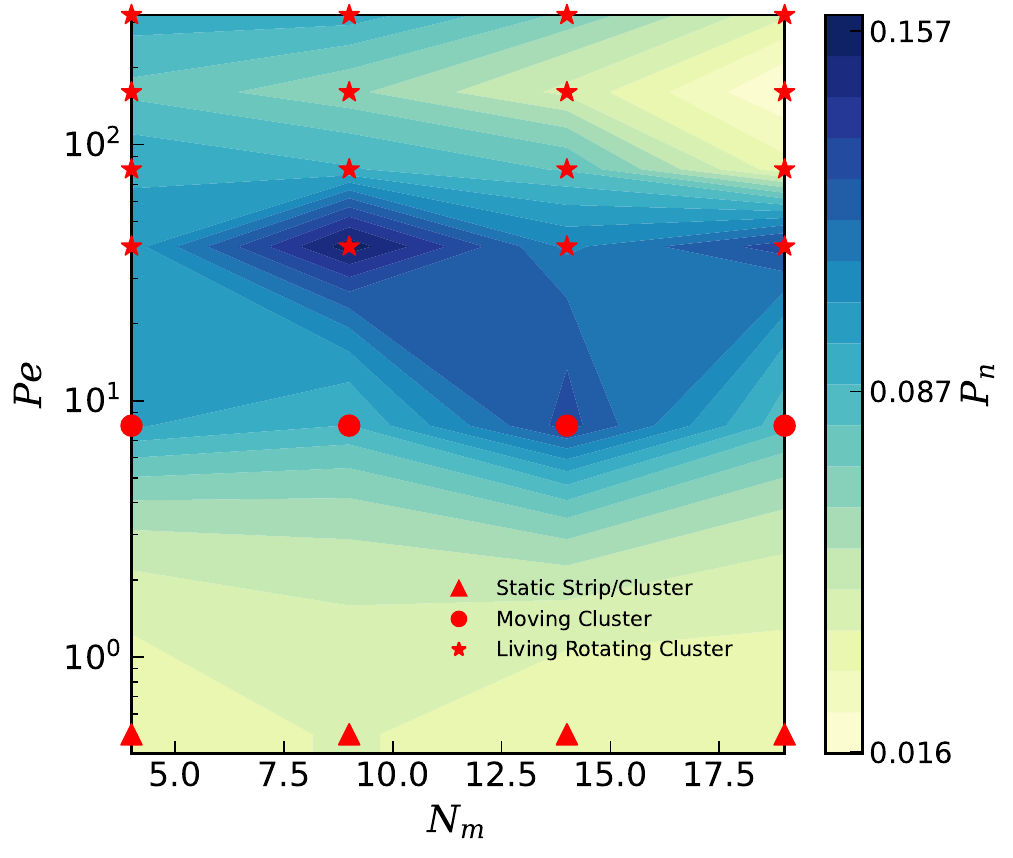}
    \put(-2,80){\normalsize\bfseries (c)}
\end{overpic}
\begin{overpic}[width=0.4\linewidth]{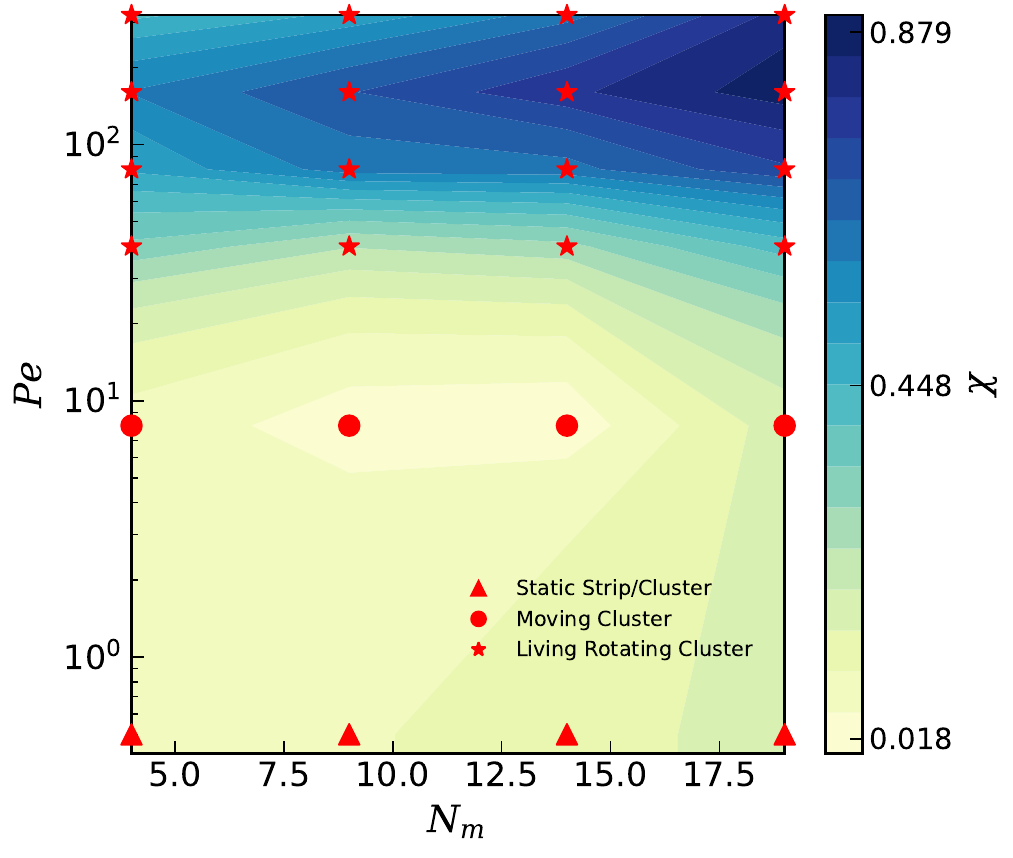}
    \put(-2,80){\normalsize\bfseries (d)}
\end{overpic}
\caption{Heat maps of unweighted polarization $P_n$ (right column) and tangential alignment parameter $\chi$ (left column) across the $(Pe,N_m)$ plane for 
(a)--(b)~$\epsilon_{aa} = 10\,k_BT$, $\phi = 0.1$;
(c)--(d)~$\epsilon_{aa} = 20\,k_BT$, $\phi = 0.1$., The P\'{e}clet number axis is shown on a logarithmic scale. Since $\text{Pe} = 0$ (passive limit) cannot be displayed on a logarithmic axis, it is plotted at a representative position of $\text{Pe} = 0.42$ for visualisation purposes only.}
\label{fig:polarization and torque direction1}
\end{figure}

\begin{figure}[h!]
\centering
\begin{overpic}[width=0.4\linewidth]{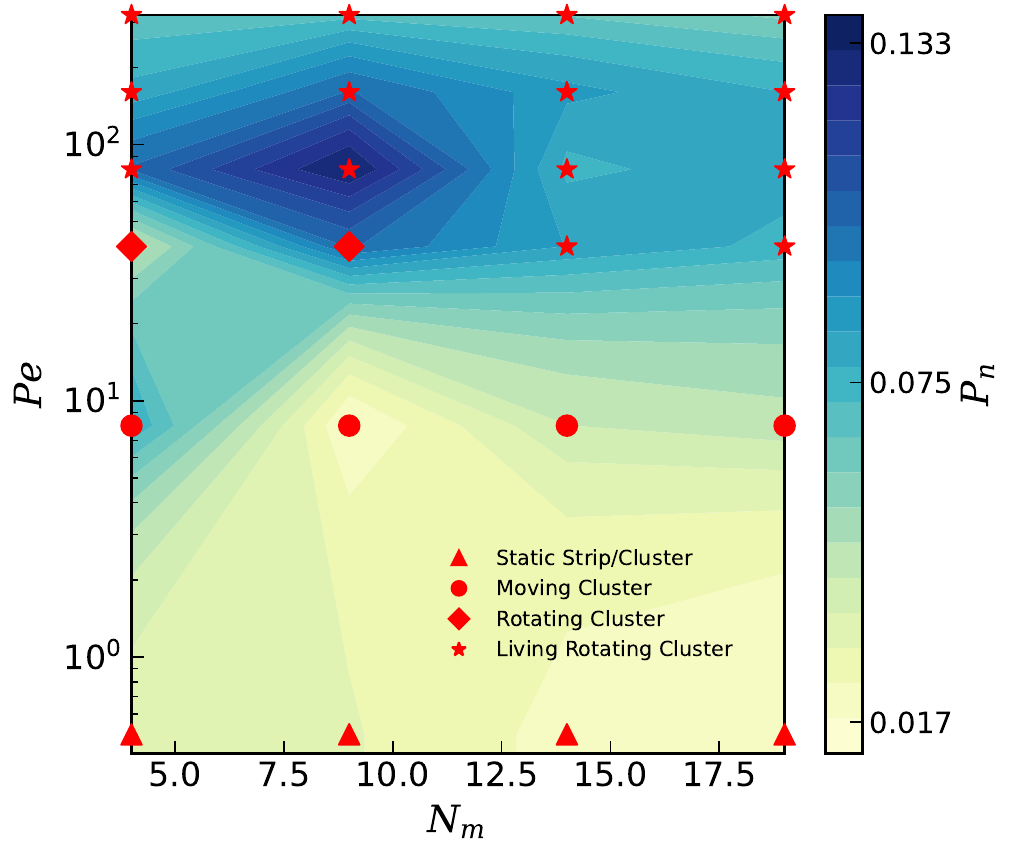}
    \put(-2,80){\normalsize\bfseries (a)}
\end{overpic}
\begin{overpic}[width=0.4\linewidth]{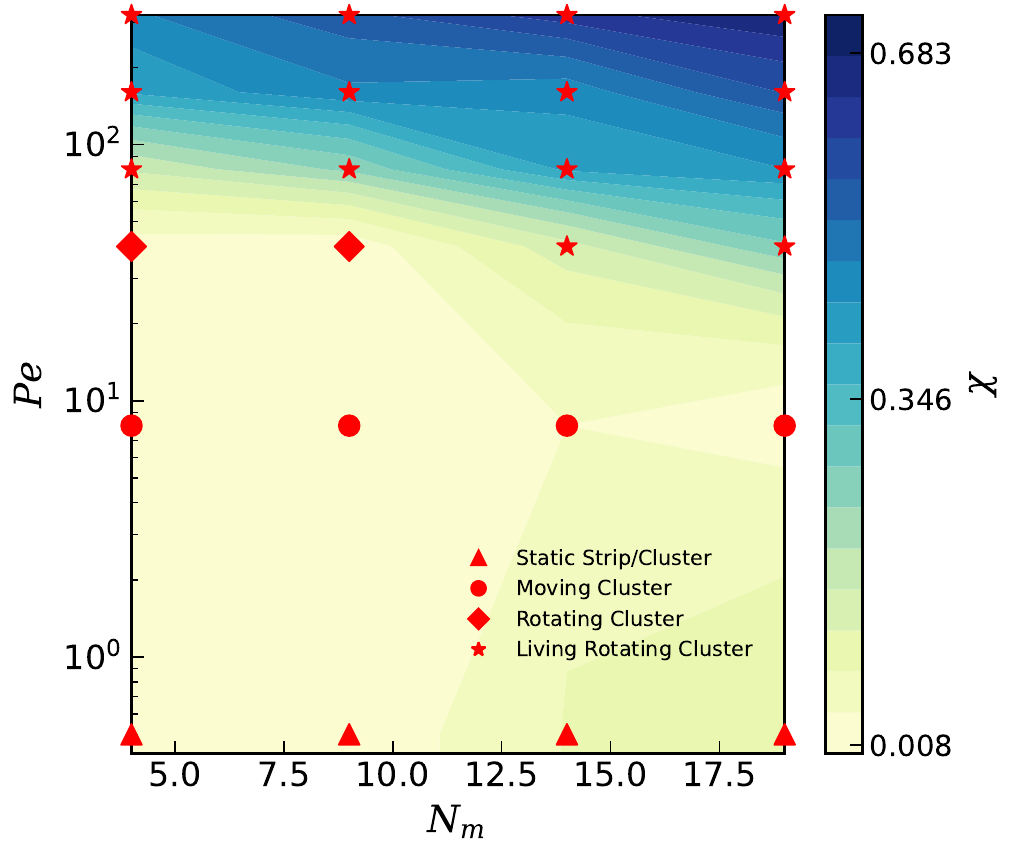}
    \put(-2,80){\normalsize\bfseries (b)}
\end{overpic}
\begin{overpic}[width=0.4\linewidth]{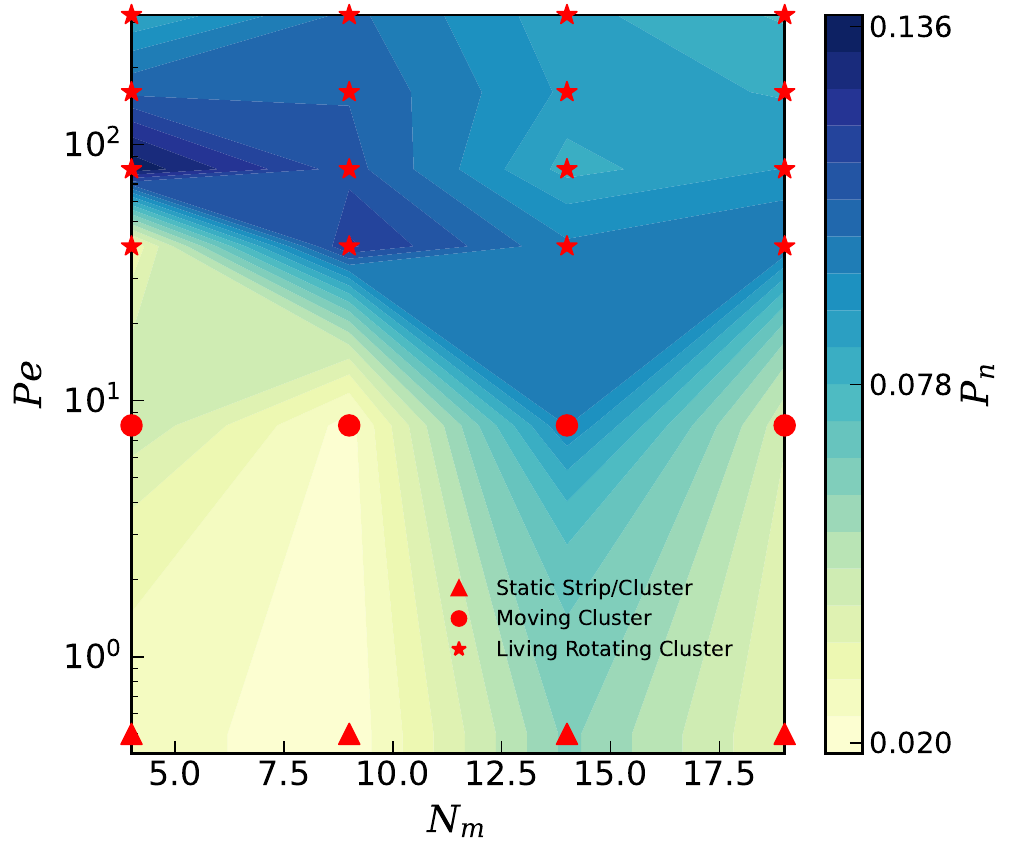}
    \put(-2,80){\normalsize\bfseries (c)}
\end{overpic}
\begin{overpic}[width=0.4\linewidth]{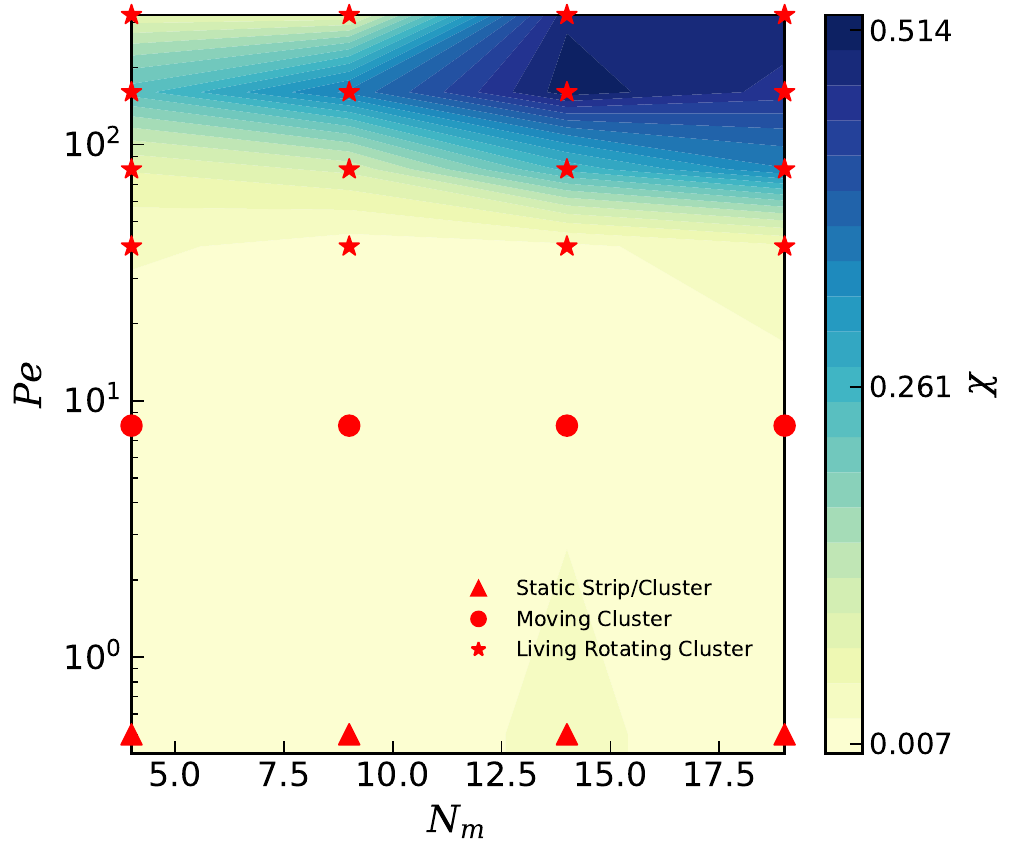}
    \put(-2,80){\normalsize\bfseries (d)}
\end{overpic}

\caption{Heat maps of unweighted polarization $P_n$ (right column) and tangential alignment parameter $\chi$ (left column) across the $(Pe,N_m)$ plane for 
(a)--(b)~$\epsilon_{aa} = 32\,k_BT$, $\phi = 0.3$;
(c)--(d)~$\epsilon_{aa} = 32\,k_BT$, $\phi = 0.5$. The P\'{e}clet number axis is shown on a logarithmic scale. Since $\text{Pe} = 0$ (passive limit) cannot be displayed on a logarithmic axis, it is plotted at a representative position of $\text{Pe} = 0.42$ for visualisation purposes only.}
\label{fig:polarization and torque direction2}
\end{figure}

\begin{figure*}[h!]
\centering
\begin{overpic}[width=0.4\linewidth]{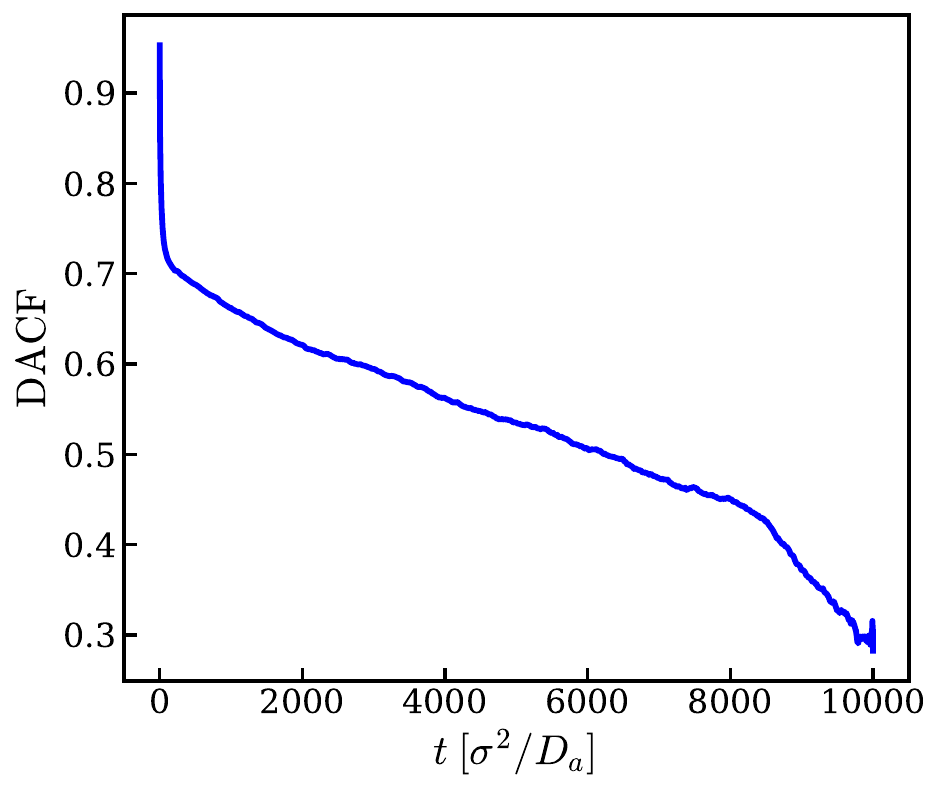}
    \put(-1,80){\normalsize\bfseries (a)}
\end{overpic}
\begin{overpic}[width=0.4\linewidth]{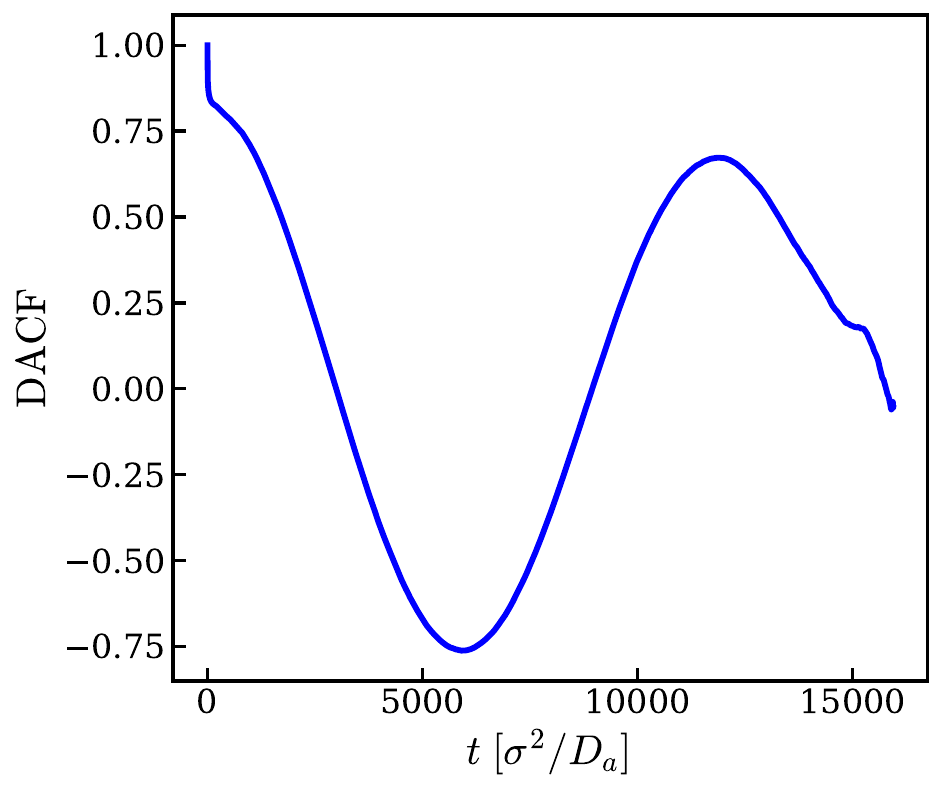}
    \put(-1,80){\normalsize\bfseries (b)}
\end{overpic}
\begin{overpic}[width=0.4\linewidth]{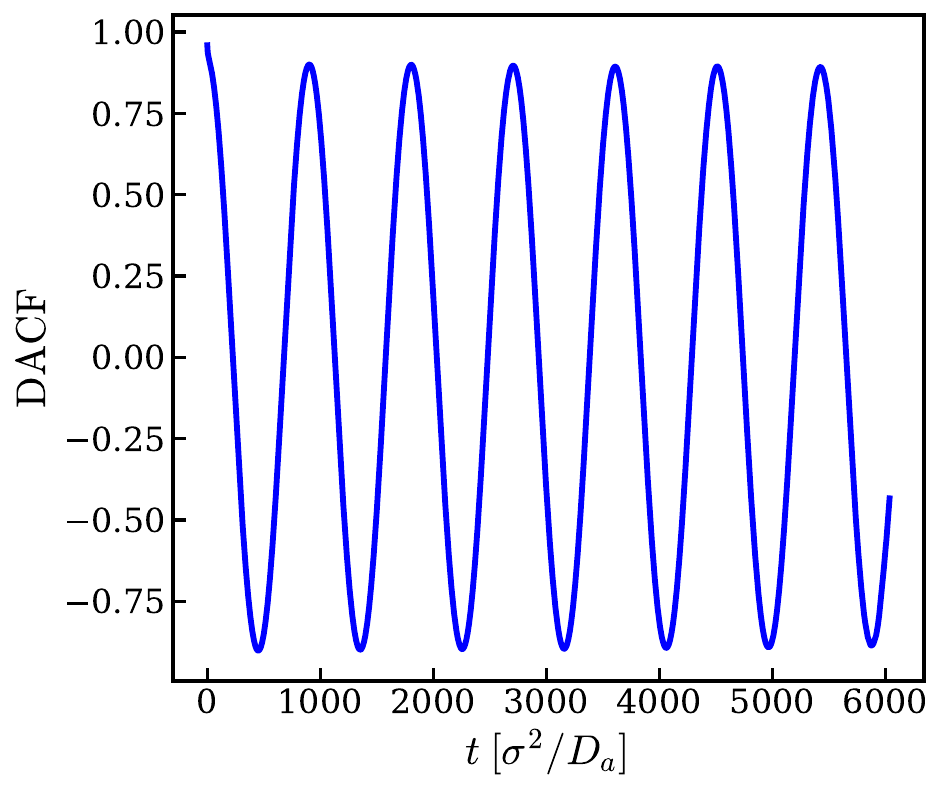}
    \put(-1,80){\normalsize\bfseries (c)}
\end{overpic}
\begin{overpic}[width=0.4\linewidth]{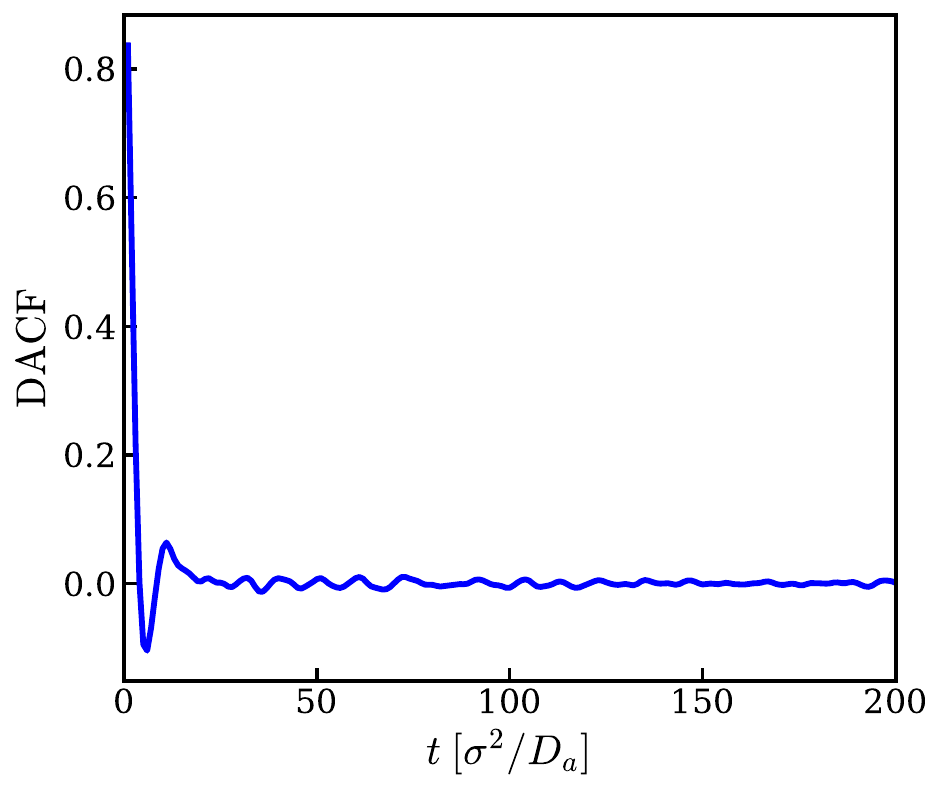}
    \put(-2,80){\normalsize\bfseries (d)}
\end{overpic}
\begin{overpic}[width=0.4\linewidth]{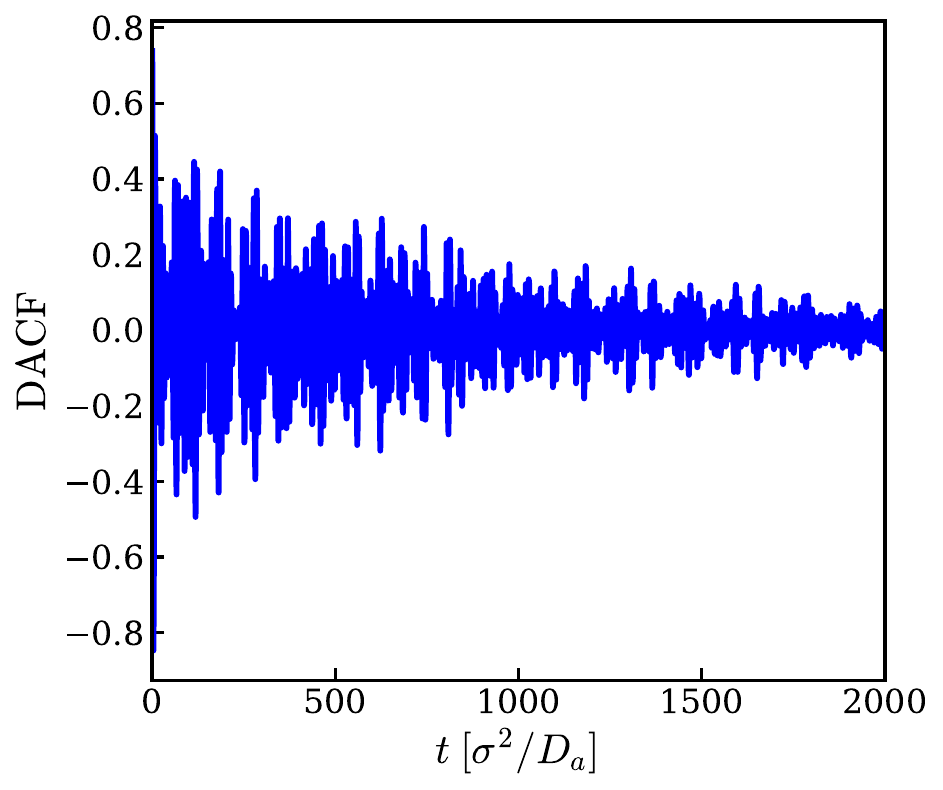}
    \put(-1,80){\normalsize\bfseries (e)}
\end{overpic}

\caption{Auto-correlation function $\mathrm{DACF(t)} = \langle \bm{n}(t)\cdot\bm{n}(0)\rangle$ of the colloidal self-propulsion direction for five emergent phases at $\phi = 0.1$, $\epsilon_{aa} = 32\,k_BT$. (a) Stationary strip ($Pe = 0$, $N_m = 9$): the DACF decays slowly over thousands of $\sigma^2/D_a$, reflecting near-frozen orientational motion. (b) Translating cluster ($Pe = 8$, $N_m = 9$): the DACF exhibits damped oscillations, characteristic of colloids that collectively translate as a cluster while their orientations very slowly fluctuate under thermal noise and inter-particle torques. (c) Rotating cluster ($Pe = 40$, $N_m = 19$): the DACF shows clear sustained oscillations with a well-defined period corresponding to the rigid-body rotation frequency of the whole cluster. (d) Living cluster ($Pe = 160$, $N_m = 4$): the DACF decays rapidly to zero within a few tens of $\sigma^2/D_a$, as continuous exchange of colloids between the cluster and the surrounding dilute phase rapidly randomises individual swimming directions. (e) Spinning cluster ($Pe = 320$, $N_m = 19$): the DACF fluctuates around zero with high-frequency noise, reflecting small, rapidly rotating clusters.}
\label{fig:dacf_old}
\end{figure*}

\begin{figure*}[h!]
\centering
\begin{overpic}[width=0.4\linewidth]{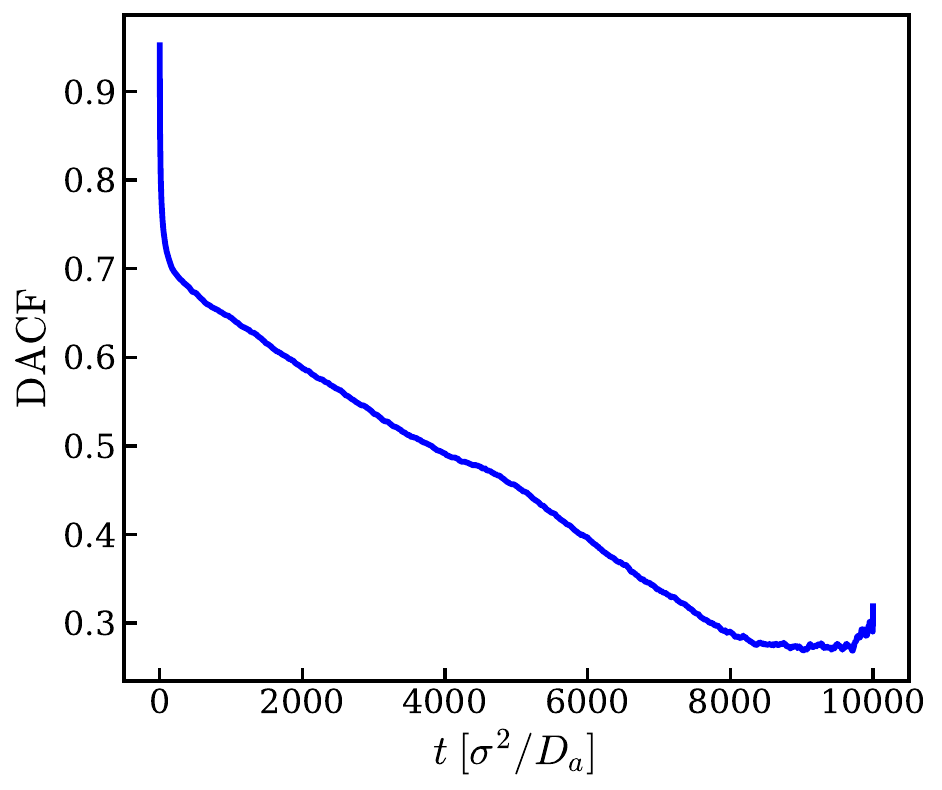}
    \put(-1,80){\normalsize\bfseries (a)}
\end{overpic}
\begin{overpic}[width=0.4\linewidth]{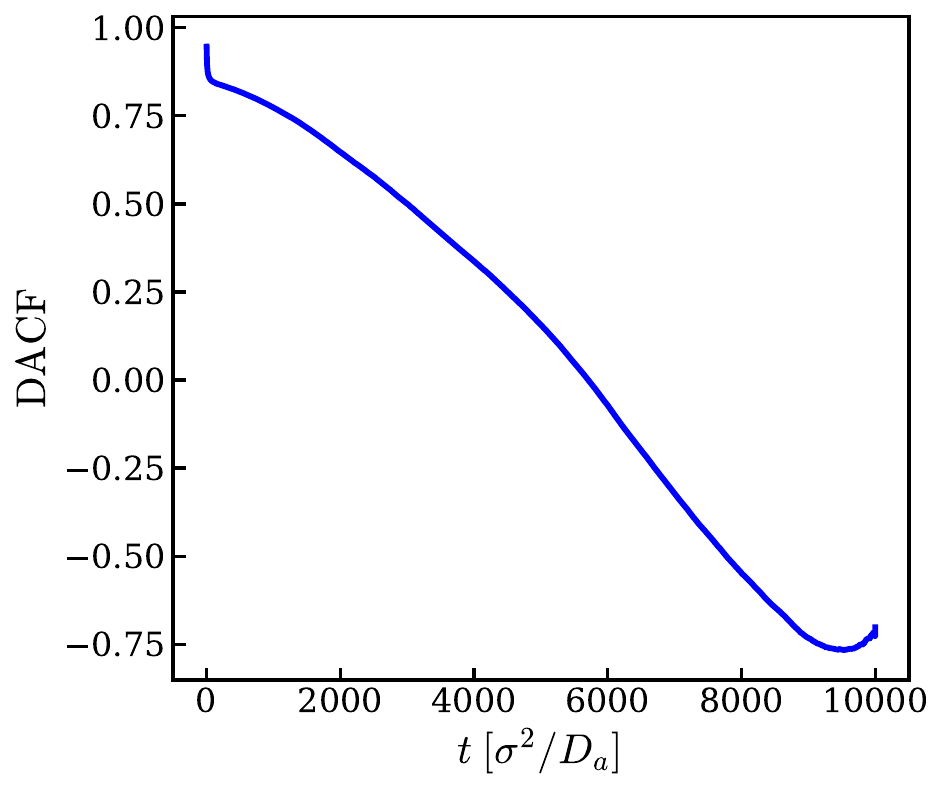}
    \put(-1,80){\normalsize\bfseries (b)}
\end{overpic}
\begin{overpic}[width=0.4\linewidth]{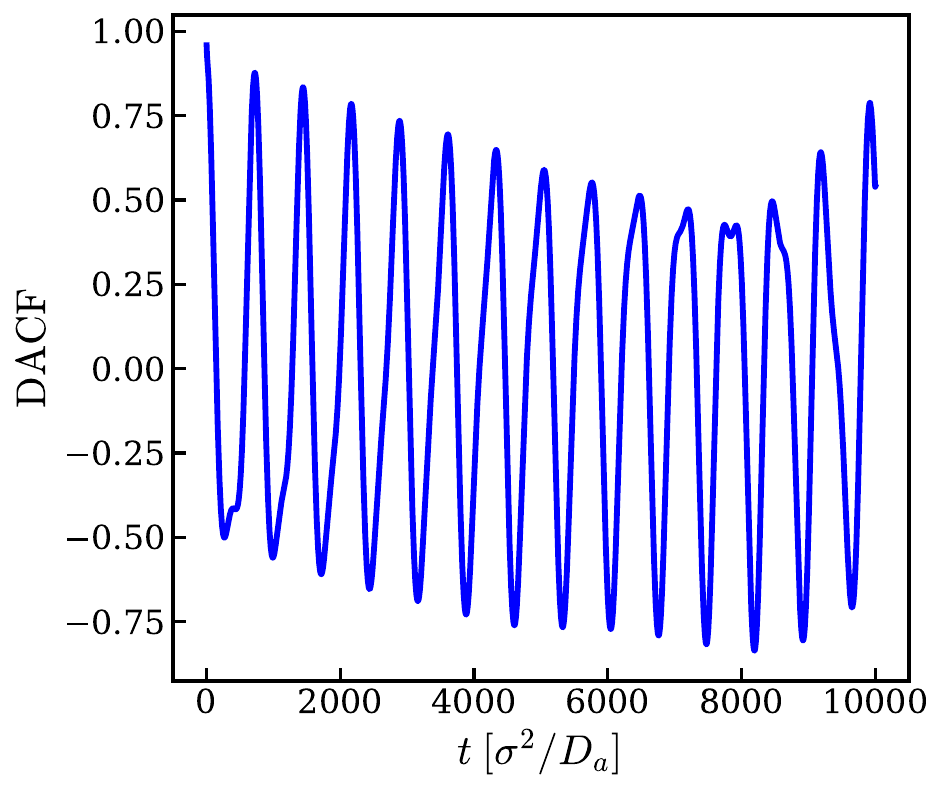}
    \put(-1,80){\normalsize\bfseries (c)}
\end{overpic}
\begin{overpic}[width=0.4\linewidth]{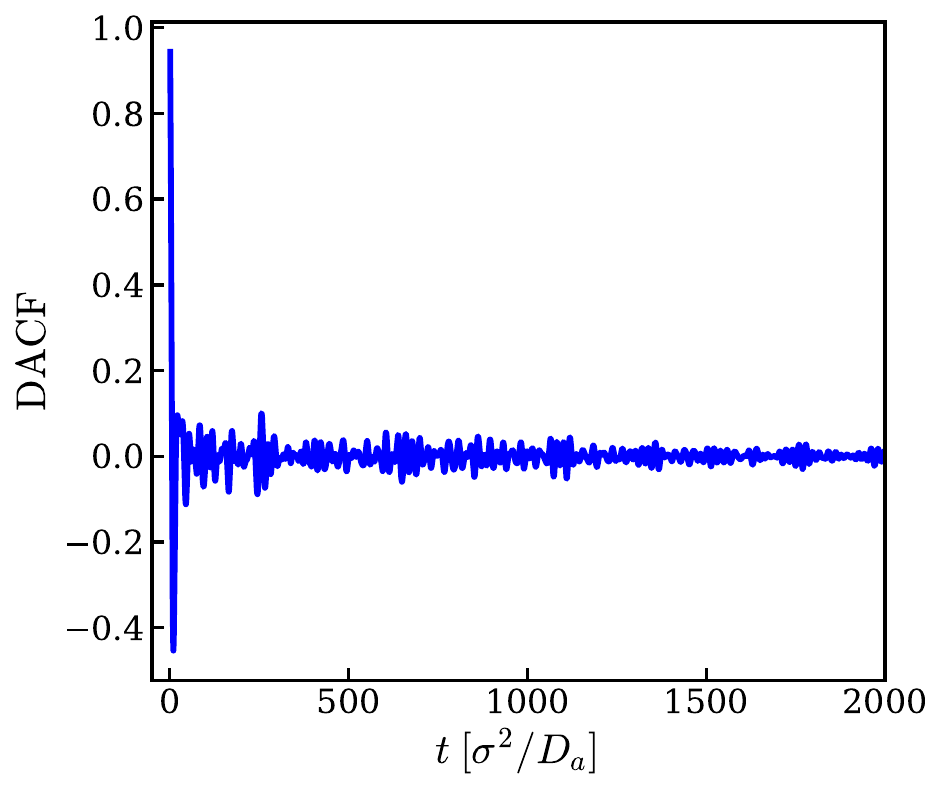}
    \put(-2,80){\normalsize\bfseries (d)}
\end{overpic}
\begin{overpic}[width=0.4\linewidth]{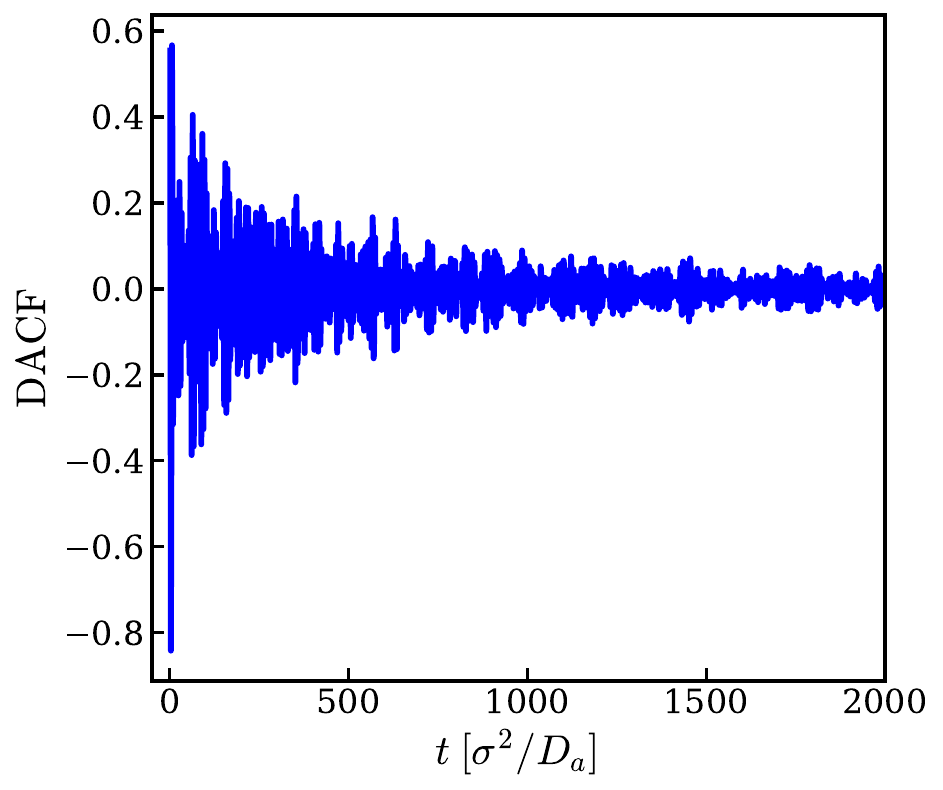}
    \put(-1,80){\normalsize\bfseries (e)}
\end{overpic}

\caption{Auto-correlation function $\mathrm{DACF(t)} = \langle \bm{n}(t)\cdot\bm{n}(0)\rangle$ of the colloidal self-propulsion direction for five emergent phases at $\phi = 0.1$, $\epsilon_{aa} = 32\,k_BT$. (a) Stationary strip ($Pe = 0$, $N_m = 14$): the DACF decays slowly over thousands of $\sigma^2/D_a$, reflecting near-frozen orientational motion. (b) Translating cluster ($Pe = 8$, $N_m = 14$): the DACF exhibits damped oscillations, characteristic of colloids that collectively translate as a cluster while their orientations very slowly fluctuate under thermal noise and inter-particle torques. (c) Rotating cluster ($Pe = 40$, $N_m = 14$): the DACF shows clear sustained oscillations with a well-defined period corresponding to the rigid-body rotation frequency of the whole cluster. (d) Living cluster ($Pe = 160$, $N_m = 14$): the DACF decays rapidly to zero within a few tens of $\sigma^2/D_a$, as continuous exchange of colloids between the cluster and the surrounding dilute phase rapidly randomises individual swimming directions. (e) Spinning cluster ($Pe = 320$, $N_m = 14$): the DACF fluctuates around zero with high-frequency noise, reflecting small, rapidly rotating clusters.}
\label{fig:dacf}
\end{figure*}

\begin{figure}[h!]
    \centering
    \includegraphics[width=0.48\linewidth]{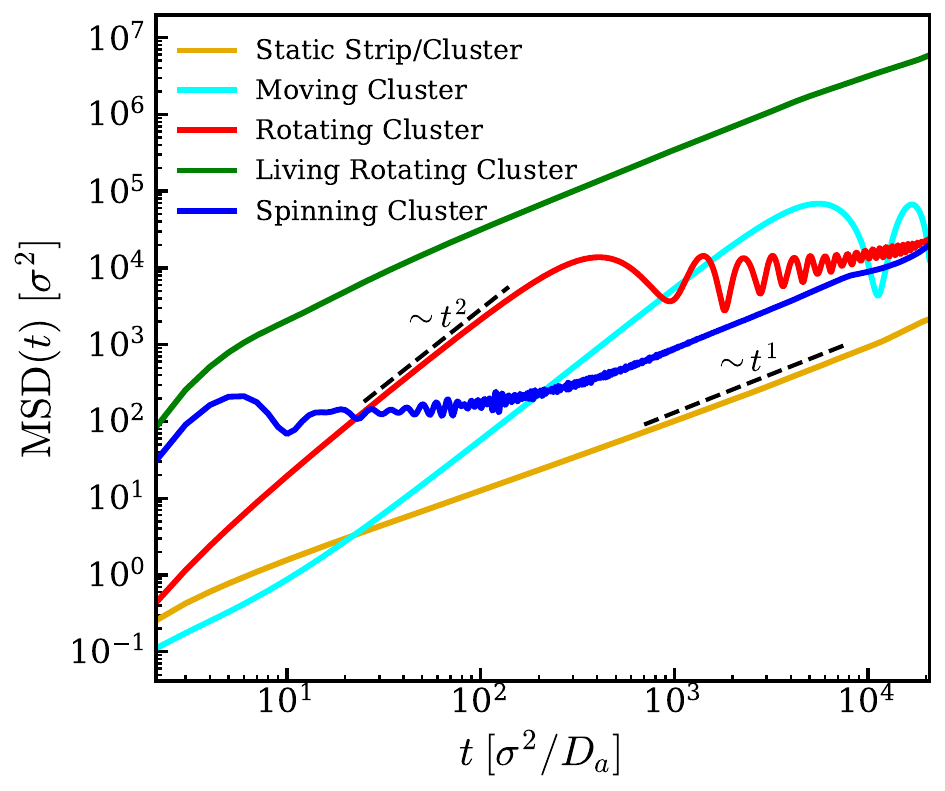}
\caption{Mean-squared displacement (MSD) of the colloids as a function of lag time $t$ for five representative dynamical phases at $\phi = 0.1$ and $\epsilon_{aa} = 32\,k_BT$: stationary strip/cluster ($Pe = 0$, $N_m = 9$), translating cluster ($Pe = 8$, $N_m = 9$), rotating cluster ($Pe = 40$, $N_m = 19$), living cluster ($Pe = 160$, $N_m = 4$), and spinning cluster ($Pe = 320$, $N_m = 19$), as indicated in the legend. The average is taken over all colloids and multiple time origins. Dashed lines show power-law fits $\mathrm{MSD}(t) \propto t^{\alpha}$, with $\alpha=2$ for ballistic motion and $\alpha=1$ for diffusive motion.}
\label{si:fig:msd}
\end{figure}

\begin{figure*}[h!]
\centering
\begin{overpic}[width=0.45\linewidth]{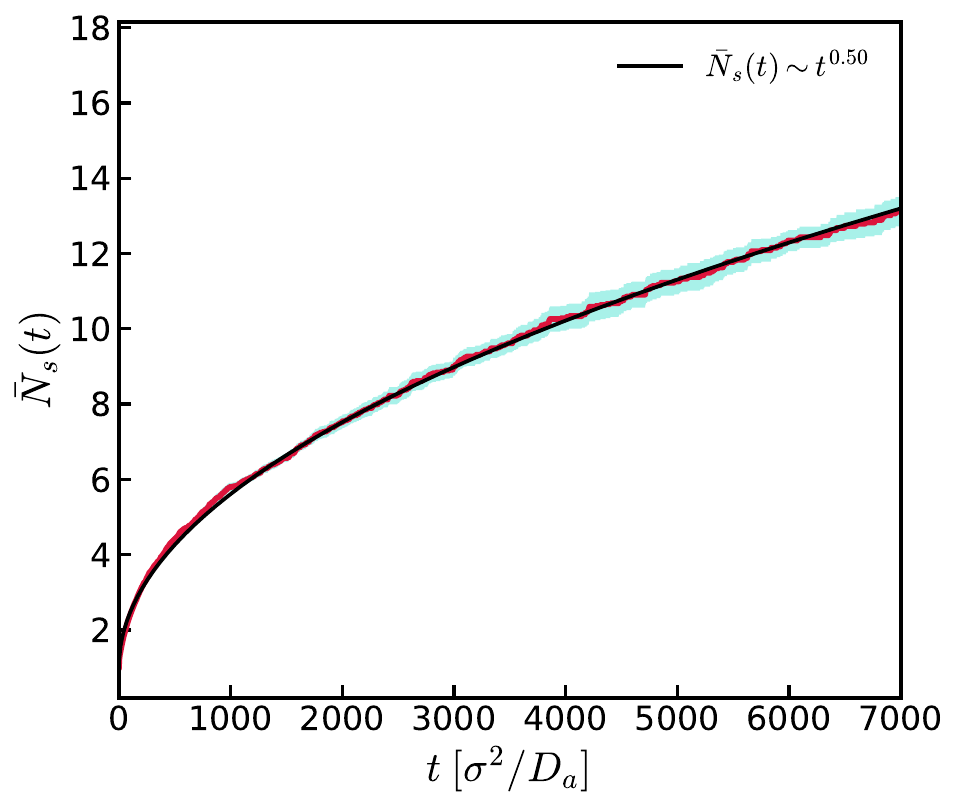}\put(-0,80){\normalsize\bfseries (a)} \end{overpic}
\begin{overpic}[width=0.45\linewidth]{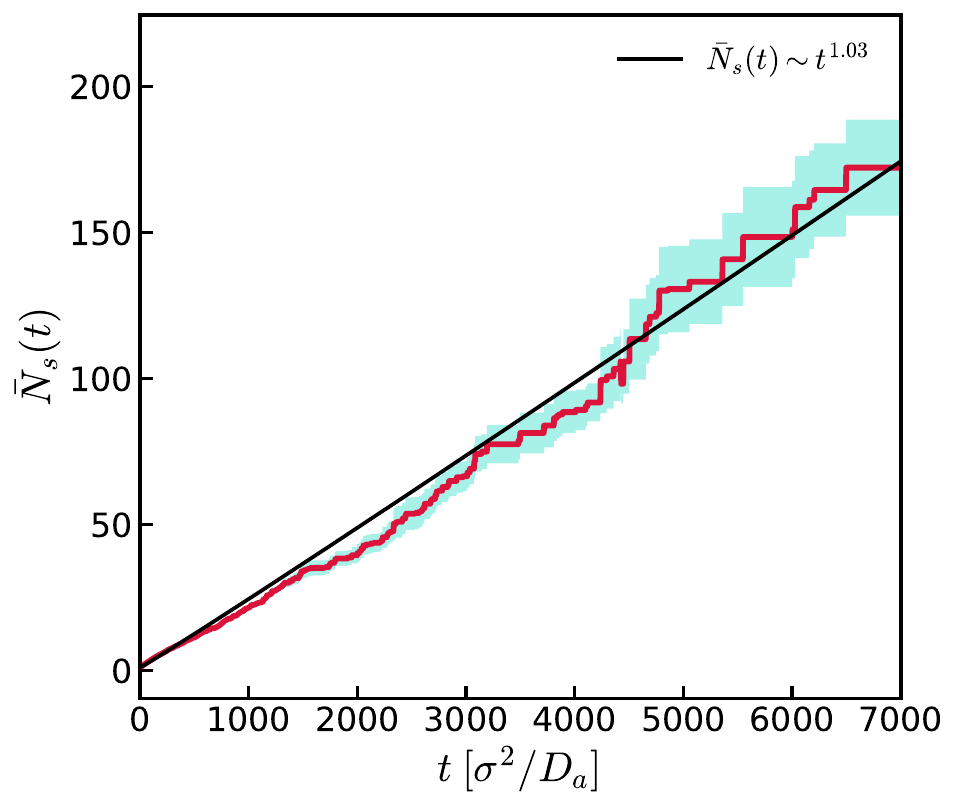}\put(-0,80){\normalsize\bfseries (b)} \end{overpic}

\caption{Time evolution of the mean aggregation number
$\bar{N}_s(t)$ for (a) stationary strip phase ($Pe = 0$, $N_m = 9$) and (b) translating cluster phase ($Pe = 8$, $N_m = 9$) at $\epsilon_{aa} = 32\,k_BT$ and $\phi = 0.1$. The shaded teal band represents the standard error across runs. Black solid lines are power-law fits $\bar{N}_s(t) \sim t^m$, yielding $m = 0.5$ for the stationary strip and $m = 1.03$ for the translating cluster.}
\label{fig:Rg vs t and Ns vs t}
\end{figure*}

\begin{figure*}[h!]
\centering
\begin{overpic}[width=0.45\linewidth]{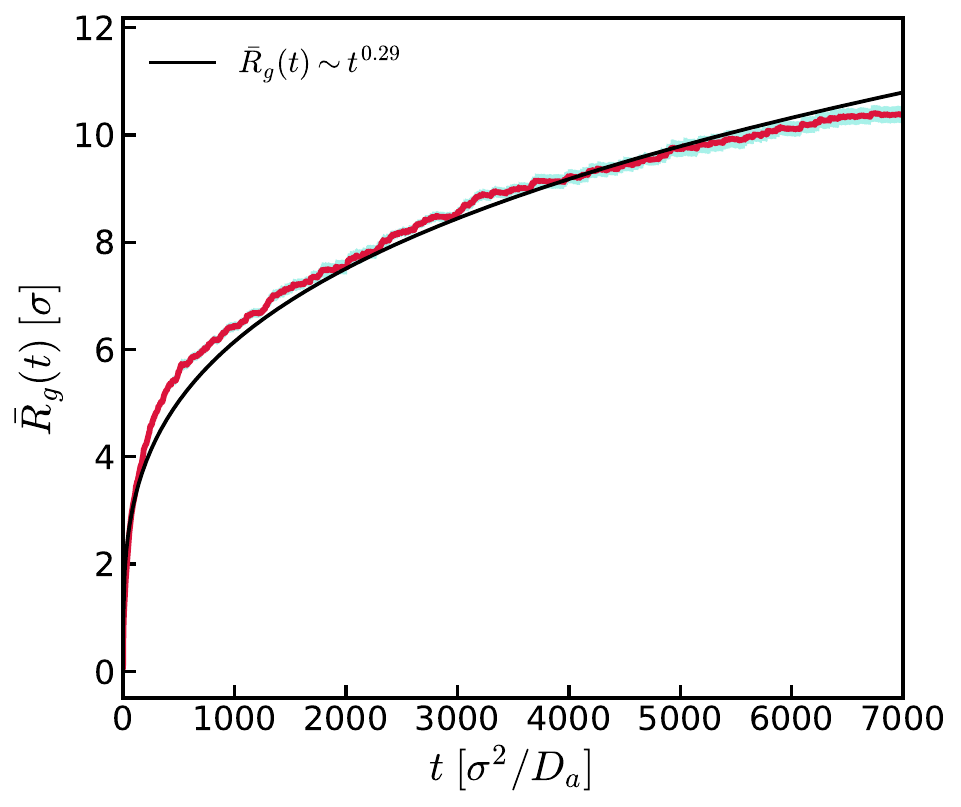}\put(-1,80){\normalsize\bfseries (a)} \end{overpic}
\begin{overpic}[width=0.45\linewidth]{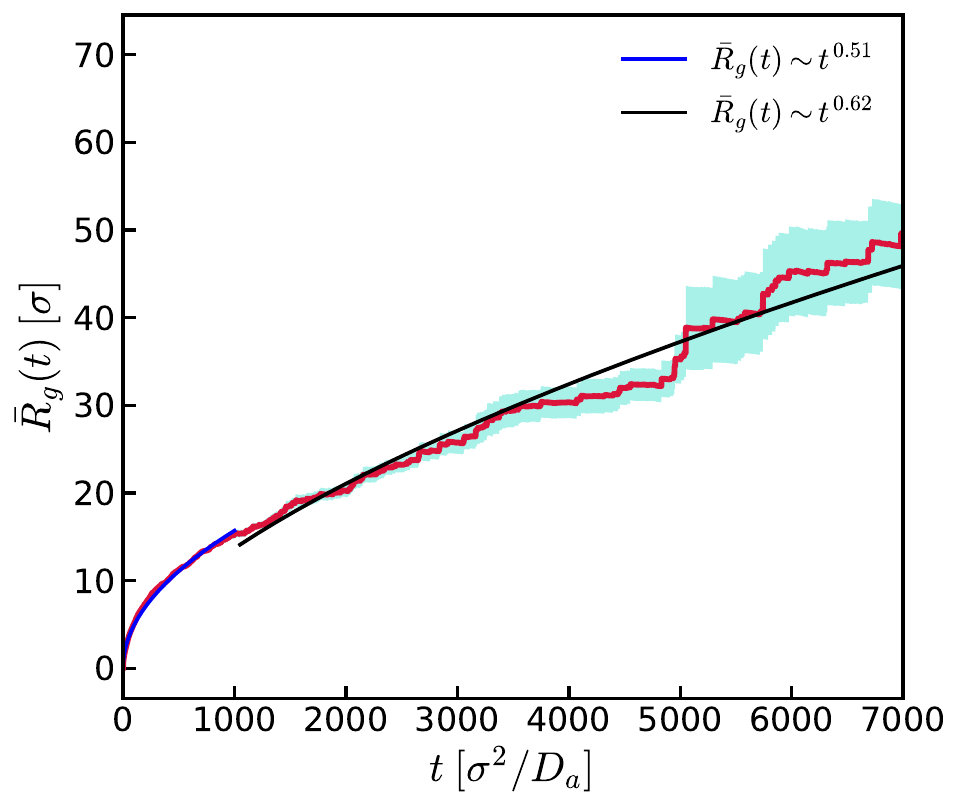}\put(-0,80){\normalsize\bfseries (b)} \end{overpic}
\begin{overpic}[width=0.45\linewidth]{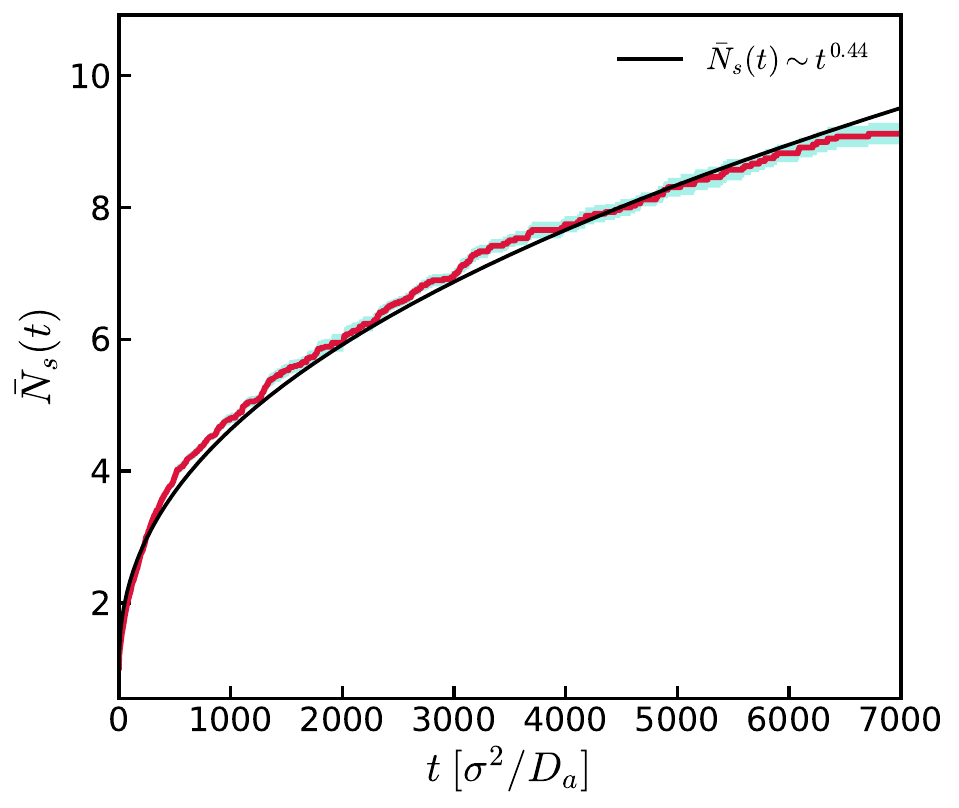}\put(-0,80){\normalsize\bfseries (c)} \end{overpic}
\begin{overpic}[width=0.45\linewidth]{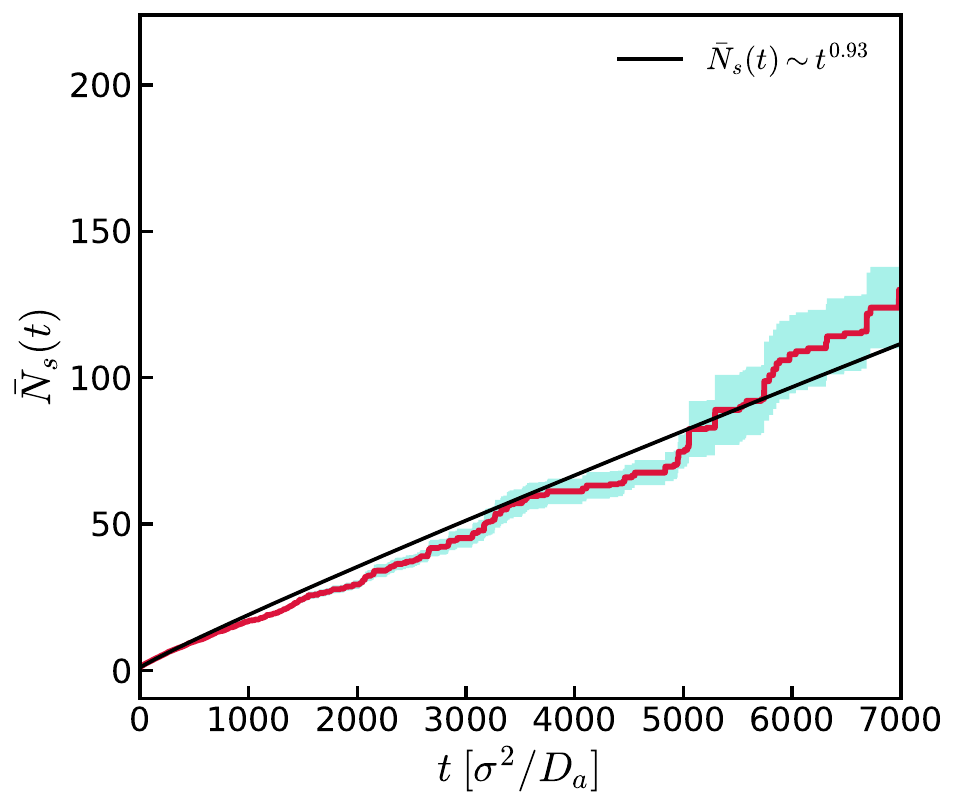}\put(-0,80){\normalsize\bfseries (d)} \end{overpic}
\caption{Mean radius of gyration $\bar{R}_g(t)$ as a function of time for (a)~the stationary strip phase ($Pe = 0$, $N_m = 14$) and (b)~the translating cluster phase ($Pe = 8$, $N_m = 14$) at $\epsilon_{aa} = 32\,k_BT$ and $\phi = 0.1$. Black solid lines are power-law fits $\bar{R}_g(t) \sim t^n$, yielding $n = 0.29$ for the stationary strip and $n = 0.62$ for the translating cluster at late times. Time evolution of the mean aggregation number
$\bar{N}_s(t)$ for the same (c) stationary strip phase and (d) translating cluster phase. Black solid lines are power-law fits $\bar{N}_s(t) \sim t^m$, yielding $m = 0.44$ for the stationary strip and $m = 0.93$ for the translating cluster. The shaded teal band represents the standard error across multiple runs.}
\label{fig:Rg vs t and Ns vs t 14}
\end{figure*}

\begin{figure*}[h!]
\centering
\begin{overpic}[width=0.45\linewidth]{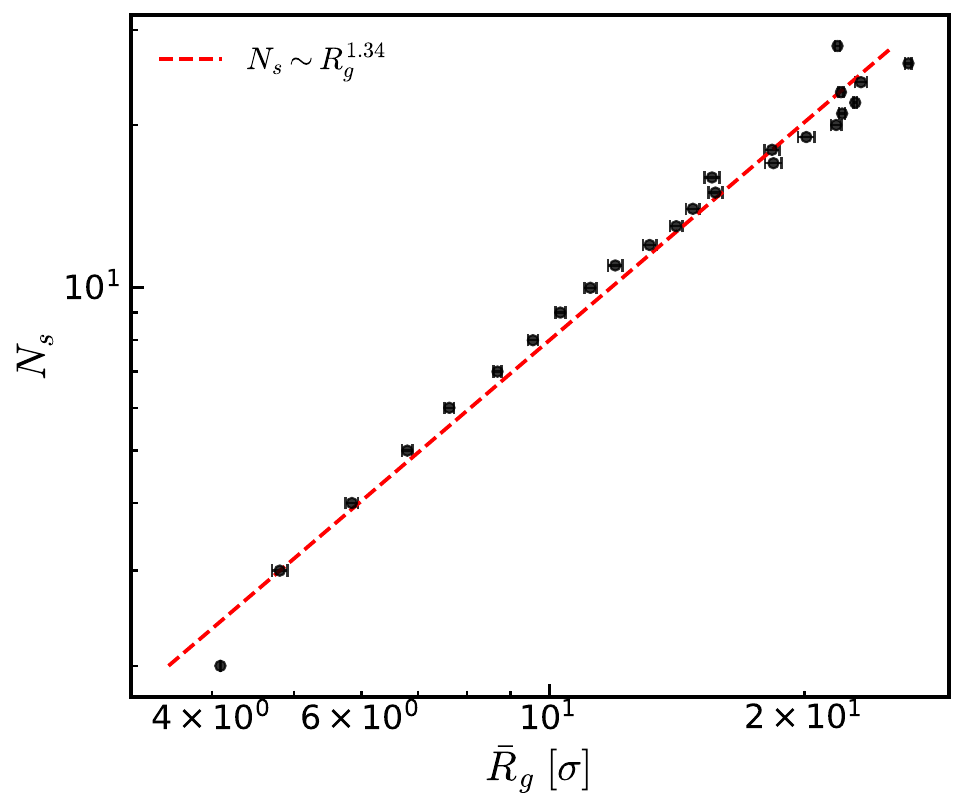}\put(-0,80){\normalsize\bfseries (a)} \end{overpic}
\begin{overpic}[width=0.45\linewidth]{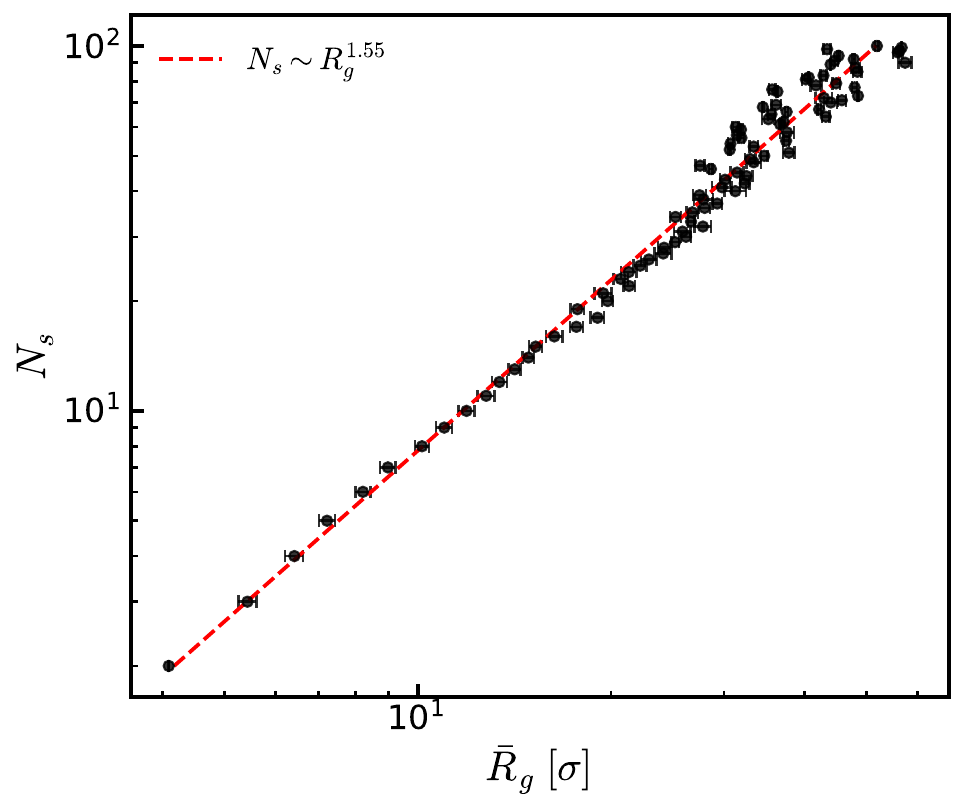}\put(-0,80){\normalsize\bfseries (b)} \end{overpic}
\begin{overpic}[width=0.45\linewidth]{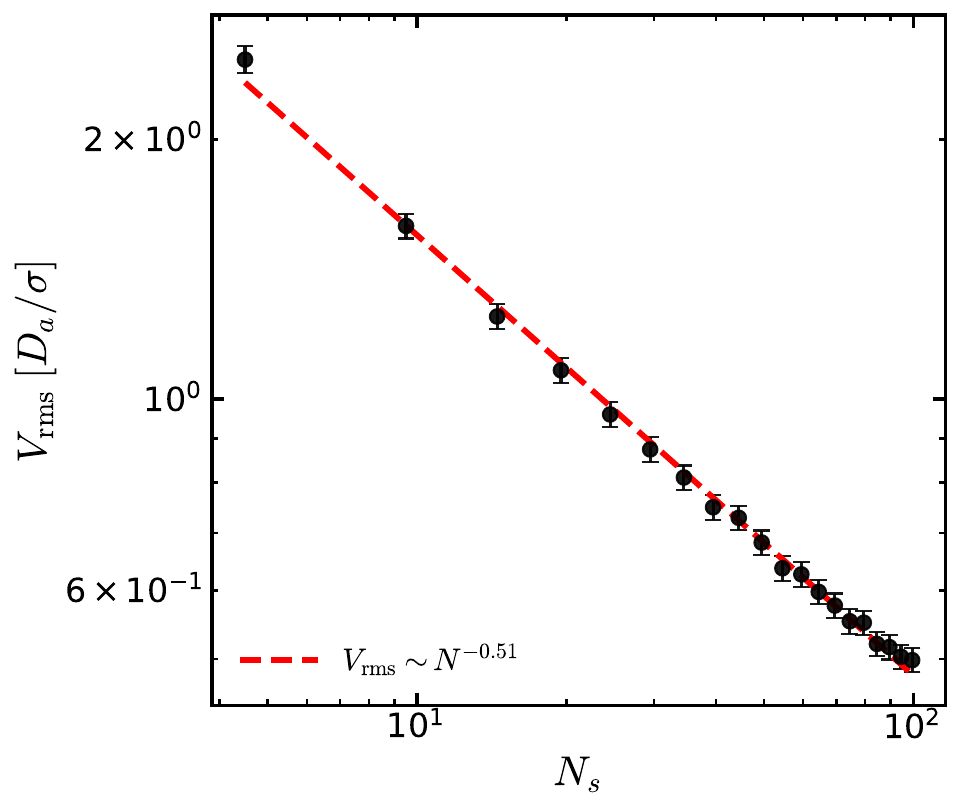}\put(-0,80){\normalsize\bfseries (c)} \end{overpic}
\caption{Scaling relation $N_s \sim R_g^{d_f}$ used to determine the effective fractal dimension $d_f$ for (a)~the stationary strip phase ($Pe = 0$, $N_m = 14$, $d_f = 1.34$) and (b)~the translating cluster phase ($Pe = 8$, $N_m = 14$, $d_f = 1.55$), both at $\epsilon_{aa} = 32\,k_BT$ and $\phi = 0.1$. The dashed red lines are power-law fits determining $d_f$. (c)~Root-mean-square cluster velocity $V_{\mathrm{rms}}$ as a function of cluster aggregation number $N_s$ for the translating cluster phase ($Pe = 8$, $N_m = 14$). The dashed red line is a power-law fit
$V_{\mathrm{rms}} \sim N_s^{-\beta}$ with $\beta = 0.51$. Error bars indicate the standard error across multiple independent runs.}
\label{fig:Ns vs Rg}
\end{figure*}

\end{document}